\documentclass{article}

\usepackage{PRIMEarxiv}

\usepackage{natbib}
\usepackage[dvipsnames]{xcolor}
\definecolor{revgreen}{RGB}{0,128,0}

\definecolor{revblue}{RGB}{0,0,255}

\IfFileExists{dsfont.sty}{\usepackage{dsfont}\newcommand{\indic}{\mathds{1}}}
  {\newcommand{\indic}{\mathord{\mathrm{1}\mkern-4mu\mathrm{1}}}}
\usepackage[utf8]{inputenc} 
\usepackage[T1]{fontenc}    
\usepackage{hyperref}       
\usepackage{url}            
\usepackage{booktabs}       
\usepackage{amsfonts}       
\usepackage{nicefrac}       
\usepackage{microtype}      
\usepackage{lipsum}
\usepackage{algorithm,algpseudocode}
\usepackage{graphicx}
\usepackage{multirow}
\usepackage{multicol}
\graphicspath{ {./images/} }
\usepackage{mathtools}
\usepackage{amssymb}
\usepackage{tikz, pgfplots}
\usetikzlibrary{positioning,fit,calc}

\usepackage{setspace}
\usepackage{mathrsfs}
\usepackage{amsmath,mleftright,mathtools}
\usetikzlibrary{arrows.meta}

\usepackage{amsthm}
\newtheorem{prop}{Proposition}

\newtheorem{lemma}{Lemma}

\allowdisplaybreaks

\newcommand{\papertitle}{SizeBART for adaptive ensemble size in Bayesian additive regression trees}
\title{\papertitle}

\newcommand{\affilrow}{\end{tabular}\hfil\linebreak[4]\hfil\begin{tabular}[t]{c}\mdseries\ignorespaces}
\author{
  Saurabh Bhandari \\ \texttt{sbhandari52@uchicago.edu}
  \And
  Brian C.-H. Chiu \\ \texttt{bchiu@bsd.uchicago.edu}
  \And
  Yuan Ji \\ \texttt{YJi@bsd.uchicago.edu}
  \affilrow
  Department of Public Health Sciences, University of Chicago, Chicago, IL
}

\begin{document}
\maketitle

\begin{abstract}
Bayesian additive regression trees (BART) represent a regression function as a sum of trees, typically using a fixed ensemble of $50$ or $200$ trees. Ensemble size determines both computational cost and the degree of shrinkage, and conventional choices may be unnecessarily large for some regression functions. We propose SizeBART, which places a prior on the number of active trees and learns ensemble size jointly with the regression function. The sampler integrates out inactive trees and updates only the active ensemble, reducing computation when the data support relatively few trees. Across $18$ simulation settings, SizeBART achieved lower prediction error than BART with $200$ trees in all settings and BART with $50$ trees in $17$, while requiring only $8\%$--$34\%$ of the computing time of BART with $200$ trees. Its predictive accuracy was also comparable to that of ensemble sizes selected by cross-validation, without requiring repeated model fitting. In a multiple myeloma application with weak predictive signal, SizeBART used approximately seven trees and achieved predictive accuracy comparable to BART with $200$ trees at $7.5\%$ of its computing time. In the California housing application with a stronger and more complex signal, SizeBART used approximately $95$ trees, matched the predictive accuracy of BART with $200$ trees at $16\%$ of its computing time, and outperformed BART with $50$ trees in both predictive accuracy and computational efficiency. Overall, SizeBART provides a data-adaptive approach to Bayesian model averaging over ensemble sizes.
\end{abstract}


\section{Introduction}\label{Sec::1}

Bayesian additive regression trees (BART) \citep{chipman2010bart} model an unknown regression function as a sum of regression trees, with a prior that shrinks the contribution of each tree toward zero. BART has demonstrated strong predictive performance across a wide range of applications, including prediction, causal inference, and survival analysis \citep{hill2011bayesian,sparapani2016nonparametric,hahn2020bayesian}. In standard implementations, the number of trees is fixed in advance, typically between $50$ and $200$. This choice affects both computation and regularization. Each iteration of the sampler updates every tree, so computational cost increases with ensemble size. Moreover, the prior variance of the regression function is distributed across the trees, making the degree of shrinkage depend on their number. Consequently, an unnecessarily large ensemble may increase computational cost without improving predictive accuracy.

\begin{figure}[!htb]
    \centering
    \includegraphics[width=\textwidth]{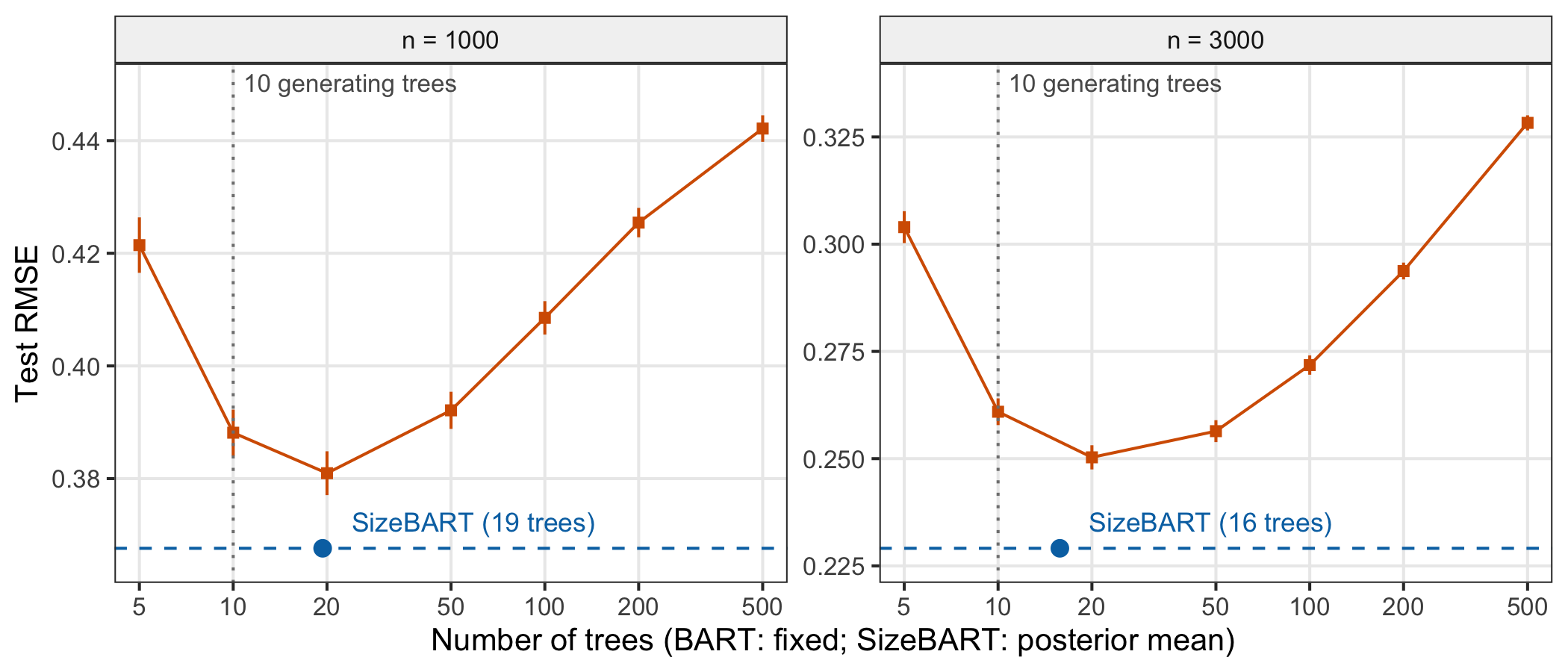}
    \caption{Test RMSE for BART with different fixed ensemble sizes, averaged over $200$ simulated data sets at each sample size. Squares indicate two Monte Carlo standard errors. The circle and dashed line represent SizeBART, positioned at its average posterior mean number of trees. The dotted line indicates the ten trees used to generate the regression function. Ensemble size is displayed on a logarithmic scale.}
    \label{Fig::Motivating}
\end{figure}

To illustrate this issue, we consider a regression function generated by ten small trees using five covariates (Section~\ref{Appendix::A} of the supplementary material). We simulate $200$ data sets at each of two sample sizes, $n=1000$ and $n=3000$, and fit BART with ensemble sizes ranging from $5$ to $500$. Figure~\ref{Fig::Motivating} shows that predictive accuracy varies substantially with the number of trees. At $n=3000$, BART with $200$ and $500$ trees has $18\%$ and $31\%$ higher root mean squared error (RMSE), respectively, than BART with $20$ trees. The integrated squared bias of the posterior mean also nearly doubles between $20$ and $500$ trees (Table~\ref{Tab:Motivating}). Larger ensembles distribute the prior variance across more trees, increasing shrinkage at the individual-tree level and potentially reducing the ability to recover sharp changes in the regression function. The computational cost is also considerably higher, increasing from $2.8$ seconds per fit with $20$ trees to $89$ seconds with $500$ trees. Although the generating function contains ten trees, the best predictive performance is obtained with approximately $20$, illustrating that the appropriate ensemble size need not coincide with the number of trees used to generate the data. Cross-validation offers a way to select this parameter, but requires repeated model fitting over candidate ensemble sizes.

A natural Bayesian approach is to treat the number of trees as an unknown parameter and assign it a prior, analogous to Bayesian variable selection \citep{george1993variable}. Although posterior inference on ensemble complexity has theoretical support \citep{rovckova2020posterior}, efficient computation remains challenging. In particular, proposals that add or remove individual trees while holding the remaining ensemble fixed may have low acceptance probabilities, leading to poor mixing over ensemble sizes. Existing methods therefore either fix the count in practice \citep{linero2018bayesian}, replace sampling by a search over ensembles \citep{hernandez2018bayesian}, or learn the count inside a larger model in which each observation uses its own subset of trees \citep{battiston2026infinite}. We discuss these approaches in Section~\ref{Sec::22}.

We propose SizeBART, an extension of BART that estimates ensemble size jointly with the regression function. SizeBART introduces binary indicators that determine which trees in a finite pool contribute to the regression function, together with a prior on the number of active trees. Conditional on the active ensemble size, the regression model retains the usual BART specification. The resulting posterior therefore averages over BART models with different numbers of trees within a single fit. At the same time, the prior variance allocated to individual trees adapts to the active ensemble size, allowing the degree of shrinkage to vary with the posterior distribution of model complexity (Section~\ref{Sec::35}).

Similarly, we also develop an exact Markov chain Monte Carlo (MCMC) sampler that enables efficient posterior inference over ensemble sizes. By integrating out inactive trees, we obtain a collapsed posterior representation in which only the active trees and their number need to be updated. Each iteration updates the active trees as in standard BART, followed by a fixed number of proposals to add or remove a tree. Addition proposals are informed by the current residuals, while removal proposals allow the contribution of a deleted tree to be absorbed by the remaining ensemble. Consequently, the computational cost per iteration scales with the number of active trees only. 


We evaluate SizeBART through simulation studies involving regression functions of varying complexity. Across these settings, SizeBART generally improves predictive accuracy relative to BART with conventional fixed ensemble sizes and performs comparably to BART with ensemble size selected by cross-validation. 
As the underlying regression function becomes more complex, SizeBART adapts to its complexity by deploying more trees as needed (Section~\ref{Sec::4}). The computational gains are most pronounced for simple or weak signals, where the posterior favors smaller ensembles. In the motivating example, SizeBART selects an average of $16$ to $19$ active trees and achieves lower RMSE than any of the fixed-size BART fits (Figure~\ref{Fig::Motivating}). Across the simulation settings, SizeBART outperforms the conventional fixed-size implementations in all but one setting, while requiring only a single fit rather than a search over ensemble sizes (Section~\ref{Sec::4}).

We illustrate SizeBART in two applications with substantially different signal strengths (Section~\ref{Sec::5}). In the multiple myeloma application, routinely collected patient characteristics have limited predictive value for serum $\beta_2$-microglobulin at diagnosis. SizeBART uses approximately seven trees and achieves predictive accuracy comparable to linear regression and BART with $200$ trees, at a fraction of the computing time of the latter. In the California housing application, where the predictive signal is stronger and the regression function more complex, SizeBART deploys approximately $95$ trees, matches the predictive accuracy of BART with $200$ trees, and outperforms BART with $50$ trees in both accuracy and computing time. These applications illustrate the ability of SizeBART to adapt its ensemble size to the strength and complexity of the underlying signal.

The remainder of the paper is organized as follows. Section~\ref{Sec::2} reviews the role of ensemble size in BART and the computational challenges associated with learning it. Section~\ref{Sec::3} presents the proposed model and posterior computation. Section~\ref{Sec::4} reports simulation results, and Section~\ref{Sec::5} presents the two applications. Section~\ref{Sec::6} concludes with a discussion.

\section{Background}\label{Sec::2}

In this section, we review the BART prior and existing approaches to posterior inference with a random number of trees, focusing on the features relevant to SizeBART.

\subsection{Bayesian additive regression trees}\label{Sec::21}

Let $(\mathbf X_i,Y_i)_{i=1}^n$ denote observations from the regression model
\begin{equation}\label{Eq::SizeBART_observation}
Y_i=f(\mathbf X_i)+\varepsilon_i,\qquad \varepsilon_i\overset{\text{iid}}{\sim}N(0,\sigma^2),
\end{equation}
where $\mathbf X_i\in\mathbb R^p$ and $Y_i\in\mathbb R$. A regression tree partitions the covariate space through a sequence of binary splitting rules and assigns a constant value to each terminal node. Let $\mathbf T$ denote a binary regression tree defined by its splitting rules, and let $\boldsymbol\mu$ denote the corresponding terminal-node parameters. We write $g(\mathbf x;\mathbf T,\boldsymbol\mu)$ for the terminal-node value associated with $\mathbf x$. BART represents the regression function as
\begin{equation}\label{Eq::BART_f}
f(\mathbf x)=\sum_{m=1}^{M}g(\mathbf x;\mathbf T_m,\boldsymbol\mu_m),
\end{equation}
where $M$ is fixed in advance \citep{chipman1998bayesian,chipman2010bart}.

The tree prior favors shallow trees and assigns independent $N(0,\sigma_\mu^2/M)$ distributions to the terminal-node parameters, where $\sigma_\mu^2$ is calibrated from the observed response range. This scaling gives $f(\mathbf x)$ prior variance $\sigma_\mu^2$ for any fixed $M$, while the distribution of individual-tree contributions depends on ensemble size. As $M$ increases, the induced prior on the regression function approaches a Gaussian process with covariance determined by the tree prior \citep{linero2017review}. The residual variance $\sigma^2$ follows a scaled inverse-$\chi^2$ prior. Posterior inference uses Bayesian backfitting, which updates each tree conditional on the partial residuals obtained from the remaining ensemble.

In standard BART, the number of trees $M$ is fixed in advance. \citet{chipman2010bart} recommend $M=200$ as a default and report that predictive performance is relatively insensitive to ensemble size once sufficiently many trees are included. However, the choice of $M$ affects both regularization and computational cost. Since the prior variance of each terminal-node parameter is inversely proportional to $M$, the ensemble size determines the degree of shrinkage applied to individual trees. Moreover, each Markov chain Monte Carlo (MCMC) iteration updates all $M$ trees, making computational cost approximately linear in ensemble size. The proposed SizeBART model (formalized in Section \ref{Sec::3}) treats $M$ as unknown, allowing the data to inform both ensemble size and the corresponding degree of shrinkage.

\subsection{Ensembles of random size}\label{Sec::22}

Bayesian inference over models of different dimensions is well established in variable selection \citep{george1993variable} and reversible jump Markov chain Monte Carlo \citep{green1995reversible}. For tree ensembles, random-size priors have been studied theoretically, with posterior contraction results establishing adaptation to unknown function smoothness and sparsity \citep{rovckova2020posterior,liu2021variable}. Computational approaches include the reversible jump sampler of \citet{chakraborty2016bayesian} for seemingly unrelated regression. However, \citet{linero2018bayesian} report poor mixing of ensemble size under reversible jump and recommend fixing the number of trees in practice. BART-BMA instead uses a greedy search over candidate ensembles with approximate Bayesian model averaging \citep{hernandez2018bayesian}.

A related approach is infinite BART \citep{battiston2026infinite}, which uses an Indian buffet process prior to allow different observations to depend on different subsets of an unbounded collection of trees. Its primary objective is to model observation-specific heterogeneity in tree contributions, although BART with an unknown number of trees arises as a limiting case. This differs from the objective of SizeBART, which learns a common ensemble size while retaining the standard BART model conditional on that size.

Two computational difficulties arise when sampling the number of trees. First, the trees jointly represent the regression function, making proposals that add or remove a single tree difficult to accept. Adding a tree while holding the remaining ensemble fixed may provide little improvement in fit, whereas removing a tree can leave part of the fitted function unexplained until the other trees adjust. These proposals can consequently lead to slow mixing over ensemble sizes. Second, the minimum terminal-node size imposed in many BART implementations makes the normalizing constant of the tree prior depend on the observed covariate design. Although this constant cancels in fixed-size BART updates, it enters posterior comparisons between ensembles of different sizes. Existing computational improvements, including more efficient tree proposals \citep{pratola2016efficient} and tree-regrowing algorithms \citep{he2019xbart}, address aspects of posterior computation while retaining a fixed ensemble size.

SizeBART addresses these difficulties by introducing tree-level inclusion indicators within a finite pool of $M_{\max}$ candidate trees. The number of active trees follows a Beta--Binomial prior, analogous to the prior on model size in Bayesian variable selection. Conditional on the active ensemble size, the model retains the standard BART prior, including the scaling of terminal-node variance by the number of active trees. Inactive trees can be integrated out exactly, so posterior computation involves only the active ensemble. The sampler also uses auxiliary counts to avoid evaluating the design-dependent normalizing constant and joint tree updates that allow the remaining ensemble to adjust when trees are added or removed (Section~\ref{Sec::3}).

Unlike infinite BART \citep{battiston2026infinite}, SizeBART assigns each tree a single inclusion indicator shared across all observations. Conditional on the number of active trees, the resulting model is therefore BART with that ensemble size. We establish posterior invariance of the proposed sampler and examine its mixing over ensemble sizes in Section~\ref{Sec::45}. The two methods also differ in their prior scaling and computational requirements. In SizeBART, the terminal-node variance is $\sigma_\mu^2/M$, where $M$ is the active ensemble size, allowing shrinkage to adapt as the count changes. Infinite BART instead specifies the terminal-node variance independently of the number of trees and updates observation-specific tree indicators. 


\section{Tree-selection BART}\label{Sec::3}

This section introduces the SizeBART model, describes the posterior computation, and presents results on predictive performance and the interpretation of ensemble size.

\subsection{The model}\label{Sec::31}

SizeBART extends the standard BART model by treating the number of trees as unknown. We consider a finite pool of $M_{\max}$ candidate trees and introduce binary indicators to determine which trees contribute to the regression function. Specifically, we replace \eqref{Eq::BART_f} with
\begin{equation}\label{Eq::SizeBART_f}
f(\mathbf x)=\mu_0+\sum_{m=1}^{M_{\max}}w_m\,g(\mathbf x;\mathbf T_m,\boldsymbol\mu_m),
\end{equation}
where $w_m\in\{0,1\}$ indicates whether tree $m$ is active, $M_{\max}$ is a prespecified upper bound on ensemble size, typically $200$, and $\mu_0$ is an intercept. The number of active trees is given by
\begin{equation}\label{Eq::Meff}
M_{\mathrm{eff}}=\sum_{m=1}^{M_{\max}}w_m.
\end{equation}
Conditional on the inclusion indicators, only active trees contribute to the regression function.

As in the \texttt{BART} package \citep{sparapani2021nonparametric}, we center the responses at their sample mean $\bar Y$ and add $\bar Y$ back to posterior predictions. The intercept $\mu_0$ therefore represents a deviation from the sample mean. Its inclusion is particularly important because SizeBART allows an empty ensemble ($M_{\mathrm{eff}}=0$). In this case, the regression function reduces to the constant $\mu_0$ on the centered scale, with uncertainty in its level of order $\sigma/\sqrt n$. Without an intercept, the empty ensemble would instead yield the fixed prediction $\bar Y$, without accounting for uncertainty in the overall mean (Section~\ref{Appendix::B::Empty} of the supplementary material).

\subsection{Priors}\label{Sec::32}

We retain the standard BART priors on tree structures, terminal-node parameters, and residual variance, and introduce priors on the tree inclusion indicators and intercept. The main differences from standard BART arise from the dependence of the terminal-node variance on the number of active trees and the normalization of the tree prior when ensemble size is unknown.

We assign a hierarchical Bernoulli prior to the tree inclusion indicators,
\begin{equation}\label{Eq::Hierarchical_prior_W}
w_m\mid\theta\overset{\text{iid}}{\sim}\mathrm{Bernoulli}(\theta),
\qquad
\theta\sim\mathrm{Beta}(a_\theta,b_\theta).
\end{equation}
Integrating out $\theta$ induces a Beta--Binomial prior on $M_{\mathrm{eff}}$, which we denote by $\mathrm{BB}(M)$. The hierarchical specification allows greater prior dispersion in ensemble size than a fixed inclusion probability. For example, with $M_{\max}=200$ and $\theta=1/6$, the fixed-probability specification assigns $90\%$ of its prior mass to ensembles containing between $25$ and $42$ trees. Our default $(a_\theta,b_\theta)=(1,5)$ gives the same prior mean of approximately $33$ trees but a wider $90\%$ prior interval of $2$ to $91$ trees, with probability $0.24$ assigned to ensembles containing at most ten trees. We examine sensitivity to this prior in Section~\ref{Sec::43}.

We use the branching-process prior of \citet{chipman1998bayesian}, under which a node at depth $d$ splits with probability $\alpha(1+d)^{-\beta}$, with $(\alpha,\beta)=(0.95,2)$. Conditional on splitting, the splitting variable and cut-point are selected uniformly from their available choices. As in standard BART implementations, candidate cut-points are specified before observing the responses, yielding a finite collection of possible tree structures. We denote this prior by $\pi^{\mathrm R}$.

We further restrict each terminal node to contain at least $n_{\min}=5$ observations. Let $\mathcal A_{\mathbf X}$ denote the set of admissible trees under the observed design $\mathbf X=(\mathbf X_1,\ldots,\mathbf X_n)$. The prior on admissible tree structures is
\begin{equation}\label{Eq::TreePrior}
\pi_{\mathbf X}(\mathbf T)
=
\frac{\pi^{\mathrm R}(\mathbf T)\,
\indic\{\mathbf T\in\mathcal A_{\mathbf X}\}}
{Z_{\mathbf X}},
\qquad
Z_{\mathbf X}=\pi^{\mathrm R}(\mathcal A_{\mathbf X}).
\end{equation}
The normalizing constant $Z_{\mathbf X}$ depends on the covariate design but not on the responses and is generally unavailable in closed form. Although it cancels from posterior updates conditional on a fixed ensemble size, it must be accounted for when the number of active trees changes. We address this issue through an exact auxiliary-count construction in Section~\ref{Sec::3.3}. Section~\ref{Appendix::C::Cutpoints} of the supplementary material provides the full specification of $\pi^{\mathrm R}$. We denote the single-node tree, or \emph{stump}, by $\mathbf T_\circ$. Since the stump is admissible whenever $n\ge n_{\min}$, which we assume throughout, $Z_{\mathbf X}\ge 1-\alpha>0$.

Conditional on $M_{\mathrm{eff}}=M\ge1$, the terminal-node parameters of the active trees are independent, with
\begin{equation}\label{Eq::LeafPrior}
\mu_{mk}\mid M_{\mathrm{eff}}=M
\sim N(0,\tau_M^2),
\qquad
\tau_M^2=\sigma_\mu^2/M.
\end{equation}
This specification preserves the standard BART scaling, with the fixed ensemble size replaced by the number of active trees. Consequently, the active ensemble contributes prior variance $\sigma_\mu^2$ to $f(\mathbf x)$ for any $M\ge1$, while the shrinkage applied to individual-tree contributions varies with ensemble size. Following the usual BART calibration, we set $\sigma_\mu^2=c\,\sigma_{\mu,0}^2$, where $\sigma_{\mu,0}=(Y_{\max}-Y_{\min})/4$, with default $c=1$. We assess sensitivity to this scaling in Section~\ref{Sec::43}.

We assign the intercept a $N(0,\sigma_{\mathrm{int}}^2)$ prior, with $\sigma_{\mathrm{int}}^2=\sigma_{\mu,0}^2$. For the residual variance, we use the standard BART specification
\[
\sigma^{-2}\sim\mathrm{Gamma}(\nu/2,\nu\lambda/2),
\]
with $\nu=3$ and $\lambda$ calibrated so that $\Pr(\sigma<\hat\sigma)=0.9$, where $\hat\sigma$ is the residual standard deviation from a linear regression. We denote the induced prior density of $\sigma^2$ by $p(\sigma^2)$. As in standard BART, the hyperparameters $\sigma_\mu^2$, $\sigma_{\mathrm{int}}^2$, and $\lambda$ are calibrated once from the observed data and held fixed during posterior computation.

\paragraph{Bayesian model averaging interpretation.}
Conditional on $M_{\mathrm{eff}}=k$, SizeBART has the same prior specification as BART with $k$ trees and an additional intercept. The full model therefore averages over ensemble sizes $k=0,\ldots,M_{\max}$, with prior probabilities $\mathrm{BB}(k)$. The posterior probability of each ensemble size is proportional to its prior probability multiplied by the corresponding marginal likelihood (Proposition~\ref{Thm:NoRegret}(a)). Thus, posterior inference accounts for uncertainty in both the number of contributing trees and the associated degree of shrinkage.

\subsection{Posterior computation}\label{Sec::3.3}

Posterior computation in SizeBART exploits the fact that only active trees contribute to the likelihood. Conditional on $w_m=0$, the corresponding tree structure and terminal-node parameters retain their prior distributions. We therefore integrate out the inactive trees and the inclusion probability $\theta$, obtaining a collapsed posterior that depends only on the active ensemble, the intercept, and the residual variance. This marginalization is exact and allows posterior computation without explicitly updating the inactive trees. Proposition~\ref{Prop:Collapsed} establishes the resulting representation.

\begin{prop}[Collapsed representation]\label{Prop:Collapsed}
Under model~\eqref{Eq::SizeBART_f} with the priors in Section~\ref{Sec::32}, let $M=M_{\mathrm{eff}}$ and let $\mathcal E=\big((\mathbf T_1,\boldsymbol\mu_1),\ldots,(\mathbf T_M,\boldsymbol\mu_M)\big)$ denote the active trees, ordered by their original labels. The posterior density of $(M,\mathcal E,\mu_0,\sigma^2)$, with respect to counting measure on $M$ and the tree structures and Lebesgue measure on the terminal-node parameters, $\mu_0$, and $\sigma^2$, is
\begin{multline}\label{Eq::CollapsedTarget}
\pi(M,\mathcal E,\mu_0,\sigma^2\mid Y)
\propto
\mathrm{BB}(M)
\prod_{m=1}^M
\Big\{
\pi_{\mathbf X}(\mathbf T_m)
\prod_{k=1}^{K_m}\phi(\mu_{mk};0,\tau_M^2)
\Big\}\\
\times
\prod_{i=1}^n
\phi\Big(
Y_i;
\mu_0+\sum_{m=1}^M
g(\mathbf X_i;\mathbf T_m,\boldsymbol\mu_m),
\sigma^2
\Big)
\phi(\mu_0;0,\sigma_{\mathrm{int}}^2)\,p(\sigma^2),
\end{multline}
where $\phi(\cdot\,;a,v)$ denotes the $N(a,v)$ density, $K_m$ is the number of terminal nodes in $\mathbf T_m$, and
\[
\mathrm{BB}(M)
=
\binom{M_{\max}}{M}
\frac{B(a_\theta+M,\,b_\theta+M_{\max}-M)}
{B(a_\theta,b_\theta)}.
\]
The density is invariant under permutations of the active trees. Furthermore,
$\theta\mid M,\mathcal E,\mu_0,\sigma^2,Y
\sim
\mathrm{Beta}(a_\theta+M,b_\theta+M_{\max}-M),$
and, conditional on $M$, the active labels are uniformly distributed over all subsets of $\{1,\ldots,M_{\max}\}$ of size $M$. Consequently, the collapsed representation induces the same joint posterior distribution of $(M_{\mathrm{eff}},f,\sigma^2,\theta)$ as the original model with $M_{\max}$ candidate trees.
\end{prop}

\begin{proof}
See Section~\ref{Appendix::C::Collapsed} of the supplementary material.
\end{proof}

Proposition~\ref{Prop:Collapsed} provides a posterior representation in which the original tree labels are marginalized out and the active ensemble has random size. Posterior sampling therefore proceeds over ensembles of varying dimensions. We next describe how the sampler addresses the two computational difficulties discussed in Section~\ref{Sec::22}.

\paragraph{Removing the normalizing constant.}
Metropolis--Hastings updates that modify an existing tree leave the number of active trees unchanged, so the factors involving $Z_{\mathbf X}$ in \eqref{Eq::CollapsedTarget} cancel from the acceptance probability. However, birth and death moves change the number of active trees and consequently involve the unknown normalizing constant. To avoid evaluating $Z_{\mathbf X}$, we introduce an auxiliary-variable construction based on rejection sampling from the unrestricted tree prior $\pi^{\mathrm R}$.

Since $Z_{\mathbf X}$ is the probability that a tree drawn from $\pi^{\mathrm R}$ belongs to the admissible set $\mathcal A_{\mathbf X}$, the number of draws required to obtain an admissible tree follows a geometric distribution,
$p_Z(g)=Z_{\mathbf X}(1-Z_{\mathbf X})^{g-1},\ g=1,2,\ldots$.
This distribution can be sampled without evaluating $Z_{\mathbf X}$. For each active tree, we introduce an auxiliary count $G_m$ with the size-biased distribution
$\varsigma(g)=gZ_{\mathbf X}p_Z(g).$
The auxiliary counts do not enter the likelihood or the regression function. We define the extended posterior
\begin{equation}\label{Eq::ExtendedTarget}
\tilde\pi(M,\mathcal E,\mathbf G,\mu_0,\sigma^2\mid Y)
=
\pi(M,\mathcal E,\mu_0,\sigma^2\mid Y)
\prod_{m=1}^M\varsigma(G_m),
\end{equation}
which recovers the collapsed posterior \eqref{Eq::CollapsedTarget} upon marginalization over $\mathbf G$. The construction eliminates the unknown normalizing constant from the tree-specific factors because
\[
\pi_{\mathbf X}(\mathbf T_m)\varsigma(G_m)
=
\pi^{\mathrm R}(\mathbf T_m)
\indic\{\mathbf T_m\in\mathcal A_{\mathbf X}\}
G_m p_Z(G_m).
\]
The remaining factor $p_Z(G_m)$ can be canceled against the proposal probability by generating the auxiliary count through rejection sampling. Consequently, the birth move introduces a new tree and its auxiliary count without requiring evaluation of $Z_{\mathbf X}$, while the corresponding death move includes an additional factor $1/G_u$ for the removed tree $u$. These updates preserve the extended posterior exactly, as established in Section~\ref{Appendix::BirthDeath} of the supplementary material.

\paragraph{Moves between ensembles of different sizes.}
Birth and death proposals that leave the existing trees unchanged can have low acceptance probabilities because adding or removing a tree may substantially alter the fitted regression function. To improve mixing over ensemble sizes, we introduce proposals that jointly modify the ensemble and redistribute the fitted contributions among trees.

A \emph{partner move} adds or removes a tree while simultaneously updating the terminal-node parameters of an existing tree. This allows the existing tree to compensate for the removal of another tree or redistribute part of its contribution to a newly added tree. A \emph{graft move} transfers a split between an existing tree and a new single-split tree, allowing the ensemble size to change while the two trees can still represent the fit of the original tree when the transferred split occurs only once. We also incorporate stump birth and death proposals into the individual-tree updates. Since the constant contribution of a stump can be absorbed into the terminal-node parameters of any existing tree, the corresponding acceptance ratio contains no factor that vanishes with increasing sample size. These proposals also reuse the sufficient statistics computed during the tree update, reducing their additional computational cost (Sections~\ref{Appendix::PartnerBD} and~\ref{Appendix::ScanStump} of the supplementary material). All proposals are constructed to preserve the extended posterior \eqref{Eq::ExtendedTarget}.

Algorithm~\ref{Alg::SizeBART_MCMC} summarizes one MCMC iteration. Section~\ref{Appendix::C} of the supplementary material gives the proposal and acceptance probabilities and proves invariance and convergence of ergodic averages from every starting state on the stated support.

\begin{algorithm}[!ht]
\caption{One iteration of the SizeBART sampler.}
\label{Alg::SizeBART_MCMC}
\begin{algorithmic}[1]\small
\Require Data $(\mathbf{X},Y)$, the priors of Section~\ref{Sec::32}, the tuning constants in Section~\ref{Appendix::C::Implementation} of the supplementary material, number of iterations $Q$, burn-in $B$, and thinning interval $t$.
\State Center $Y$ at $\bar Y$, construct the cut-points, and start from $\lceil M_{\max}a_\theta/(a_\theta+b_\theta)\rceil$ stumps with zero leaf values and $G_m=1$, $\mu_0=0$, and $\sigma^2=\hat\sigma^2$.
\Statex \textit{Every accepted birth simulates the count $G^*$ of the new tree, and every death of tree $u$ includes the factor $1/G_u$.}
\For{$q=1,\ldots,Q$}
    \State If $q\le\lfloor B/2\rfloor$ (count warm-up), disable all count-changing moves. Otherwise, enable the partner moves with probability $1-\varepsilon_p$.
    \Statex \hspace{\algorithmicindent}\textit{(i) Backfitting}
    \For{each active tree $m$ in turn}
        \State Update $\mathbf{T}_m$ by grow, prune, change, or cut-point redraw with $\boldsymbol{\mu}_m$ integrated out, and after the warm-up redraw internal cut-points. Then draw $\boldsymbol{\mu}_m$.
        \State If partner moves are enabled, propose $H_S$ stump births or deaths with tree $m$ as the partner.
    \EndFor
    \Statex \hspace{\algorithmicindent}\textit{(ii) Count-changing moves, after the warm-up}
    \State Propose $H$ births or deaths of single trees and, if enabled, $H_p$ partner or graft moves.
    \Statex \hspace{\algorithmicindent}\textit{(iii) Noise variance and intercept}
    \State Draw $\sigma^2$, then $\mu_0$, then one level shift between $\mu_0$ and each tree (Section~\ref{Appendix::C::Sigma} of the supplementary material).
    \State If $q>B$ and $(q-B)\bmod t=0$, store $f$, predictions, $M_{\mathrm{eff}}$, $\sigma^2$, and a draw of $\theta\sim\mathrm{Beta}(a_\theta+M_{\mathrm{eff}},b_\theta+M_{\max}-M_{\mathrm{eff}})$.
\EndFor
\end{algorithmic}
\end{algorithm}

\paragraph{Initialization, warm-up, and computational cost.}
We initialize all trees as stumps, with the initial ensemble size set to the prior mean, rounded up to the nearest integer. Under the default specification, this gives $\lceil M_{\max}a_\theta/(a_\theta+b_\theta)\rceil=\lceil200/6\rceil=34$ trees. We hold the ensemble size fixed during the first half of burn-in to allow the trees to develop before introducing birth and death moves. Without this initialization period, the sampler may remove stumps before they capture meaningful variation in the response, potentially leading to slow exploration of larger ensembles. A similar strategy is used in the \texttt{BART} package \citep{sparapani2021nonparametric}, which delays updates of the DART splitting probabilities \citep{linero2018bayesianDART} until halfway through burn-in. This initialization affects the starting state of the full sampler but does not alter its stationary distribution (Section~\ref{Appendix::C::Implementation} of the supplementary material). Each active-tree update requires $O(n)$ operations, giving a computational cost of $O(nM_{\mathrm{eff}})$ per iteration, compared with $O(nM)$ for standard BART with $M$ fixed trees. The additional count-changing proposals require $O(n)$ operations each, with a fixed number of such proposals per iteration, plus $O(np)$ operations once per iteration to tabulate the residual sums over all root splits that the birth proposal uses (Section~\ref{Appendix::BirthDeath} of the supplementary material). When we condition on the ensemble size, the sampler omits birth and death moves and retains the within-size updates (Section~\ref{Appendix::C::FixedSize} of the supplementary material).

\subsection{Posterior inference on ensemble size}\label{Sec::3.4}

We examine two properties of posterior inference on ensemble size: (i) the predictive cost of averaging over different numbers of trees, and (ii) the interpretation of the posterior distribution of $M_{\mathrm{eff}}$. The results are conditional on the observed design and fixed hyperparameters, and require only positive hyperparameters and $n\ge n_{\min}$. They impose no assumptions on the data-generating distribution. Proofs are provided in Section~\ref{Appendix::B} of the supplementary material.

For $k=0,\ldots,M_{\max}$, let $m_k(Y)$ denote the marginal likelihood conditional on $M_{\mathrm{eff}}=k$, obtained by integrating over the tree structures, terminal-node parameters, intercept, and residual variance (equation~\eqref{Eq::EvidenceApp} in Section~\ref{Appendix::B} of the supplementary material). The marginal likelihood under SizeBART is $m(Y)=\sum_k\mathrm{BB}(k)m_k(Y)$.

\begin{prop}[Bounded cost of averaging over ensemble sizes]\label{Thm:NoRegret}
Consider model~\eqref{Eq::SizeBART_f} with the priors of Section~\ref{Sec::32}. Fix the full design $\mathbf X$, the candidate cut-points, and the upper bound $M_{\max}$. Assume $1\le n_{\min}\le n$, $0<\alpha<1$, $\beta>0$, and $a_\theta,b_\theta,\sigma_\mu^2,\sigma_{\mathrm{int}}^2,\nu,\lambda>0$. These conditions give positive prior probability to the stump and to every ensemble size. Then, for every $k\in\{0,\ldots,M_{\max}\}$ and response vector $Y$,
\begin{enumerate}
\item[(a)] $\Pi(M_{\mathrm{eff}}=k\mid Y)=\mathrm{BB}(k)m_k(Y)/m(Y)$, and hence $\log m(Y)\ge\log m_k(Y)+\log\mathrm{BB}(k)$.
\item[(b)] For any distribution $P_0$ of $Y$ conditional on the design,
\[
\mathrm{KL}(P_0\,\|\,M^{(n)})
\le
\mathrm{KL}(P_0\,\|\,M_k^{(n)})
+\log\{1/\mathrm{BB}(k)\},
\]
where $M^{(n)}$ and $M_k^{(n)}$ have densities $m$ and $m_k$, respectively.
\item[(c)] For any ordering of the observations,
\[
\sum_{i=1}^n-\log m(Y_i\mid Y_{1:i-1})
\le
\sum_{i=1}^n-\log m_k(Y_i\mid Y_{1:i-1})
+\log\{1/\mathrm{BB}(k)\}.
\]
\end{enumerate}
\end{prop}

\begin{proof}
See Section~\ref{Appendix::B} of the supplementary material.
\end{proof}

Proposition~\ref{Thm:NoRegret} bounds the cumulative log predictive loss of SizeBART relative to any fixed ensemble size $k$ by $\log\{1/\mathrm{BB}(k)\}$. Under the default prior with $M_{\max}=200$, this bound ranges from $3.7$ to $3.9$ for $k\le10$ and equals $4.8$ for $k=50$. For $k\le10$, the corresponding bound per observation is at most $0.003$ when $n=1500$ and $0.009$ when $n=424$. This is a standard property of Bayesian model averaging over a finite collection of models \citep{hoeting1999bayesian,cesabianchi2006prediction}. The result compares SizeBART with fixed-size versions of the same model under exact posterior predictive log loss, and does not imply a corresponding bound on RMSE or account for Monte Carlo error.

The posterior distribution of ensemble size requires careful interpretation because different ensembles can represent the same regression function. For example, adding a stump and adjusting the terminal-node parameters of the remaining trees may leave the fitted function unchanged. In the simplest case, a single stump contributes a constant that can be absorbed into the intercept, so any function represented by an empty ensemble can also be represented by one tree. Proposition~\ref{Thm:Redundancy} in Section~\ref{Appendix::B::Empty} of the supplementary material establishes that, for any response vector, the posterior odds of one tree versus none are bounded below by the prior odds $\mathrm{BB}(1)/\mathrm{BB}(0)$ multiplied by $(1-\alpha)\{\sigma_{\mathrm{int}}^2/(\sigma_{\mathrm{int}}^2+\sigma_\mu^2)\}^{1/2}$. Under the default specification, the final factor is $1/\sqrt{2}$ and the multiplier of the prior odds is $0.05/\sqrt{2}$.. Consequently, the posterior probability of an empty ensemble cannot approach one.

A similar redundancy arises when an ensemble contains $k\ge1$ trees, since the contribution of an additional stump can be absorbed into the terminal-node parameters of the existing trees. However, the resulting posterior support for an ensemble of $k+1$ trees depends on the number of terminal nodes and their parameter values relative to the prior. This support may be appreciable for small trees with moderate terminal-node values but can diminish for larger ensembles or stronger signals. Thus, the lower bound derived for the empty ensemble does not yield a comparable general bound for larger ensembles. We therefore interpret $M_{\mathrm{eff}}$ as the posterior-supported ensemble size under the specified prior, rather than the number of trees in the data-generating function. This redundancy also motivates the partner and stump moves described in Section~\ref{Sec::3.3}.

\paragraph{Sources of predictive and computational gains}\label{Sec::35}
SizeBART reduces computational cost by integrating out inactive trees. Each MCMC iteration updates only the $M_{\mathrm{eff}}$ active trees, with computational cost of order $nM_{\mathrm{eff}}$, apart from the additional count-changing proposals. The savings are therefore greatest when the posterior favors small ensembles. Predictive performance, on the other hand, depends on the corresponding adaptation of the terminal-node prior. Under \eqref{Eq::LeafPrior}, the prior variance of each terminal-node parameter is $\sigma_\mu^2/M_{\mathrm{eff}}$. For example, when $M_{\mathrm{eff}}=4$, the prior standard deviation is $\sigma_\mu/2$, compared with approximately $\sigma_\mu/14$ under BART with $200$ trees. Smaller ensembles thus permit larger individual-tree contributions, which can be advantageous for regression functions with relatively few sharp changes. For more complex functions, the posterior can favor larger ensembles with stronger shrinkage of individual trees.


\section{Simulation studies}\label{Sec::4}

\subsection{Overview}\label{Sec::41}

We conduct four simulation studies to evaluate the predictive performance, computational efficiency, prior sensitivity, and MCMC mixing of SizeBART. Study~1 (Section~\ref{Sec::42}) compares SizeBART with fixed-size BART, BART with ensemble size selected by cross-validation, and infinite BART \citep{battiston2026infinite}. We consider four regression functions with varying complexity, ranging from a piecewise-constant function that can be represented by a few trees to the Friedman function, which requires more trees to approximate its smooth components. We assess whether the posterior ensemble size adapts to these differences while maintaining predictive accuracy and reducing computation time. Study~2 (Section~\ref{Sec::44}) examines computational efficiency as the sample size increases to $50{,}000$. Study~3 (Section~\ref{Sec::43}) evaluates sensitivity to the inclusion prior, terminal-node prior scale, and upper bound $M_{\max}$. Study~4 (Section~\ref{Sec::45}) assesses MCMC mixing for ensemble size and its implications for predictive inference.

Section~\ref{Appendix::D} of the supplementary material provides the simulation settings, replication details, and random seeds. Unless otherwise specified, we fit SizeBART with $M_{\max}=200$ using a single MCMC chain, with four chains in Study~4. Each chain consists of $1000$ burn-in iterations followed by $5000$ iterations, retaining every fifth draw. We fit standard BART using \texttt{dbarts} \citep{dorie2020dbarts} with the same MCMC schedule and default priors. All fits use a single processor core, and computation times include prediction at the test points. We evaluate predictive accuracy using the root mean squared error (RMSE) of the posterior mean relative to the true regression function, expressed as a ratio to BART with $200$ trees (BART-200), the default recommended by \citet{chipman2010bart}.

To assess what is gained by learning ensemble size, we also fit SizeBART conditional on $M_{\mathrm{eff}}=k$. We disable moves that change the number of trees and retain the prior and backfitting updates for the $k$ trees. Individual trees can still grow or shrink to stumps. We label the fit with $k$ trees Fix-$k$, so that Fix-50 and Fix-200 denote the fits with $k=50$ and $k=200$, respectively.

The comparison with \texttt{dbarts} also reflects differences in model specification and computation. Our implementation includes an intercept $\mu_0$, requires at least $n_{\min}=5$ observations per terminal node, and uses a slightly different cut-point grid. It uses grow, prune, change, and cut-point redraw moves, together with a level-shift move between the intercept and each tree (Sections~\ref{Appendix::TreeUpdate} and~\ref{Appendix::C::Sigma} of the supplementary material). The \texttt{dbarts} sampler uses birth, death, swap, and change moves \citep{dorie2020dbarts}.

\subsection{Study 1: Predictive accuracy and computing time}\label{Sec::42}

In this study, we compare the predictive accuracy and computing time of SizeBART with standard BART and with fits that hold ensemble size fixed in our implementation. We consider four regression functions. The first is the Friedman function \citep{friedman1991multivariate},
\begin{equation}\label{Eq::SimDGMFriedman}
f_0(\mathbf x)=10\sin(\pi x_1x_2)+20(x_3-0.5)^2+10x_4+5x_5,
\end{equation}
with ten independent uniform covariates, five of which are irrelevant (noise), and $\sigma\in\{0.5,1,2\}$. The remaining three functions are standardized functions of $20$ independent uniform covariates, with signal-to-noise ratios of $2$ and $10$. These include a piecewise-constant function of four covariates, a smooth additive function of three covariates, and a localized function with a narrow bump and an interaction (Section~\ref{Appendix::D::Prediction} of the supplementary material). The functions differ in the number of trees needed to approximate them. We consider $n\in\{1500,5000\}$, giving $18$ settings with $200$ replications each.

We compare SizeBART with standard BART using $50$ and $200$ trees (BART-50 and BART-200), Fix-50, Fix-200, and a fit from the same implementation with ensemble size selected by five-fold cross-validation over $\{25,50,100,150,200\}$ (CV fixed size). Because cross-validation requires $26$ fits per data set, we evaluate this method on the first $50$ replications.  The comparisons with Fix-50 and Fix-200 isolate the effect of learning ensemble size while retaining the same implementation.

\begin{figure}[t]
    \centering
    \includegraphics[width=\textwidth]{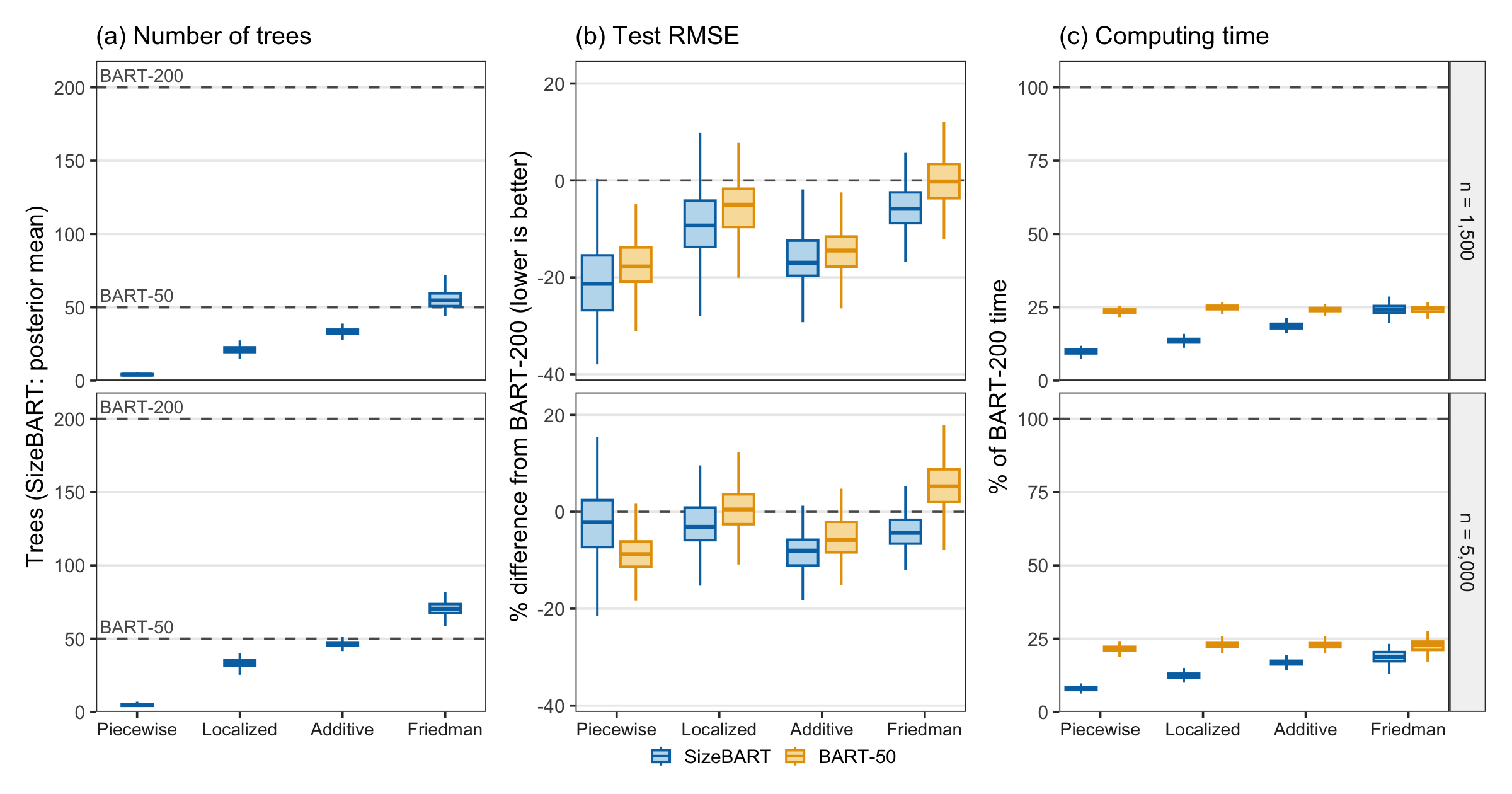}
    \caption{Adaptation of ensemble size to regression function complexity in Study~1. Results are shown for the Friedman function with $\sigma=2$ (signal-to-noise ratio approximately $6$) and the piecewise-constant, localized, and additive functions with signal-to-noise ratio $10$, ordered by the posterior mean ensemble size of SizeBART. (a) Posterior mean number of active trees, with dashed lines indicating BART-50 and BART-200. (b) Percentage difference in test RMSE relative to BART-200, with negative values indicating greater accuracy. (c) Single-core computing time as a percentage of that of BART-200. Dashed lines in (b) and (c) indicate BART-200. Box plots summarize $200$ replications per setting, with whiskers extending to $1.5$ times the interquartile range.}
    \label{Fig::Adaptation}
\end{figure}

Figure~\ref{Fig::Adaptation} illustrates how SizeBART adapts to the complexity of the underlying regression function. At $n=1500$, the posterior mean ensemble size, averaged across replications, increases from $4$ trees for the piecewise-constant function to $21$, $33$, and $55$ trees for the localized, additive, and Friedman functions, respectively. At $n=5000$, the corresponding ensemble sizes range from $5$ to $71$ trees (Figure~\ref{Fig::Adaptation}a). Across these eight settings, SizeBART achieves $2\%$--$21\%$ lower average RMSE than BART-200 while requiring $8\%$--$24\%$ of its computing time (Figures~\ref{Fig::Adaptation}b and~\ref{Fig::Adaptation}c). Within each setting, posterior mean ensemble sizes are relatively stable across replications, whereas differences in RMSE exhibit greater variability. Relative to BART-50, SizeBART achieves lower average RMSE in seven settings with comparable or shorter computing times in all eight. The exception in predictive accuracy is the piecewise-constant function at $n=5000$, for which BART-50 achieves $6\%$ lower RMSE. Overall, SizeBART adapts to regression function complexity by deploying more trees as needed while maintaining favorable predictive accuracy and computational efficiency. 

Across all $18$ settings (Table~\ref{Tab:PredRMSE} in Section~\ref{Appendix::D::Prediction} of the supplementary material), SizeBART has lower RMSE than BART-200, with improvements of $2\%$--$6\%$ for the Friedman function and up to $43\%$ for the piecewise-constant function. The relative performance of BART-50 and BART-200 depends on the regression function. BART-50 has up to $19\%$ higher RMSE for the Friedman function but up to $25\%$ lower RMSE for the piecewise-constant function. SizeBART outperforms both fixed sizes in $17$ settings. The exception is the piecewise-constant function with $n=5000$ and SNR $10$ discussed above. SizeBART also achieves the highest log predictive density for new responses, or is within about $0.005$ of the highest, in $15$ settings (Table~\ref{Tab:PredLPD} in Section~\ref{Appendix::D::Prediction} of the supplementary material).

We next compare SizeBART with methods that select a fixed ensemble size. Across the $18$ settings, CV fixed size has RMSE ranging from $8\%$ lower to $12\%$ higher than SizeBART. Retrospectively selecting the better of Fix-50 and Fix-200 gives at most a $3\%$ improvement in $15$ settings. The largest improvements are $4\%$ for the localized function and $9\%$ for the piecewise-constant function at $n=5000$ and SNR $10$. These comparisons suggest that averaging over ensemble sizes generally achieves accuracy close to that of a well-chosen fixed size, although the latter can perform better in some settings.

SizeBART requires $8\%$--$34\%$ of the computing time of BART-200 (Table~\ref{Tab:PredTime} in Section~\ref{Appendix::D::Prediction} of the supplementary material). The largest savings occur for the piecewise-constant function, where the posterior favors small ensembles. BART-50 consistently requires approximately one-quarter of the time of BART-200. SizeBART is faster than BART-50 for the piecewise-constant, additive, and localized functions. For the Friedman function, SizeBART requires $0.8$--$1.3$ times the computing time of BART-50 but achieves $5\%$--$17\%$ lower RMSE. Cross-validation over fixed ensemble sizes requires $15$--$68$ times as much computing time as SizeBART.

To assess performance under equal computing budgets, we consider the first $50$ replications of the six Friedman settings, where SizeBART provides the smallest computational savings. We allocate each method either one-quarter of or the full computing time of a standard BART-200 fit, adjusting the number of MCMC iterations accordingly (Section~\ref{Appendix::D::Prediction} of the supplementary material). At one-quarter of the budget, SizeBART achieves $2\%$--$6\%$ lower RMSE than BART-200 run for its full schedule. In contrast, reducing the BART-200 schedule to one-quarter of its usual computing time increases RMSE by $3\%$--$5\%$ (Table~\ref{Tab:EqualTime}). Thus, the predictive advantage of SizeBART persists when computing time is taken into account. Fix-200 also achieves $1\%$--$4\%$ lower RMSE than BART-200 run for its full schedule when allocated one-quarter of the computing time. It outperforms adaptive SizeBART in three of the six settings, suggesting that some of the improvement under equal computing budgets is attributable to implementation differences rather than adaptation of ensemble size.

We also compared SizeBART with infinite BART \citep{battiston2026infinite} using the first $50$ replications of four settings: the Friedman function with $n\in\{1500,5000\}$ and $\sigma=1$, and the piecewise-constant and additive functions with $n=1500$ and SNR $10$. We used the authors' code with both configurations considered in their paper (Section~\ref{Appendix::D::InfiniteBART} of the supplementary material). SizeBART achieved $3\%$--$21\%$ lower RMSE than both configurations across all four settings. Under the default configuration, infinite BART used approximately $100$ trees in each setting, with nearly all observations using every tree. Using the same data sets, MCMC schedule, and computing environment, each infinite BART fit required $6$--$43$ minutes, compared with $1.2$--$6.5$ seconds for SizeBART, although this difference may partly reflect the R implementation of infinite BART.

\subsection{Study 2: Computational scaling with sample size}\label{Sec::44}

The computational cost of SizeBART depends on both sample size and the number of active trees, which may increase with $n$. In this study, we examine how computing time scales with sample size using the Friedman function ($\sigma=1$) and the piecewise-constant and additive functions (signal-to-noise ratio $2$). For each function, we generate $20$ data sets at $n\in\{1000,5000,20000,50000\}$ and fit SizeBART, BART-50, and BART-200.

\begin{figure}[t]
    \centering
    \includegraphics[width=\textwidth]{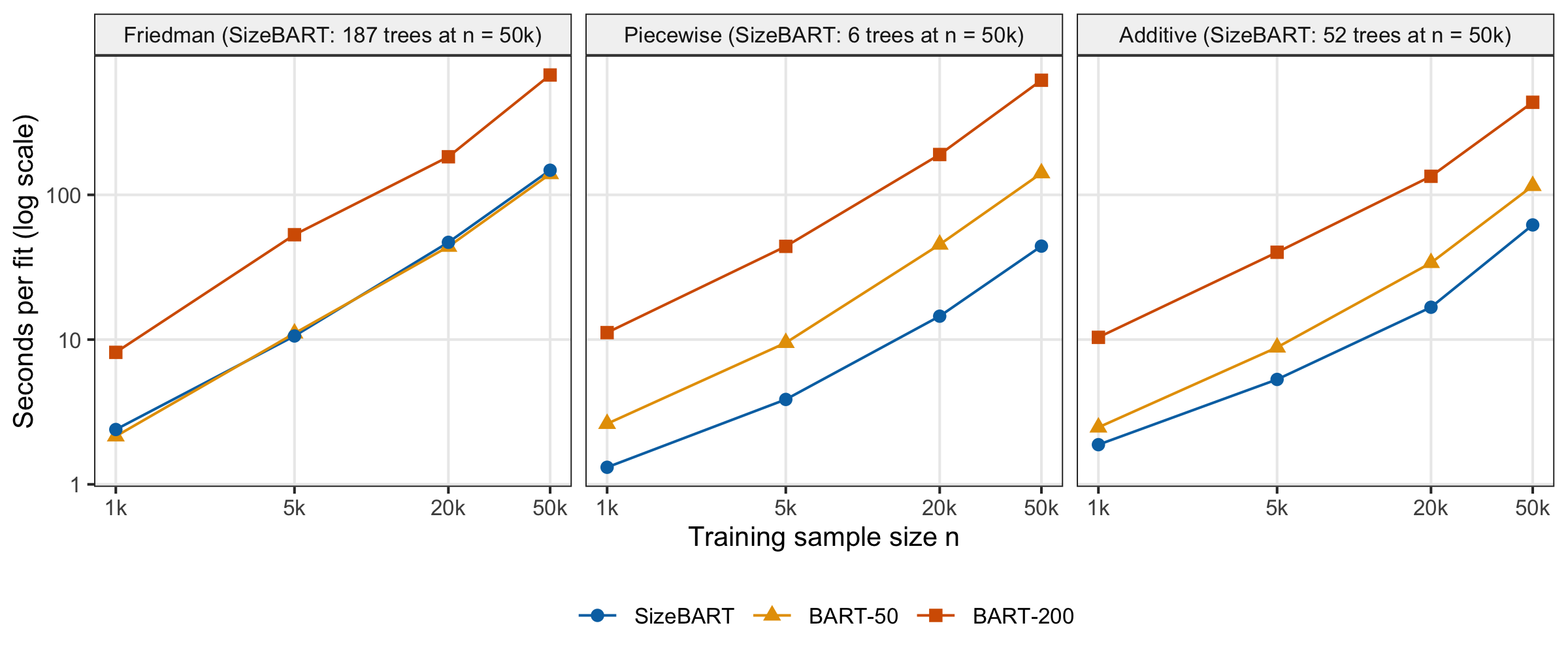}
    \caption{Single-core computing time per fit in Study~2, averaged over $20$ replications at each sample size, for the Friedman function ($\sigma=1$) and the piecewise-constant and additive functions (signal-to-noise ratio $2$). Panel titles report the posterior mean ensemble size under SizeBART at $n=50{,}000$. Both axes use logarithmic scales.}
    \label{Fig::Scaling}
\end{figure}

Figure~\ref{Fig::Scaling} shows that SizeBART retains its computational advantage as sample size increases. At $n=50{,}000$, SizeBART requires $44$--$148$ seconds per fit, compared with $7$--$11$ minutes for BART-200, while achieving comparable or lower RMSE across all sample sizes (Table~\ref{Tab:Scaling}). The savings depend on the posterior ensemble size. For the piecewise-constant function, SizeBART uses $4$--$6$ trees across sample sizes and requires only $7\%$ of the computing time of BART-200 at $n=50{,}000$. For the Friedman function, the posterior mean ensemble size increases from $69$ at $n=1000$ to $187$ at $n=50{,}000$. At the largest sample size, SizeBART requires approximately the same computing time as BART-50 but achieves $19\%$ lower RMSE. The proximity of the posterior mean to $M_{\max}=200$ also suggests that a larger upper bound may be appropriate for complex functions at large sample sizes (Section~\ref{Sec::43}).

These savings are particularly relevant when repeated model fitting is required, as in cross-validation, sensitivity analyses, and applications involving multiple outcomes. For example, in the multiple myeloma application (Section~\ref{Sec::5}), the $100$ cross-validation fits require $36$ seconds with SizeBART compared with eight minutes with BART-200. In the California housing application, the corresponding computing times are $48$ minutes and $4.9$ hours, respectively.

\subsection{Study 3: Sensitivity to prior specification and ensemble size bound}\label{Sec::43}

We assess sensitivity to the inclusion prior, terminal-node prior scale, and upper bound $M_{\max}$. Using the Friedman function with $n=1500$ and $\sigma=1$, we vary each specification separately across $500$ common simulated data sets (Section~\ref{Appendix::D::Sensitivity} of the supplementary material). Table~\ref{Tab:Sensitivity} in the supplementary material suggests that predictive accuracy is relatively insensitive to the inclusion prior. Across $16$ choices of $(a_\theta,b_\theta)$, corresponding to prior mean ensemble sizes ranging from $18$ to $182$, RMSE varies from $0.512$ to $0.516$, while the posterior mean ensemble size ranges from $76$ to $86$. Thus, substantial changes in the prior mean have relatively little effect on posterior inference in this setting.

The terminal-node prior scale, by contrast, has a greater influence. Reducing the variance multiplier to $c=0.25$ decreases RMSE by $7\%$, from $0.515$ to $0.480$, whereas increasing it to $c=16$ raises RMSE by $12\%$ and reduces the posterior mean ensemble size from $77$ to $49$. Although the scaling in \eqref{Eq::LeafPrior} adjusts shrinkage according to ensemble size, the overall prior variance remains a regularization parameter.

The upper bound matters primarily when it restricts the posterior ensemble size. With $M_{\max}=50$, the posterior concentrates near the bound and RMSE increases by $5\%$. Bounds between $200$ and $1000$ yield similar predictive accuracy with little additional computing time, since only active trees are updated. Because changing $M_{\max}$ while holding $(a_\theta,b_\theta)$ fixed also changes the induced prior on ensemble size, these comparisons reflect both effects. We recommend choosing $M_{\max}$ sufficiently large that the posterior ensemble size remains well below the bound.

\subsection{Study 4: Mixing of ensemble size and its effect on prediction}\label{Sec::45}

In this study, we examine MCMC mixing for $M_{\mathrm{eff}}$ and its effect on posterior prediction. The posterior mean can be expressed as
$\mathbb E\{f(\mathbf x)\mid Y\}
= \sum_k\pi_k f_k^\ast(\mathbf x),$
where $\pi_k=\Pi(M_{\mathrm{eff}}=k\mid Y)$ and $f_k^\ast(\mathbf x)=\mathbb E\{f(\mathbf x)\mid M_{\mathrm{eff}}=k,Y\}$. Suppose a chain adequately explores the conditional posterior at each ensemble size but estimates the mixing weights by $\hat\pi_k$. The resulting error in the posterior mean satisfies
\begin{equation}\label{Eq::Misweight}
\Big|\sum_k(\hat\pi_k-\pi_k)\,f_k^\ast(\mathbf x)\Big|
\le
\mathrm{TV}(\hat\pi,\pi)
\Big\{
\max_{k\in\mathcal K}f_k^\ast(\mathbf x)
-
\min_{k\in\mathcal K}f_k^\ast(\mathbf x)
\Big\},
\end{equation}
where $\mathrm{TV}(\hat\pi,\pi)=\frac12\sum_k|\hat\pi_k-\pi_k|$ and $\mathcal K$ contains the ensemble sizes supported by either distribution. The bound follows from $\sum_k(\hat\pi_k-\pi_k)=0$. Thus, poor mixing of ensemble size need not substantially affect prediction when the conditional posterior means are similar across supported sizes. We examine this relationship empirically.

We consider the Friedman function ($\sigma=1$) and the piecewise-constant and additive functions (signal-to-noise ratio $2$) from Study~1, with $n=1500$, $20$ new data sets per function, and $1000$ test points. For each data set, we run four chains initialized with $1$, $34$, $100$, and $200$ trees. The first two initializations use stumps, while the latter two draw trees from the prior. Each chain is run for $1$, $5$, and $20$ times the standard length, retaining $1000$ draws. We use the pooled draws from the four longest chains as the reference posterior. To assess variation across ensemble sizes, we fit the model conditional on each of $14$ ensemble sizes between $1$ and $200$ trees, with three independent seeds per size. We also fit BART-200 using four seeds to compare Monte Carlo variability in the fitted regression function. Further details are given in Section~\ref{Appendix::D::CountMixing} of the supplementary material.

\begin{table}[t]
\centering
\caption{Tree count and predictive accuracy across $20$ data sets per function in Study~4. For each data set, the reference fit pools posterior draws from four SizeBART chains, each run at $20$ times the standard length. Mean tree count is from this pooled fit. We report the median tree-count $\widehat R$ for four standard-length chains and the average increase in test RMSE for one such chain relative to the reference.}
\label{Tab:CountMixing}
\begin{tabular}{lrrr}
\toprule
Regression function & Mean tree count & Tree-count $\widehat R$ & \shortstack[r]{Increase in test RMSE\\relative to pooled reference} \\
\midrule
Friedman           & $75$  & $1.11$ & $3.5\%$ \\
Piecewise-constant & $4.2$ & $1.02$ & $1.9\%$ \\
Additive           & $20$  & $1.01$ & $1.0\%$ \\
\bottomrule
\end{tabular}
\end{table}

The four chains agree least closely on tree count for the Friedman function, which requires the largest ensemble on average (Table~\ref{Tab:CountMixing}). In $18$ of the $20$ Friedman data sets, the tree-count $\widehat R$ exceeds $1.05$ at the standard chain length. Its median decreases from $1.11$ to $1.04$ at five times the standard length and to $1.01$ at twenty times the standard length. Table~\ref{Tab:CountMixingFull} in the supplementary material gives the full diagnostics.

\begin{figure}[t]
    \centering
    \includegraphics[width=\textwidth]{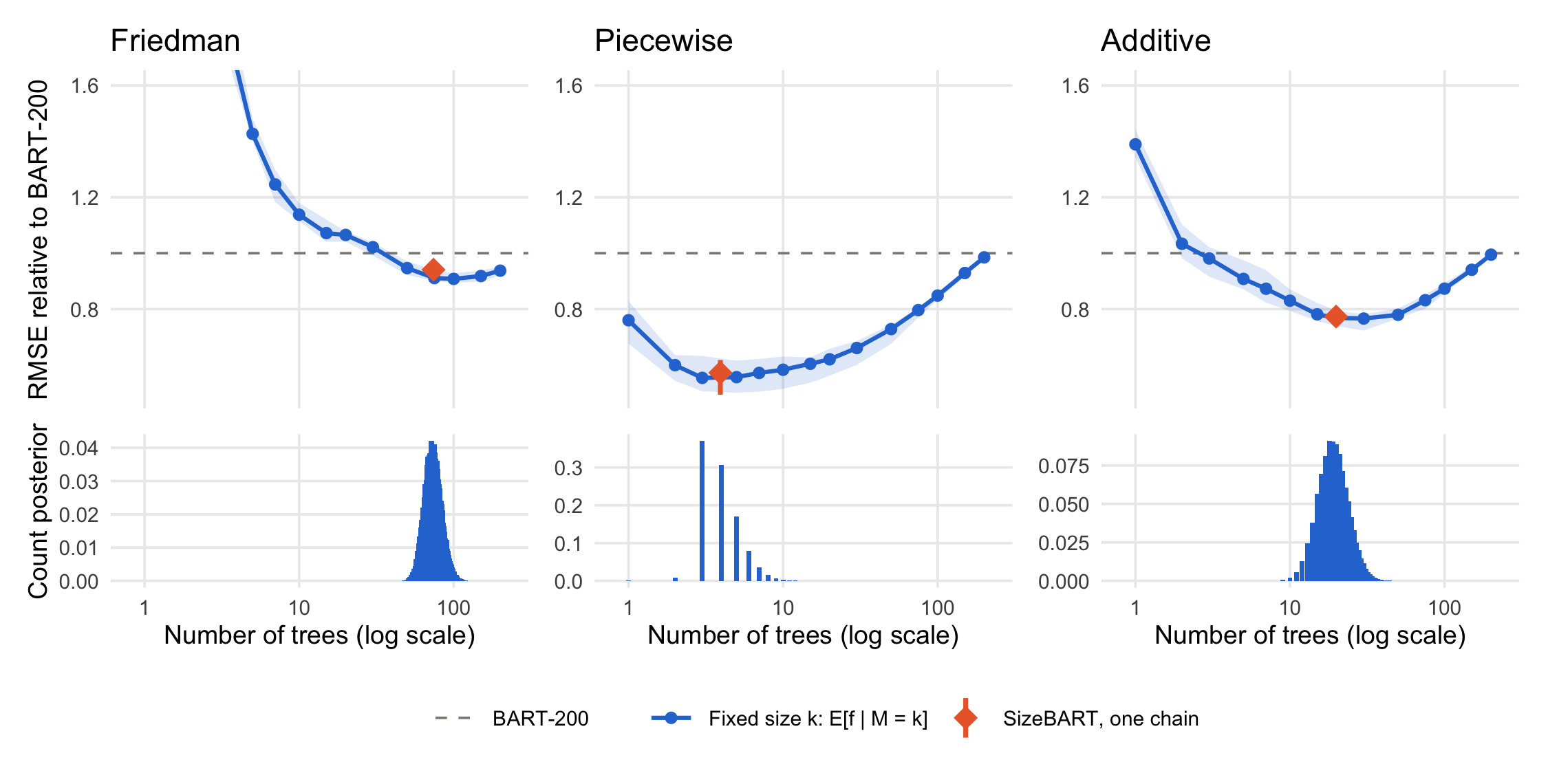}
    \caption{Predictive accuracy and posterior distribution of ensemble size in Study~4 ($20$ data sets per function, $n=1500$). Top: Test RMSE of the posterior mean conditional on $M_{\mathrm{eff}}=k$, computed after averaging predictions across three seeds and normalized by the mean RMSE of four BART-200 fits to the same data set. Lines and bands indicate medians and interquartile ranges across data sets. Diamonds and bars indicate medians and interquartile ranges of the same RMSE ratio across $80$ standard-length SizeBART chains and are positioned at the median reference posterior mean ensemble size across data sets. Values below one indicate improvement over BART-200. Bottom: Reference posterior distribution of ensemble size averaged across data sets, shown on a logarithmic scale for positive counts with average posterior probability exceeding $0.0001$.}
    \label{Fig::CountFlatness}
\end{figure}

Despite slower mixing of ensemble size, posterior predictions vary relatively little across the supported counts (Figure~\ref{Fig::CountFlatness}). For the Friedman function, the RMSE of $f_k^\ast$ at $75$ and $100$ trees is within $1\%$ of the reference, while the difference between $50$ and $150$ trees is approximately $4\%$. After accounting for Monte Carlo error, the between-size standard deviation of $f_k^\ast(\mathbf x)$ is $0.07$ posterior standard deviations, compared with $0.27$ for a single fixed-size fit. Differences in the mean of $f(\mathbf x)$ across tree-count decile groups account for $0.4\%$ of its reference posterior variance.

For the Friedman function, a standard-length chain differs from the reference posterior mean count by a median of $0.45$ posterior standard deviations, compared with $0.19$ for the posterior mean of $f(\mathbf x)$. Its RMSE is $3.5\%$ higher than the reference but $5.4\%$ lower than the mean RMSE of four BART-200 fits to the same data set. The between-chain standard deviation of the fitted function is also smaller for SizeBART than for BART-200 ($0.24$ versus $0.30$ posterior standard deviations). For the piecewise-constant and additive functions, the corresponding share across count groups is below $1\%$, and the RMSE of a standard-length chain is within $2\%$ of the reference on average. These results indicate that incomplete exploration of ensemble size has a limited effect on prediction in the settings considered.

\paragraph{Variation across chains.}
Some chains give appreciably different predictions despite similar mean tree counts. For the piecewise-constant function, $7$ of the $80$ standard-length chains have RMSE more than $10\%$ above the RMSE of the pooled prediction at that length. At $20$ times the standard length, $11$ of $80$ exceed the median RMSE of the other three chains by more than $10\%$. At the longer length, their mean ensemble sizes differ from those of the remaining chains by at most $0.53$ posterior standard deviations. Most affected chains were initialized with a single stump. Among the $20$ chains using the default initialization, two were affected at the standard length, none at five times the length, and one at $20$ times the length. The reason for this sensitivity to initialization remains unclear. Similar variability occurs for BART-200 on the Friedman function, where $23$ of $80$ fits have RMSE more than $10\%$ above the RMSE of their own pooled prediction, compared with $3$ of $80$ SizeBART chains using the same within-method criterion.

The simulation findings inform the two applications in Section~\ref{Sec::5} in the following ways. For weak predictive signals, as in the MM application, Study~1 demonstrates substantial computational savings without compromising predictive accuracy. The California housing application more closely resembles the Friedman settings in Study~2, where stronger nonlinear signals and larger samples lead to larger posterior ensemble sizes and smaller computational gains. Motivated by Study~3, we verify that the posterior ensemble size remains well below $M_{\max}=200$ in both applications. Study~4 suggests that slow mixing over ensemble sizes has limited consequences for prediction when the fitted functions are similar across supported ensemble sizes. We therefore assess mixing across chains with dispersed initializations and examine predictive stability across ensemble sizes in the MM application.

\section{Applications}\label{Sec::5}

We evaluate SizeBART in two applications with substantially different signal strengths and regression function complexities. In both applications, we compare SizeBART with BART-50, BART-200, and Bayesian linear regression using the same predictors and the reference prior $p(\boldsymbol\beta,\sigma^2)\propto\sigma^{-2}$. Linear regression provides a benchmark for assessing the predictive gains from modeling nonlinear relationships. We use $20$ repetitions of five-fold cross-validation with common folds across methods and the MCMC settings of Section~\ref{Sec::41}. Table~\ref{Tab:AppCV} summarizes the results. Computing times are comparable only within each application because the analyses were conducted on different machines (Section~\ref{Appendix::E} of the supplementary material).

\begin{table}[htbp]
\centering
\caption{Predictive performance averaged over $20$ repetitions of five-fold cross-validation with common folds. (a) Log $\beta_2$-microglobulin in the MMEP study ($n=424$). (b) Log median house value in the California housing data ($n=20{,}640$). CRPS denotes the continuous ranked probability score (lower values indicate better performance). Coverage and width refer to central $95\%$ predictive intervals for new responses on the log scale. Time denotes mean single-core computing time per fit, comparable only within each application. Trees denotes the fixed ensemble size for BART and the average posterior mean ensemble size for SizeBART.}
\label{Tab:AppCV}
\small
\begin{tabular}{lcccccc}
\toprule
Method & RMSE & CRPS & Coverage & Width & Time (s) & Trees \\
\midrule
\multicolumn{7}{l}{\emph{(a) Multiple myeloma ($n=424$)}} \\
SizeBART & 0.665 & 0.358 & 0.95 & 2.60 & 0.36 & 6.7 \\
BART-200 & 0.670 & 0.360 & 0.95 & 2.60 & 4.83 & 200 \\
BART-50 & 0.669 & 0.360 & 0.95 & 2.59 & 1.19 & 50 \\
Linear regression & 0.666 & 0.358 & 0.95 & 2.61 & $<0.01$ & -- \\
\midrule
\multicolumn{7}{l}{\emph{(b) California housing ($n=20{,}640$)}} \\
SizeBART & 0.235 & 0.124 & 0.95 & 0.89 & 28.48 & 95.3 \\
BART-200 & 0.235 & 0.124 & 0.95 & 0.89 & 176.21 & 200 \\
BART-50 & 0.239 & 0.126 & 0.95 & 0.91 & 44.46 & 50 \\
Linear regression & 0.341 & 0.187 & 0.95 & 1.33 & 0.07 & -- \\
\bottomrule
\end{tabular}
\end{table}

\subsection{Multiple myeloma}\label{Sec::51}

We apply SizeBART to predict serum $\beta_2$-microglobulin at diagnosis in patients with multiple myeloma. Together with albumin, $\beta_2$-microglobulin defines the International Staging System (ISS), a widely used prognostic classification \citep{greipp2005international}. Although $\beta_2$-microglobulin reflects tumor burden \citep{bataille1983serum}, its concentration is also influenced by renal clearance. Age, sex, race, and body size have historically been used in equations estimating kidney function \citep{cockcroft1976prediction,levey2009new}. We examine the extent to which these routinely recorded patient characteristics predict $\beta_2$-microglobulin at diagnosis.

We use data from the Multiple Myeloma Epidemiology (MMEP) study, comprising patients newly diagnosed with multiple myeloma at the University of Chicago Medical Center between 2010 and 2019. Among $566$ patients with complete predictor information, $424$ have recorded $\beta_2$-microglobulin measurements and are included in the analysis (Section~\ref{Appendix::E} of the supplementary material). We model log $\beta_2$-microglobulin to account for its right-skewed distribution, using age, sex, race (White, Black, or other), height, and weight as predictors. Height and weight are included separately to allow nonlinear effects and interactions.

The cross-validated $R^2$ is $0.018$ for SizeBART, $0.015$ for linear regression, and below $0.01$ for BART-50 and BART-200, with RMSE values close to the outcome standard deviation of $0.671$ across all methods (Table~\ref{Tab:AppCV}). SizeBART uses an average of $6.7$ trees, well below $M_{\max}=200$, and achieves predictive accuracy comparable to linear regression (RMSE difference of $-0.1\%$ with a standard error of $0.1$ percentage points). Relative to BART-200, SizeBART achieves $0.6\%$ lower average RMSE, with lower RMSE in $19$ of the $20$ repetitions, while requiring only $7.5\%$ of its computing time. All four methods yield similar CRPS and predictive interval coverage. These results suggest that the patient characteristics considered explain little of the variation in $\beta_2$-microglobulin at diagnosis. However, the contribution of renal function cannot be assessed directly because it was not measured in this analysis.


We also assess mixing of ensemble size using four chains with dispersed initializations (Section~\ref{Appendix::E} of the supplementary material). The count had $\widehat R=1.01$ at both lengths. The pooled mean rose from $4.4$ to $6.5$ trees, and the upper tail varied across chains. At five times the standard length, the chain-specific $95\%$ posterior quantiles range from $10$ to $60$ trees. Nevertheless, predictions are relatively stable across ensemble sizes, with Fix-200 achieving RMSE within $1\%$ of adaptive SizeBART. Consistent with Study~4, we report the posterior mean ensemble size but refrain from interpreting the upper posterior quantiles.

\subsection{California housing}\label{Sec::52}

The California housing data \citep{pace1997sparse} comprise $20{,}640$ census block groups from the 1990 US Census. We model the log median house value using eight block-group characteristics: longitude, latitude, median house age, total rooms, total bedrooms, population, households, and median income. The data are a standard benchmark for tree ensembles \citep{hastie2009elements}, with strong nonlinear and spatial relationships and a sample size approximately $50$ times that of the MMEP study (Section~\ref{Appendix::E::Housing} of the supplementary material).

The cross-validated $R^2$ is $0.83$ for both SizeBART and BART-200, compared with $0.64$ for linear regression, whose RMSE is $45\%$ higher (Table~\ref{Tab:AppCV}). SizeBART uses an average of $95$ trees, with posterior mean ensemble sizes ranging from $74$ to $127$ across fits, well below $M_{\max}=200$. SizeBART achieves predictive performance comparable to BART-200 (RMSE difference of $0.1\%$ with a standard error of $0.07$ percentage points, and the same CRPS and coverage) while requiring only $16\%$ of its computing time. Relative to BART-50, SizeBART achieves lower RMSE in all $20$ repetitions, with an average reduction of $1.5\%$ in RMSE and $36\%$ in computing time.

Together, the two applications illustrate the ability of SizeBART to adapt its ensemble size to the strength and complexity of the predictive signal. SizeBART uses approximately seven trees in the MM application, achieving predictive accuracy comparable to linear regression, and deploys approximately $95$ trees in the California housing application to achieve the accuracy of BART-200. In both applications, SizeBART achieves predictive accuracy comparable to the better-performing fixed ensemble size without requiring a specification in advance.

\section{Discussion}\label{Sec::6}

We introduced SizeBART, an extension of BART that treats ensemble size as unknown and averages over its posterior distribution. Conditional on the number of active trees, SizeBART retains the standard BART specification, with terminal-node prior variance scaled by ensemble size. Integrating out inactive trees reduces computational cost, while adapting the number of active trees allows the degree of shrinkage to vary with the complexity of the regression function.

Learning the active-tree count gave consistent gains over BART with its usual $50$ and $200$ trees. In the simulations, SizeBART adapted to the complexity of the underlying regression function by deploying approximately five trees for the piecewise-constant function and up to $153$ trees for the Friedman function. SizeBART was more accurate than BART-200 in all $18$ simulation settings and than BART-50 in $17$, at $8\%$--$34\%$ of the time of BART-200. The two applications further illustrate this adaptation. In the multiple myeloma application with weak predictive signal, SizeBART used approximately seven trees and achieved predictive accuracy comparable to linear regression and BART-200, requiring only $7.5\%$ of the computing time of BART-200. In the California housing application with a stronger and more complex signal, SizeBART deployed approximately $95$ trees, matched the predictive accuracy of BART-200 at $16\%$ of its computing time, and outperformed BART-50 in both accuracy and computing time. Learning ensemble size reduces per-tree shrinkage and computational cost when smaller ensembles suffice, while accommodating more complex regression functions through larger ensembles. A size tuned by cross-validation is a stronger competitor, but it ranged from $8\%$ more to $12\%$ less accurate than SizeBART at $15$ to $68$ times its cost. These results suggest that learning ensemble size can provide an effective alternative to selecting it through repeated model fitting.

Some of the gains over BART-200 are attributable to differences in model specification and sampler implementation. Fix-200 achieved $0.4\%$--$6\%$ lower RMSE than \texttt{dbarts} at $36\%$--$59\%$ of its computing time. Although the within-tree updates developed here could also be incorporated into standard BART, the computational savings from integrating out inactive trees are specific to the proposed formulation. Standard BART requires updating all $M$ trees at each iteration, whereas SizeBART updates only the active trees and learns their number within a single fit.  Relative to Fix-200, learning ensemble size reduced computing time to $16\%$--$82\%$ and lowered RMSE by up to $43\%$ for simpler regression functions.


These gains depend on the complexity and strength of the regression function. When the true function needs many trees, SizeBART takes about as long as BART-50, although it remains $5\%$--$17\%$ more accurate. When the signal is weak and localized, the posterior may favor small ensembles and overshrink features that larger fixed ensembles can recover. We also found that mixing of ensemble size can be slow when many trees are active. However, posterior predictions were relatively stable across supported ensemble sizes, and standard-length chains achieved RMSE within $4\%$ of substantially longer runs in the settings examined. These findings support assessing convergence of both ensemble size and predictive summaries rather than relying on either alone.

There are several interesting future directions that follow. Although SizeBART learns ensemble size, the overall terminal-node prior scale and the upper bound $M_{\max}$ remain user-specified. Placing a prior on the scale parameter and allowing $M_{\max}$ to increase with sample size may provide greater flexibility. More efficient proposals involving simultaneous changes to multiple trees or tempering over ensemble size could improve mixing. Our theoretical results concern the exact posterior conditional on fixed hyperparameters. Establishing posterior contraction rates under a random ensemble size would provide further insight into the statistical properties of SizeBART \citep{rockova2019theory,rovckova2020posterior}. The approach could also be extended to BART models for binary outcomes and heterogeneous treatment effects \citep{hahn2020bayesian}.

Overall, SizeBART provides a data-adaptive approach to selecting ensemble size while retaining the modeling framework of standard BART. Its principal advantage is the ability to maintain competitive predictive accuracy with substantially lower computational cost. This makes it especially useful in applications requiring repeated model fitting, including cross-validation and causal inference.

\section*{Data Availability}\vspace{-15pt}
The patient-level data used in the multiple myeloma application cannot be publicly shared because they contain protected clinical information and are subject to institutional restrictions. The California housing data are publicly available from the scikit-learn mirror at \url{https://doi.org/10.6084/m9.figshare.3829992}.

\vspace{-15pt}

\section*{Code Availability}\vspace{-15pt}
SizeBART is implemented in the R package \texttt{SizeBART}, which is available at \url{https://github.com/SBstats/SizeBART}. The code for the simulation studies and the real data analyses is available at \url{https://github.com/SBstats/SizeBART-continuous-outcome}. 

\vspace{-15pt}
\section*{Acknowledgments}\vspace{-15pt}
This research was supported, in part, by the National Institutes of Health grants: R01CA223662, R01CA280637, and R01MD021741.

\vspace{-15pt}
\section*{Statement on AI Use}\vspace{-15pt}
LLM was used to assist with the development of the Markov chain Monte Carlo sampler and simulation code, to assess the coherence of the mathematical arguments, and to identify errors in the writing and notation. All AI-generated output was critically reviewed, verified, and revised by the authors, who take full responsibility for the content of this article.

\bibliographystyle{apalike}
\bibliography{references}

@article{chipman2010bart,
  title={{BART}: {B}ayesian additive regression trees},
  author={Chipman, Hugh A and George, Edward I and McCulloch, Robert E},
  journal={The Annals of Applied Statistics},
  volume={4},
  number={1},
  pages={266--298},
  year={2010},
  publisher={Institute of Mathematical Statistics},
  doi={10.1214/09-AOAS285}
}

@article{linero2018bayesianDART,
  title={{B}ayesian regression trees for high-dimensional prediction and variable selection},
  author={Linero, Antonio R},
  journal={Journal of the American Statistical Association},
  volume={113},
  number={522},
  pages={626--636},
  year={2018},
  publisher={Taylor \& Francis},
  doi={10.1080/01621459.2016.1264957}
}

@article{rovckova2020posterior,
  title={Posterior concentration for {B}ayesian regression trees and forests},
  author={Ro{\v{c}}kov{\'a}, Veronika and van der Pas, St{\'e}phanie},
  journal={The Annals of Statistics},
  volume={48},
  number={4},
  pages={2108--2131},
  year={2020},
  publisher={Institute of Mathematical Statistics},
  doi={10.1214/19-AOS1879}
}

@article{linero2018bayesian,
  title={Bayesian regression tree ensembles that adapt to smoothness and sparsity},
  author={Linero, Antonio R and Yang, Yun},
  journal={Journal of the Royal Statistical Society Series B: Statistical Methodology},
  volume={80},
  number={5},
  pages={1087--1110},
  year={2018},
  publisher={Oxford University Press},
  doi={10.1111/rssb.12293}
}

@article{chipman1998bayesian,
  title={Bayesian {CART} model search},
  author={Chipman, Hugh A and George, Edward I and McCulloch, Robert E},
  journal={Journal of the American Statistical Association},
  volume={93},
  number={443},
  pages={935--948},
  year={1998},
  publisher={Taylor \& Francis},
  doi={10.1080/01621459.1998.10473750}
}

@article{hill2011bayesian,
  title={{B}ayesian nonparametric modeling for causal inference},
  author={Hill, Jennifer L},
  journal={Journal of Computational and Graphical Statistics},
  volume={20},
  number={1},
  pages={217--240},
  year={2011},
  publisher={Taylor \& Francis},
  doi={10.1198/jcgs.2010.08162}
}

@article{sparapani2016nonparametric,
  title={Nonparametric survival analysis using {B}ayesian additive regression trees ({BART})},
  author={Sparapani, Rodney A and Logan, Brent R and McCulloch, Robert E and Laud, Purushottam W},
  journal={Statistics in Medicine},
  volume={35},
  number={16},
  pages={2741--2753},
  year={2016},
  publisher={Wiley},
  doi={10.1002/sim.6893}
}

@article{hahn2020bayesian,
  title={{B}ayesian regression tree models for causal inference: {R}egularization, confounding, and heterogeneous effects (with discussion)},
  author={Hahn, P Richard and Murray, Jared S and Carvalho, Carlos M},
  journal={Bayesian Analysis},
  volume={15},
  number={3},
  pages={965--1056},
  year={2020},
  publisher={International Society for Bayesian Analysis},
  doi={10.1214/19-BA1195}
}

@article{friedman1991multivariate,
  title={Multivariate adaptive regression splines},
  author={Friedman, Jerome H},
  journal={The Annals of Statistics},
  volume={19},
  number={1},
  pages={1--67},
  year={1991},
  publisher={Institute of Mathematical Statistics},
  doi={10.1214/aos/1176347963}
}

@article{green1995reversible,
  title={Reversible jump {M}arkov chain {M}onte {C}arlo computation and {B}ayesian model determination},
  author={Green, Peter J},
  journal={Biometrika},
  volume={82},
  number={4},
  pages={711--732},
  year={1995},
  publisher={Oxford University Press},
  doi={10.1093/biomet/82.4.711}
}

@article{hoeting1999bayesian,
  title={{B}ayesian model averaging: a tutorial (with comments by {M. Clyde}, {David Draper} and {E. I. George}, and a rejoinder by the authors)},
  author={Hoeting, Jennifer A and Madigan, David and Raftery, Adrian E and Volinsky, Chris T},
  journal={Statistical Science},
  volume={14},
  number={4},
  pages={382--417},
  year={1999},
  publisher={Institute of Mathematical Statistics},
  doi={10.1214/ss/1009212519}
}

@article{liu2021variable,
  title={Variable selection with {ABC} {B}ayesian forests},
  author={Liu, Yi and Ro{\v{c}}kov{\'a}, Veronika and Wang, Yuexi},
  journal={Journal of the Royal Statistical Society Series B: Statistical Methodology},
  volume={83},
  number={3},
  pages={453--481},
  year={2021},
  publisher={Oxford University Press},
  doi={10.1111/rssb.12423}
}

@inproceedings{he2019xbart,
  title={{XBART}: {A}ccelerated {B}ayesian additive regression trees},
  author={He, Jingyu and Yalov, Saar and Hahn, P Richard},
  booktitle={Proceedings of the 22nd International Conference on Artificial Intelligence and Statistics},
  series={Proceedings of Machine Learning Research},
  volume={89},
  pages={1130--1138},
  year={2019},
  publisher={PMLR}
}

@article{pratola2016efficient,
  title={Efficient {M}etropolis--{H}astings proposal mechanisms for {B}ayesian regression tree models},
  author={Pratola, Matthew T},
  journal={Bayesian Analysis},
  volume={11},
  number={3},
  pages={885--911},
  year={2016},
  publisher={International Society for Bayesian Analysis},
  doi={10.1214/16-BA999}
}

@article{tierney1994markov,
  title={{M}arkov chains for exploring posterior distributions},
  author={Tierney, Luke},
  journal={The Annals of Statistics},
  volume={22},
  number={4},
  pages={1701--1728},
  year={1994},
  doi={10.1214/aos/1176325750}
}

@inproceedings{rockova2019theory,
  title={On theory for {BART}},
  author={Ro{\v{c}}kov{\'a}, Veronika and Saha, Enakshi},
  booktitle={Proceedings of the 22nd International Conference on Artificial Intelligence and Statistics},
  series={Proceedings of Machine Learning Research},
  volume={89},
  pages={2839--2848},
  year={2019},
  publisher={PMLR}
}

@manual{dorie2020dbarts,
  title={dbarts: Discrete {B}ayesian Additive Regression Trees Sampler},
  author={Dorie, Vincent and Chipman, Hugh and McCulloch, Robert},
  note={R package version 0.9-34},
  year={2026},
  url={https://CRAN.R-project.org/package=dbarts},
  doi={10.32614/CRAN.package.dbarts}
}

@article{vehtari2021rank,
  title={Rank-normalization, folding, and localization: An improved {$\widehat{R}$} for assessing convergence of {MCMC} (with discussion)},
  author={Vehtari, Aki and Gelman, Andrew and Simpson, Daniel and Carpenter, Bob and B{\"u}rkner, Paul-Christian},
  journal={Bayesian Analysis},
  volume={16},
  number={2},
  pages={667--718},
  year={2021},
  doi={10.1214/20-BA1221}
}

@incollection{chakraborty2016bayesian,
  title={Bayesian additive regression tree for seemingly unrelated regression with automatic tree selection},
  author={Chakraborty, Shounak},
  booktitle={Handbook of Statistics},
  volume={35},
  pages={229--251},
  year={2016},
  publisher={Elsevier},
  doi={10.1016/bs.host.2016.07.007}
}

@article{hernandez2018bayesian,
  title={Bayesian additive regression trees using {B}ayesian model averaging},
  author={Hern{\'a}ndez, Belinda and Raftery, Adrian E and Pennington, Stephen R and Parnell, Andrew C},
  journal={Statistics and Computing},
  volume={28},
  number={4},
  pages={869--890},
  year={2018},
  doi={10.1007/s11222-017-9767-1}
}

@article{greipp2005international,
  title={International staging system for multiple myeloma},
  author={Greipp, Philip R. and San Miguel, Jes{\'u}s and Durie, Brian G. M. and others},
  journal={Journal of Clinical Oncology},
  volume={23},
  number={15},
  pages={3412--3420},
  year={2005},
  doi={10.1200/JCO.2005.04.242}
}

@article{bataille1983serum,
  title={Serum beta2 microglobulin and survival duration in multiple myeloma: a simple reliable marker for staging},
  author={Bataille, R. and Durie, B. G. M. and Grenier, J.},
  journal={British Journal of Haematology},
  volume={55},
  number={3},
  pages={439--447},
  year={1983},
  doi={10.1111/j.1365-2141.1983.tb02158.x}
}

@article{levey2009new,
  title={A new equation to estimate glomerular filtration rate},
  author={Levey, Andrew S. and Stevens, Lesley A. and Schmid, Christopher H. and Zhang, Yaping and Castro, Alejandro F. and Feldman, Harold I. and Kusek, John W. and Eggers, Paul and Van Lente, Frederick and Greene, Tom and Coresh, Josef},
  journal={Annals of Internal Medicine},
  volume={150},
  number={9},
  pages={604--612},
  year={2009},
  doi={10.7326/0003-4819-150-9-200905050-00006}
}

@article{cockcroft1976prediction,
  title={Prediction of creatinine clearance from serum creatinine},
  author={Cockcroft, Donald W. and Gault, M. Henry},
  journal={Nephron},
  volume={16},
  number={1},
  pages={31--41},
  year={1976},
  doi={10.1159/000180580}
}

@book{cesabianchi2006prediction,
  title={Prediction, learning, and games},
  author={Cesa-Bianchi, Nicolo and Lugosi, G{\'a}bor and others},
  volume={1},
  number={1.1},
  year={2006},
  publisher={Cambridge University Press, Cambridge}
}

@article{asmussen2011new,
  author  = {Asmussen, S{\o}ren and Glynn, Peter W.},
  title   = {A new proof of convergence of {MCMC} via the ergodic theorem},
  journal = {Statistics \& Probability Letters},
  volume  = {81},
  number  = {10},
  pages   = {1482--1485},
  year    = {2011}
}

@book{meyn2009markov,
  title={Markov chains and stochastic stability},
  author={Meyn, Sean P and Tweedie, Richard L},
  year={2012},
  publisher={Springer Science \& Business Media}
}

@article{linero2017review,
  title={A review of tree-based {B}ayesian methods},
  author={Linero, Antonio R},
  journal={Communications for Statistical Applications and Methods},
  volume={24},
  number={6},
  pages={543--559},
  year={2017},
  doi={10.29220/CSAM.2017.24.6.543}
}

@article{george1993variable,
  title={Variable selection via {G}ibbs sampling},
  author={George, Edward I and McCulloch, Robert E},
  journal={Journal of the American Statistical Association},
  volume={88},
  number={423},
  pages={881--889},
  year={1993},
  doi={10.1080/01621459.1993.10476353}
}

@article{sparapani2021nonparametric,
  title={Nonparametric machine learning and efficient computation with Bayesian additive regression trees: The BART R package},
  author={Sparapani, Rodney and Spanbauer, Charles and McCulloch, Robert},
  journal={Journal of Statistical Software},
  volume={97},
  pages={1--66},
  year={2021}
}

@article{battiston2026infinite,
  title={An infinite {BART} model},
  author={Battiston, Marco and Luo, Yu},
  journal={Statistics and Computing},
  volume={36},
  number={6},
  pages={244},
  year={2026},
  doi={10.1007/s11222-026-11006-4}
}

@article{pace1997sparse,
  title   = {Sparse spatial autoregressions},
  author  = {Pace, R. Kelley and Barry, Ronald},
  journal = {Statistics \& Probability Letters},
  volume  = {33},
  number  = {3},
  pages   = {291--297},
  year    = {1997},
  doi     = {10.1016/S0167-7152(96)00140-X}
}

@book{hastie2009elements,
  title     = {The Elements of Statistical Learning: Data Mining, Inference, and Prediction},
  author    = {Hastie, Trevor and Tibshirani, Robert and Friedman, Jerome},
  publisher = {Springer},
  address   = {New York},
  year      = {2009}
}

\newpage

\appendix
\setcounter{table}{0}
\setcounter{figure}{0}
\renewcommand{\thetable}{S\arabic{table}}
\renewcommand{\thefigure}{S\arabic{figure}}
\renewcommand{\theHtable}{supp.\arabic{table}}
\renewcommand{\theHfigure}{supp.\arabic{figure}}
\setstretch{1.22}

\makeatletter
\thispagestyle{empty}
\begingroup
\noindent\vbox{%
  \hsize\textwidth\linewidth\hsize
  \vskip 0.1in
  \@toptitlebar
  \centering
  {\LARGE\sc Supplementary material for ``\papertitle''\par}
  \@bottomtitlebar
  \vskip 0.1in
  \def\And{\end{tabular}\hfil\linebreak[0]\hfil\begin{tabular}[t]{c}\bf\rule{\z@}{24\p@}\ignorespaces}%
  \begin{tabular}[t]{c}\bf\rule{\z@}{24\p@}%
    Saurabh Bhandari
    \And
    Brian C.-H. Chiu
    \And
    Yuan Ji
    \affilrow
    Department of Public Health Sciences, University of Chicago, Chicago, IL
  \end{tabular}%
  \par
}
\endgroup
\makeatother
\par\vspace{0.15in}
\begin{center}
\hyperref[Appendix::A]{Motivating example}\enspace
\hyperref[Appendix::B]{Ensemble-size proofs}\enspace
\hyperref[Appendix::C]{Sampler}\enspace
\hyperref[Appendix::D]{Simulations}\enspace
\hyperref[Appendix::E]{Applications}
\end{center}

\section{The motivating example}\label{Appendix::A}

We construct the true regression function as $f^{\mathrm{true}}(\mathbf x)=\sum_{m=1}^{10}g_m(\mathbf x)$, where the ten trees are specified in Table~\ref{Tab:MotivatingTrees}. We use $S_{j,c}(a,b)$ to denote a split on covariate $x_j$ at threshold $c$, with left child $a$ corresponding to $x_j\le c$ and right child $b$ corresponding to $x_j>c$. A numerical child denotes a terminal-node value, while a nested $S$ denotes an additional split. We generate five independent $\mathrm{Uniform}(0,1)$ covariates and independent $N(0,1)$ errors. For each $n\in\{1000,3000\}$, we simulate $200$ data sets and fit BART with $M\in\{5,10,20,50,100,200,500\}$ trees using \texttt{dbarts} \citep{dorie2020dbarts}, along with SizeBART with $M_{\max}=200$. All fits use $1000$ burn-in iterations followed by $5000$ iterations, retaining every fifth draw. We evaluate posterior mean predictions on a common set of $2000$ test points to estimate squared bias and variance across replications (Table~\ref{Tab:Motivating}). Table~\ref{Tab:Motivating} reports the error components corresponding to Figure~\ref{Fig::Motivating}.

\begin{table}[htbp]
\centering
\caption{Exact tree specification for the motivating analysis.}
\label{Tab:MotivatingTrees}
\small
\begin{tabular}{cl}
\toprule
Tree & Recursive specification \\
\midrule
1 & $S_{1,0.5}(0.82,-0.38)$ \\
2 & $S_{3,0.55}(-0.35,0.61)$ \\
3 & $S_{2,0.5}(0.33,S_{4,0.6}(-0.27,0.54))$ \\
4 & $S_{1,0.4}(-0.48,S_{3,0.55}(0.46,-0.31))$ \\
5 & $S_{5,0.5}(0.51,S_{1,0.5}(-0.34,0.48))$ \\
6 & $S_{4,0.45}(0.39,S_{2,0.5}(-0.43,0.41))$ \\
7 & $S_{3,0.5}(0.61,S_{5,0.6}(-0.47,0.36))$ \\
8 & $S_{2,0.55}(-0.39,S_{4,0.5}(0.74,-0.33))$ \\
9 & $S_{5,0.4}(-0.55,S_{1,0.4}(0.62,S_{2,0.5}(-0.09,0.57)))$ \\
10 & $S_{1,0.35}(0.44,S_{3,0.5}(-0.33,S_{4,0.55}(0.36,-0.49)))$ \\
\bottomrule
\end{tabular}
\end{table}

\begin{table}[htbp]
\centering
\caption{Motivating example (200 replications): test RMSE, integrated squared bias and variance of the posterior mean on a fixed grid of 2000 points, and time.}
\label{Tab:Motivating}
\small
\begin{tabular}{llccccc}
\toprule
$n$ & Method & Trees & RMSE & Sq. bias & Variance & Time (s) \\
\midrule
1000 & BART-5 & 5.0 & 0.421 (0.002) & 0.097 & 0.082 & 0.51 \\
1000 & BART-10 & 10.0 & 0.388 (0.002) & 0.078 & 0.073 & 0.80 \\
1000 & BART-20 & 20.0 & 0.381 (0.002) & 0.075 & 0.071 & 1.39 \\
1000 & BART-50 & 50.0 & 0.392 (0.002) & 0.080 & 0.075 & 3.19 \\
1000 & BART-100 & 100.0 & 0.409 (0.001) & 0.090 & 0.077 & 6.22 \\
1000 & BART-200 & 200.0 & 0.425 (0.001) & 0.102 & 0.080 & 12.73 \\
1000 & BART-500 & 500.0 & 0.442 (0.001) & 0.114 & 0.082 & 35.11 \\
1000 & SizeBART & 19.4 & 0.368 (0.002) & 0.070 & 0.066 & 1.67 \\
3000 & BART-5 & 5.0 & 0.304 (0.002) & 0.048 & 0.045 & 0.91 \\
3000 & BART-10 & 10.0 & 0.261 (0.002) & 0.033 & 0.036 & 1.57 \\
3000 & BART-20 & 20.0 & 0.250 (0.001) & 0.029 & 0.034 & 2.81 \\
3000 & BART-50 & 50.0 & 0.256 (0.001) & 0.028 & 0.038 & 6.67 \\
3000 & BART-100 & 100.0 & 0.272 (0.001) & 0.031 & 0.043 & 15.20 \\
3000 & BART-200 & 200.0 & 0.294 (0.001) & 0.038 & 0.049 & 34.01 \\
3000 & BART-500 & 500.0 & 0.328 (0.001) & 0.054 & 0.054 & 88.66 \\
3000 & SizeBART & 15.8 & 0.229 (0.001) & 0.024 & 0.029 & 2.75 \\
\bottomrule
\end{tabular}
\end{table}

\section{Proofs for Section~\ref{Sec::3.4}}\label{Appendix::B}

Throughout this appendix, the cut-points, the design $\mathbf X$, and the hyperparameters $(a_\theta,b_\theta,M_{\max},\alpha,\beta,n_{\min},\sigma_\mu^2,\sigma_{\mathrm{int}}^2,\nu,\lambda)$ are fixed. We assume $n\ge n_{\min}$, so that the stump $\mathbf T_\circ$ belongs to $\mathcal A_{\mathbf X}$ (Section~\ref{Sec::32}), and that $\alpha\in(0,1)$, $\beta>0$, $a_\theta,b_\theta>0$, $\nu,\lambda>0$, and $\sigma_\mu^2,\sigma_{\mathrm{int}}^2>0$. These assumptions ensure that $\mathrm{BB}(k)>0$ for every $k$ and $Z_{\mathbf X}\ge1-\alpha>0$. In this appendix, $k$ indexes ensemble sizes, $l$ indexes leaves, and $m$ and $t$ index the trees of an ensemble. We denote leaf-indicator matrices by $\boldsymbol\Phi$ to distinguish them from the normalizing constant $Z_{\mathbf X}$. The noise variance either has the prior $p(\sigma^2)$ of Section~\ref{Sec::32} or is fixed at $\sigma_0^2$. In the latter case, integrals of the form $\int\cdot\,p(\sigma^2)\,d\sigma^2$ are evaluated at $\sigma^2=\sigma_0^2$. Finally, we write $\varpi(d\mu_0,d\sigma^2)=\phi(\mu_0;0,\sigma_{\mathrm{int}}^2)\,d\mu_0\,p(\sigma^2)\,d\sigma^2$ for the joint prior of the intercept and noise variance, which are independent of the trees.

We first introduce the notation for an ensemble of $k\ge1$ trees. Let $\boldsymbol{\mathcal T}=(\mathbf T_1,\dots,\mathbf T_k)$ be an ordered list of structures, and let $K_m$ denote the number of leaves of $\mathbf T_m$. Define
\begin{itemize}
\item $N(\boldsymbol{\mathcal T})=\sum_{m=1}^kK_m$: the total number of leaves.
\item $\boldsymbol\Phi_{\mathbf T_m}\in\{0,1\}^{n\times K_m}$: the leaf-indicator matrix of $\mathbf T_m$, whose rows each contain a single one because the leaves partition the observations, so that $\boldsymbol\Phi_{\mathbf T_m}\mathbf 1_{K_m}=\mathbf 1_n$.
\item $\boldsymbol\Phi_{\boldsymbol{\mathcal T}}=[\boldsymbol\Phi_{\mathbf T_1},\dots,\boldsymbol\Phi_{\mathbf T_k}]\in\{0,1\}^{n\times N(\boldsymbol{\mathcal T})}$: the leaf-indicator matrix of the ensemble.
\item $\boldsymbol\mu=(\boldsymbol\mu_1^\top,\dots,\boldsymbol\mu_k^\top)^\top\in\mathbb R^{N(\boldsymbol{\mathcal T})}$: the stacked leaf values, so that the fitted values are $\boldsymbol\Phi_{\boldsymbol{\mathcal T}}\boldsymbol\mu$.
\item $\pi_{\mathbf X}^{\otimes k}(\boldsymbol{\mathcal T})=\prod_{m=1}^k\pi_{\mathbf X}(\mathbf T_m)$.
\end{itemize}
The marginal likelihood of the ensemble structure $\boldsymbol{\mathcal T}$ under the $k$-tree model is
\begin{equation}\label{Eq::Lk}
L_k(\boldsymbol{\mathcal T};Y)=\int\!\!\int\phi_n\big(Y;\mu_0\mathbf 1_n+\boldsymbol\Phi_{\boldsymbol{\mathcal T}}\boldsymbol\mu,\sigma^2\mathbf I_n\big)\,\phi_{N(\boldsymbol{\mathcal T})}\big(\boldsymbol\mu;\mathbf 0,\tau_k^2\mathbf I\big)\,d\boldsymbol\mu\;\varpi(d\mu_0,d\sigma^2),
\qquad \tau_k^2=\frac{\sigma_\mu^2}{k},
\end{equation}
where $\phi_d(\cdot\,;\mathbf a,\mathbf V)$ is the  d-dimensional normal density with mean vector $\mathbf a$ and covariance $\mathbf V$. With this notation, the marginal likelihood $m_k(Y)$ of the model with exactly $k$ trees in Section~\ref{Sec::3.4} is
\begin{equation}\label{Eq::EvidenceApp}
m_k(Y)=\sum_{\boldsymbol{\mathcal T}\in\mathcal A_{\mathbf X}^k}\pi_{\mathbf X}^{\otimes k}(\boldsymbol{\mathcal T})\,L_k(\boldsymbol{\mathcal T};Y),\qquad k\ge1,
\qquad
m_0(Y)=\int\phi_n\big(Y;\mu_0\mathbf 1_n,\sigma^2\mathbf I_n\big)\,\varpi(d\mu_0,d\sigma^2).
\end{equation}
The sum is finite because each covariate has finitely many cut-points, so the set $\mathcal A_{\mathbf X}$ is finite.

\subsection{The posterior of the ensemble size}

\begin{lemma}[Factorization of the count posterior]\label{Lem:CountFactor}
For every $Y\in\mathbb R^n$ and $k\in\{0,\dots,M_{\max}\}$, we have $0<m_k(Y)<\infty$, and the following hold.
\begin{enumerate}
\item[(i)] $\Pi(M_{\mathrm{eff}}=k\mid Y)=\mathrm{BB}(k)\,m_k(Y)/m(Y)$, where $m(Y)=\sum_{j=0}^{M_{\max}}\mathrm{BB}(j)\,m_j(Y)$.
\item[(ii)] For $k\ge1$, conditionally on $M_{\mathrm{eff}}=k$, the posterior of $(\boldsymbol{\mathcal T},\boldsymbol\mu,\mu_0,\sigma^2)$ has density proportional to
\[
\pi_{\mathbf X}^{\otimes k}(\boldsymbol{\mathcal T})\,\phi_{N(\boldsymbol{\mathcal T})}\big(\boldsymbol\mu;\mathbf 0,\tau_k^2\mathbf I\big)\,\phi_n\big(Y;\mu_0\mathbf 1_n+\boldsymbol\Phi_{\boldsymbol{\mathcal T}}\boldsymbol\mu,\sigma^2\mathbf I_n\big)\,\phi(\mu_0;0,\sigma_{\mathrm{int}}^2)\,p(\sigma^2),
\]
which is the posterior of Fix-$k$. It depends on $(a_\theta,b_\theta,M_{\max})$ only through the requirement $k\le M_{\max}$.
\item[(iii)] Consequently, writing $\Pi_k(\cdot\mid Y)$ for the posterior in (ii), the posterior of any function of $(M_{\mathrm{eff}},\mathcal E,\mu_0,\sigma^2)$, and in particular of $f$, is the mixture $\Pi(\cdot\mid Y)=\sum_{k=0}^{M_{\max}}\Pi(M_{\mathrm{eff}}=k\mid Y)\,\Pi_k(\cdot\mid Y)$, with $\Pi_0$ the posterior of $(\mu_0,\sigma^2)$ under the empty ensemble.
\end{enumerate}
\end{lemma}

\begin{proof}
We begin with the finiteness and positivity of $m_k(Y)$. Since $\phi_n(Y;\mathbf a,\sigma^2\mathbf I_n)\le(2\pi\sigma^2)^{-n/2}$ for every mean vector $\mathbf a$ and the leaf prior integrates to one, we have
\begin{align*}
L_k(\boldsymbol{\mathcal T};Y)
&\le\int(2\pi\sigma^2)^{-n/2}\,\varpi(d\mu_0,d\sigma^2)=\int(2\pi\sigma^2)^{-n/2}\,p(\sigma^2)\,d\sigma^2 \qquad \big\{\text{integrating out }\boldsymbol\mu\text{ and }\mu_0\big\}\\
&=(2\pi)^{-n/2}\,\mathbb E\big[(\sigma^{-2})^{n/2}\big]<\infty \qquad \big\{\sigma^{-2}\sim\mathrm{Gamma}(\nu/2,\nu\lambda/2)\text{ has finite moments of every order}\big\}.
\end{align*}
The same bound holds for $m_0(Y)$, and for fixed $\sigma^2=\sigma_0^2$ the bound is $(2\pi\sigma_0^2)^{-n/2}$. Since $\sum_{\boldsymbol{\mathcal T}}\pi_{\mathbf X}^{\otimes k}(\boldsymbol{\mathcal T})=1$, it follows that $m_k(Y)<\infty$. Positivity follows because the integrand in \eqref{Eq::Lk} is strictly positive and the ensemble of $k$ stumps has $\pi_{\mathbf X}^{\otimes k}(\mathbf T_\circ,\dots,\mathbf T_\circ)>0$.

For (i) and (ii), write the density \eqref{Eq::CollapsedTarget} at $M=k\ge1$ in the notation above. Since the leaves of the active trees are independent $N(0,\tau_k^2)$ variables, we have
\begin{align*}
&\pi(M=k,\mathcal E,\mu_0,\sigma^2\mid Y)\\
&\quad\propto\mathrm{BB}(k)\prod_{m=1}^k\Big\{\pi_{\mathbf X}(\mathbf T_m)\prod_{l=1}^{K_m}\phi(\mu_{ml};0,\tau_k^2)\Big\}\\
&\qquad\times\prod_{i=1}^n\phi\Big(Y_i;\mu_0+\sum_{m=1}^kg(\mathbf X_i;\mathbf T_m,\boldsymbol\mu_m),\sigma^2\Big)\,\phi(\mu_0;0,\sigma_{\mathrm{int}}^2)\,p(\sigma^2)\\
&\quad=\mathrm{BB}(k)\,\pi_{\mathbf X}^{\otimes k}(\boldsymbol{\mathcal T})\,\phi_{N(\boldsymbol{\mathcal T})}\big(\boldsymbol\mu;\mathbf 0,\tau_k^2\mathbf I\big)\,\phi_n\big(Y;\mu_0\mathbf 1_n+\boldsymbol\Phi_{\boldsymbol{\mathcal T}}\boldsymbol\mu,\sigma^2\mathbf I_n\big)\,\phi(\mu_0;0,\sigma_{\mathrm{int}}^2)\,p(\sigma^2)\\
&\qquad\big\{g(\mathbf X_i;\mathbf T_m,\boldsymbol\mu_m)=(\boldsymbol\Phi_{\mathbf T_m}\boldsymbol\mu_m)_i\big\}.
\end{align*}
The normalizing constant is the same for every $k$. Summing over $\boldsymbol{\mathcal T}$ and integrating over $(\boldsymbol\mu,\mu_0,\sigma^2)$ gives
\begin{align*}
\Pi(M_{\mathrm{eff}}=k\mid Y)
&\propto\mathrm{BB}(k)\sum_{\boldsymbol{\mathcal T}}\pi_{\mathbf X}^{\otimes k}(\boldsymbol{\mathcal T})\,L_k(\boldsymbol{\mathcal T};Y) \qquad \big\{\text{by }\eqref{Eq::Lk}\big\}\\
&=\mathrm{BB}(k)\,m_k(Y) \qquad \big\{\text{by }\eqref{Eq::EvidenceApp}\big\}.
\end{align*}
The same calculation at $M=0$, where the ensemble is empty and the mean of $Y$ is $\mu_0\mathbf 1_n$, gives $\Pi(M_{\mathrm{eff}}=0\mid Y)\propto\mathrm{BB}(0)\,m_0(Y)$. Normalizing over $k=0,\dots,M_{\max}$ proves (i), and the denominator $m(Y)$ is finite and positive by the first paragraph. Dividing the displayed joint density by $\mathrm{BB}(k)\,m_k(Y)$ gives the conditional density in (ii). This conditional density contains neither $\mathrm{BB}(k)$ nor any other quantity that depends on $(a_\theta,b_\theta,M_{\max})$. It is the density of \eqref{Eq::CollapsedTarget} conditioned on $M_{\mathrm{eff}}=k$, which is the target of Fix-$k$ (Appendix~\ref{Appendix::C::FixedSize}). Finally, (iii) is the law of total probability over the values of $M_{\mathrm{eff}}$, together with (i) and (ii).
\end{proof}

\subsection{Proof of Proposition~\ref{Thm:NoRegret}}

\begin{proof}
\emph{Part (a).} By Lemma~\ref{Lem:CountFactor}(i), $\Pi(M_{\mathrm{eff}}=k\mid Y)=\mathrm{BB}(k)\,m_k(Y)/m(Y)$. Since a probability is at most one,
\begin{align*}
\mathrm{BB}(k)\,m_k(Y)&=m(Y)\,\Pi(M_{\mathrm{eff}}=k\mid Y)\le m(Y),
\end{align*}
and taking logarithms gives $\log m(Y)\ge\log m_k(Y)+\log\mathrm{BB}(k)$.

\emph{Part (b).} We first show that $m_k$ and $m$ are probability densities on $\mathbb R^n$. For $k\ge1$, Tonelli's theorem gives
\begin{align*}
\int_{\mathbb R^n}m_k(y)\,dy
&=\sum_{\boldsymbol{\mathcal T}}\pi_{\mathbf X}^{\otimes k}(\boldsymbol{\mathcal T})\int\!\!\int\Big\{\int_{\mathbb R^n}\phi_n\big(y;\mu_0\mathbf 1_n+\boldsymbol\Phi_{\boldsymbol{\mathcal T}}\boldsymbol\mu,\sigma^2\mathbf I_n\big)\,dy\Big\}\,\phi_{N(\boldsymbol{\mathcal T})}\big(\boldsymbol\mu;\mathbf 0,\tau_k^2\mathbf I\big)\,d\boldsymbol\mu\,\varpi(d\mu_0,d\sigma^2) \\
&=\sum_{\boldsymbol{\mathcal T}}\pi_{\mathbf X}^{\otimes k}(\boldsymbol{\mathcal T})=1 \qquad \big\{\text{each inner integral is one, and all priors are normalized}\big\},
\end{align*}
and the same argument applies to $m_0$. Hence, $m=\sum_k\mathrm{BB}(k)\,m_k$ is also a probability density, because $\sum_k\mathrm{BB}(k)=1$. Here, the fixed hyperparameters and the fixed design are essential because if $\sigma_\mu^2$, $\sigma_{\mathrm{int}}^2$, or $\lambda$ were computed from $Y$, then $m_k$ would not, in general, integrate to one as a function of $y$.

Since $m_k>0$ everywhere, $M_k^{(n)}$ is equivalent to Lebesgue measure. Hence, if $P_0$ has no Lebesgue density or $\mathrm{KL}(P_0\,\|\,M_k^{(n)})=\infty$, the right-hand side of the inequality is infinite and there is nothing to prove. Otherwise, let $p_0$ denote the density of $P_0$, fix $y$ with $p_0(y)>0$ and observe that
\begin{align*}
p_0(y)\log\frac{p_0(y)}{m(y)}
&=p_0(y)\log\frac{p_0(y)}{m_k(y)}+p_0(y)\log\frac{1}{\mathrm{BB}(k)}-p_0(y)\log\frac{m(y)}{\mathrm{BB}(k)\,m_k(y)}\\
&\le p_0(y)\log\frac{p_0(y)}{m_k(y)}+p_0(y)\log\frac{1}{\mathrm{BB}(k)} \qquad \big\{m(y)\ge\mathrm{BB}(k)\,m_k(y)\text{ by part (a)}\big\}.
\end{align*}
Integrating over $y$ and using $\int p_0=1$ gives
$\mathrm{KL}\big(P_0\,\|\,M^{(n)}\big)\le\mathrm{KL}\big(P_0\,\|\,M_k^{(n)}\big)+\log\frac{1}{\mathrm{BB}(k)}.$

\emph{Part (c).} Fix an ordering of the observations and write $m^{(i)}$ and $m_k^{(i)}$ for the marginal densities of $Y_{1:i}$ under $m$ and $m_k$, with $m^{(0)}=m_k^{(0)}=1$. These marginals are positive and finite by the argument of Lemma~\ref{Lem:CountFactor}, applied to the first $i$ coordinates. The posterior predictive densities are the ratios
\[
m(Y_i\mid Y_{1:i-1})=\frac{m^{(i)}(Y_{1:i})}{m^{(i-1)}(Y_{1:i-1})},
\qquad
m_k(Y_i\mid Y_{1:i-1})=\frac{m_k^{(i)}(Y_{1:i})}{m_k^{(i-1)}(Y_{1:i-1})}.
\]
The sums of their logarithms telescope, so that
\begin{align*}
\sum_{i=1}^n-\log m(Y_i\mid Y_{1:i-1})
&=-\log m^{(n)}(Y)=-\log m(Y) \qquad \big\{\text{telescoping sum}\big\}\\
&\le-\log m_k(Y)+\log\frac{1}{\mathrm{BB}(k)} \qquad \big\{\text{by part (a)}\big\}\\
&=\sum_{i=1}^n-\log m_k(Y_i\mid Y_{1:i-1})+\log\frac{1}{\mathrm{BB}(k)} \qquad \big\{\text{telescoping sum for }m_k\big\}.
\end{align*}
This proves (c).
\end{proof}

\noindent The predictive densities in part (c) are those of the model fitted to the full design, since the restricted tree prior $\pi_{\mathbf X}$ depends on all $n$ design points through $\mathcal A_{\mathbf X}$.

\subsection{The empty ensemble and the intercept}\label{Appendix::B::Empty}


\begin{prop}[The empty ensemble]\label{Thm:Redundancy}
For every response vector $Y$,
\begin{equation}\label{Eq::RedundancyFloor0}
\frac{\Pi(M_{\mathrm{eff}}=1\mid Y)}{\Pi(M_{\mathrm{eff}}=0\mid Y)}
\ \ge\ \kappa_{0}=\frac{\mathrm{BB}(1)}{\mathrm{BB}(0)}\;\pi_{\mathbf X}(\mathbf T_\circ)\;\Big(\frac{\sigma_{\mathrm{int}}^2}{\sigma_{\mathrm{int}}^2+\sigma_\mu^2}\Big)^{1/2},
\end{equation}
where $\pi_{\mathbf X}(\mathbf T_\circ)\ge1-\alpha$. Consequently, $\Pi(M_{\mathrm{eff}}=0\mid Y)\le1/(1+\kappa_0)$, a bound that does not depend on $Y$.
\end{prop}

\begin{proof}
In the one-stump model, the fitted values are $(\mu_0+\mu_\circ)\mathbf 1_n$, where the stump value $\mu_\circ\sim N(0,\tau_1^2)=N(0,\sigma_\mu^2)$ is independent of $\mu_0$. We absorb the stump into the intercept. The map $(\mu_0,\mu_\circ)\mapsto(b,\mu_\circ)$ with $b=\mu_0+\mu_\circ$ has unit Jacobian, and $b\sim N(0,\sigma_{\mathrm{int}}^2+\sigma_\mu^2)$. Fix $\sigma^2$ and observe that
\begin{align*}
&\int\!\!\int\phi_n\big(Y;(\mu_0+\mu_\circ)\mathbf 1_n,\sigma^2\mathbf I_n\big)\,\phi(\mu_0;0,\sigma_{\mathrm{int}}^2)\,\phi(\mu_\circ;0,\sigma_\mu^2)\,d\mu_0\,d\mu_\circ\\
&\quad=\int\phi_n\big(Y;b\mathbf 1_n,\sigma^2\mathbf I_n\big)\,\phi(b;0,\sigma_{\mathrm{int}}^2+\sigma_\mu^2)\,db
\qquad\big\{\text{change of variables, then integrate out }\mu_\circ\big\}\\
&\quad\ge\Big(\frac{\sigma_{\mathrm{int}}^2}{\sigma_{\mathrm{int}}^2+\sigma_\mu^2}\Big)^{1/2}\int\phi_n\big(Y;b\mathbf 1_n,\sigma^2\mathbf I_n\big)\,\phi(b;0,\sigma_{\mathrm{int}}^2)\,db\\
&\qquad\Big\{\frac{\phi(b;0,\sigma_{\mathrm{int}}^2+\sigma_\mu^2)}{\phi(b;0,\sigma_{\mathrm{int}}^2)}=\Big(\frac{\sigma_{\mathrm{int}}^2}{\sigma_{\mathrm{int}}^2+\sigma_\mu^2}\Big)^{1/2}\exp\Big\{\frac{b^2}{2}\Big(\frac{1}{\sigma_{\mathrm{int}}^2}-\frac{1}{\sigma_{\mathrm{int}}^2+\sigma_\mu^2}\Big)\Big\}\ge\Big(\frac{\sigma_{\mathrm{int}}^2}{\sigma_{\mathrm{int}}^2+\sigma_\mu^2}\Big)^{1/2}\Big\}.
\end{align*}
Integrating both sides against $p(\sigma^2)\,d\sigma^2$ and keeping only the one-stump ensemble in \eqref{Eq::EvidenceApp} gives
\begin{align*}
m_1(Y)
&\ge\pi_{\mathbf X}(\mathbf T_\circ)\,L_1(\mathbf T_\circ;Y)\qquad\big\{\text{every term of }\eqref{Eq::EvidenceApp}\text{ is nonnegative}\big\}\\
&\ge\pi_{\mathbf X}(\mathbf T_\circ)\Big(\frac{\sigma_{\mathrm{int}}^2}{\sigma_{\mathrm{int}}^2+\sigma_\mu^2}\Big)^{1/2}m_0(Y)\qquad\big\{\text{the display above and }\eqref{Eq::Lk}\big\},
\end{align*}
and Lemma~\ref{Lem:CountFactor}(i) gives $\Pi(M_{\mathrm{eff}}=1\mid Y)/\Pi(M_{\mathrm{eff}}=0\mid Y)=\{\mathrm{BB}(1)/\mathrm{BB}(0)\}\,m_1(Y)/m_0(Y)\ge\kappa_0$. Since $n\ge n_{\min}$, the stump belongs to $\mathcal A_{\mathbf X}$, and its probability under $\pi^{\mathrm R}$ is $1-\alpha$ if the root is growable and one otherwise. Since $Z_{\mathbf X}\le1$, we have $\pi_{\mathbf X}(\mathbf T_\circ)=\pi^{\mathrm R}(\mathbf T_\circ)/Z_{\mathbf X}\ge1-\alpha$. Finally, $1\ge\Pi(M_{\mathrm{eff}}=0\mid Y)+\Pi(M_{\mathrm{eff}}=1\mid Y)\ge(1+\kappa_0)\,\Pi(M_{\mathrm{eff}}=0\mid Y)$.
\end{proof}

\noindent The intercept also determines the intervals for $f$ when the ensemble is empty. Given $M_{\mathrm{eff}}=0$ and $\sigma^2$, the function is $\bar Y+\mu_0$ with
\begin{align*}
\mu_0\mid M_{\mathrm{eff}}=0,\sigma^2,Y
&\sim N\Big(\frac{\mathbf 1_n^\top Y^c}{n+\sigma^2/\sigma_{\mathrm{int}}^2},\ \frac{\sigma^2}{n+\sigma^2/\sigma_{\mathrm{int}}^2}\Big)\\
&=N\Big(0,\ \frac{\sigma^2}{n+\sigma^2/\sigma_{\mathrm{int}}^2}\Big) \qquad\big\{\text{conjugate normal update, }\mathbf 1_n^\top Y^c=0\big\},
\end{align*}
so the interval for the level has the usual width of order $\sigma/\sqrt n$. Omitting the intercept would put all conditional mass on $\bar Y$.

\section{MCMC sampling details}\label{Appendix::C}

In this section, we provide details on the MCMC sampler of Algorithm~\ref{Alg::SizeBART_MCMC}, which gives the update order. The subsections below specify the transition kernels and establish their invariance. Additional implementation details are given in Appendix~\ref{Appendix::C::Implementation}. We first introduce the notation used throughout this section below:

\begin{itemize}
  \item The sampler targets $\tilde\pi$ in \eqref{Eq::ExtendedTarget} on the state $x=(M,\mathcal{E},\mathbf{G},\mu_0,\sigma^2)$. Here, $M=M_{\mathrm{eff}}$ is the number of active trees, $\mathcal{E}=(e_1,\ldots,e_M)$ is the ensemble, with $e_m=(\mathbf{T}_m,\boldsymbol{\mu}_m)$ denoting the structure and leaf values of tree $m$, and $\mathbf{G}=(G_1,\ldots,G_M)$ contains the auxiliary counts defined in Section~\ref{Sec::3.3}. Each $G_m$ remains attached to its tree under insertion, deletion, and reordering. The intercept and noise variance are denoted by $\mu_0$ and $\sigma^2$.

  \item Let $g(\mathbf x;\mathbf T,\boldsymbol\mu)$ denote the prediction from a tree at $\mathbf x$, $K_m$ the number of leaves of tree $m$, and $\mu_{mk}$ its $k$th leaf value. With centered responses $Y^c=Y-\bar Y$, the full residual is $R=Y^c-\mu_0\mathbf 1_n-\sum_{m=1}^M g(\mathbf{X};\mathbf{T}_m,\boldsymbol{\mu}_m)$, and the partial residual for tree $m$ is $R_m=R+g(\mathbf{X};\mathbf{T}_m,\boldsymbol{\mu}_m)$. For leaf $k$, let $\mathcal{I}_{mk}$ be its observation indices, $n_{mk}=|\mathcal{I}_{mk}|$, and $s_{mk}(v)=\sum_{i\in\mathcal{I}_{mk}}v_i$.

  \item We write $N_{\mathrm{leaf}}=\sum_mK_m$ for the total number of leaves, $S_\mu=\sum_{m,k}\mu_{mk}^2$, and $\tau_M^2=\sigma_\mu^2/M$ for the leaf variance conditional on $M$ (Equation~\ref{Eq::LeafPrior}). The remaining hyperparameters are $(a_\theta,b_\theta)$ for the Beta prior on $\theta$, $\sigma_{\mathrm{int}}^2$ for the intercept variance, and $(\nu,\lambda)$ for the noise-variance prior (Section~\ref{Sec::32}).

  \item Under the branching-process prior $\pi^{\mathrm R}$, a node at depth $d$ splits with probability $\alpha(1+d)^{-\beta}$, with the splitting rule drawn uniformly from the available covariates and cut-points. The restricted tree prior $\pi_{\mathbf X}$ is supported on $\mathcal A_{\mathbf X}$, the set of trees with at least $n_{\min}$ observations per leaf, and has normalizing constant $Z_{\mathbf X}=\pi^{\mathrm R}(\mathcal A_{\mathbf X})$ (Equation~\ref{Eq::TreePrior}). We denote the stump by $\mathbf T_\circ$. The number of proposals from $\pi^{\mathrm R}$ until acceptance follows $p_Z(g)=Z_{\mathbf X}(1-Z_{\mathbf X})^{g-1}$, with size-biased distribution $\varsigma(g)=gZ_{\mathbf X}p_Z(g)$ (Section~\ref{Sec::3.3}). We use $\mathrm{BB}(M)$ for the Beta--Binomial prior on ensemble size and $\phi(\cdot\,;a,v)$ for the $N(a,v)$ density. The acceptance ratios depend on
  $\pi_{\mathbf X}(\mathbf T)\varsigma(g)
  =\pi^{\mathrm R}(\mathbf T)\indic\{\mathbf T\in\mathcal A_{\mathbf X}\}g\,p_Z(g),$
  avoiding direct evaluation of $Z_{\mathbf X}$.
\end{itemize}

All posterior calculations use the centered responses $Y^c$. We assume $n\ge n_{\min}\ge1$, $\alpha\in(0,1)$, $\beta>0$, $a_\theta,b_\theta>0$, and $\nu,\lambda,\sigma_\mu^2,\sigma_{\mathrm{int}}^2>0$. The state space consists of $x=(M,\mathcal E,\mathbf G,\mu_0,\sigma^2)$ with $0\le M\le M_{\max}$, $\mathbf T_m\in\mathcal A_{\mathbf X}$ satisfying $\pi^{\mathrm R}(\mathbf T_m)>0$, $G_m\ge1$ (with $G_m=1$ if $Z_{\mathbf X}=1$), $\boldsymbol\mu_m,\mu_0\in\mathbb R$, and $\sigma^2>0$. All updates except the intercept update condition on $\mu_0$ through $R$. On this state space, $\tilde\pi$ has a strictly positive density with respect to the reference measure in Proposition~\ref{Prop:Collapsed}, augmented by counting measure on $\mathbf G$. On an accepted birth, \textsc{GeomCount} independently draws trees from $\pi^{\mathrm R}$ until the first admissible tree and returns the number drawn.

\subsection{Proof of Proposition~\ref{Prop:Collapsed}}
\label{Appendix::C::Collapsed}

We prove Proposition~\ref{Prop:Collapsed} in three steps. The intercept enters only through its prior factor $\phi(\mu_0;0,\sigma_{\mathrm{int}}^2)$ and through the likelihood, where $f$ includes $\mu_0$, and it is carried along unchanged in every step, so we suppress it from the displays. We first integrate the inactive trees and $\theta$ out of the labeled model. We then sum over the labels of the active trees, and finally we identify the conditional distributions of $\theta$ and of the labels.

\emph{Step 1: integrating out the inactive trees and $\theta$.} In the labeled parameterization of Sections~\ref{Sec::31}--\ref{Sec::32}, let $S(\mathbf w)=\{m:w_m=1\}$ denote the set of active labels and $M=|S(\mathbf w)|$. Write $L(Y;f,\sigma^2)=\prod_{i=1}^n\phi\{Y_i;f(\mathbf X_i),\sigma^2\}$, and let $h(\cdot\mid\mathbf T)$ be the leaf distribution of an inactive tree. The joint density of the labeled ensemble, $\theta$, $\sigma^2$, and $Y$ is
\begin{multline*}
p(\mathbf w,\theta,\{\mathbf T_m,\boldsymbol\mu_m\}_{m=1}^{M_{\max}},\sigma^2,Y)
=\frac{\theta^{a_\theta+M-1}(1-\theta)^{b_\theta+M_{\max}-M-1}}{B(a_\theta,b_\theta)}
\prod_{m\in S(\mathbf w)}\Big\{\pi_{\mathbf X}(\mathbf T_m)\prod_{k=1}^{K_m}\phi(\mu_{mk};0,\tau_M^2)\Big\}\\
\times\prod_{m\notin S(\mathbf w)}\Big\{\pi_{\mathbf X}(\mathbf T_m)\,h(\boldsymbol\mu_m\mid\mathbf T_m)\Big\}\,
L\Big(Y;\sum_{m\in S(\mathbf w)}g(\,\cdot\,;\mathbf T_m,\boldsymbol\mu_m),\sigma^2\Big)\,p(\sigma^2).
\end{multline*}
The likelihood does not involve the inactive trees. Summing over their structures and integrating over their leaves and over $\theta$, we obtain, for a fixed active-label set $S$ of size $M$,
\begin{align*}
&\int\sum_{\{\mathbf T_m\}_{m\notin S}}\int p(\mathbf w,\theta,\{\mathbf T_m,\boldsymbol\mu_m\},\sigma^2,Y)\,d\{\boldsymbol\mu_m\}_{m\notin S}\,d\theta\\
&\quad=\int_0^1\frac{\theta^{a_\theta+M-1}(1-\theta)^{b_\theta+M_{\max}-M-1}}{B(a_\theta,b_\theta)}\,d\theta\;
\prod_{m\in S}\Big\{\pi_{\mathbf X}(\mathbf T_m)\prod_{k=1}^{K_m}\phi(\mu_{mk};0,\tau_M^2)\Big\}\\
&\qquad\times L\Big(Y;\sum_{m\in S}g(\,\cdot\,;\mathbf T_m,\boldsymbol\mu_m),\sigma^2\Big)\,p(\sigma^2)\quad\big\{\text{each inactive-tree factor integrates to one}\big\}\\
&\quad=\frac{B(a_\theta+M,b_\theta+M_{\max}-M)}{B(a_\theta,b_\theta)}
\prod_{m\in S}\Big\{\pi_{\mathbf X}(\mathbf T_m)\prod_{k=1}^{K_m}\phi(\mu_{mk};0,\tau_M^2)\Big\}\\
&\qquad\times L\Big(Y;\sum_{m\in S}g(\,\cdot\,;\mathbf T_m,\boldsymbol\mu_m),\sigma^2\Big)\,p(\sigma^2)\quad\big\{\text{Beta integral}\big\}.
\end{align*}
This density depends on $S$ only through its size $M$.

\emph{Step 2: summing over the labels.} Let $\mathcal E=(e_1,\dots,e_M)$, $e_r=(\mathbf T_r,\boldsymbol\mu_r)$, list the active trees in increasing order of their labels. For each of the $\binom{M_{\max}}{M}$ subsets $S=\{s_1<\dots<s_M\}$, there is exactly one labeled configuration with ordered active list $\mathcal E$, obtained by assigning $e_r$ to label $s_r$. By Step 1 these configurations have the same density. Therefore
\begin{align*}
\pi(M,\mathcal E,\sigma^2\mid Y)
&\propto\binom{M_{\max}}{M}\frac{B(a_\theta+M,b_\theta+M_{\max}-M)}{B(a_\theta,b_\theta)}
\prod_{m=1}^M\Big\{\pi_{\mathbf X}(\mathbf T_m)\prod_{k=1}^{K_m}\phi(\mu_{mk};0,\tau_M^2)\Big\}\\
&\qquad\times L\Big(Y;\sum_{m=1}^Mg(\,\cdot\,;\mathbf T_m,\boldsymbol\mu_m),\sigma^2\Big)\,p(\sigma^2)\quad\big\{\text{sum over the }\textstyle\binom{M_{\max}}{M}\text{ label sets}\big\}\\
&=\mathrm{BB}(M)\prod_{m=1}^M\Big\{\pi_{\mathbf X}(\mathbf T_m)\prod_{k=1}^{K_m}\phi(\mu_{mk};0,\tau_M^2)\Big\}\\
&\qquad\times L\Big(Y;\sum_{m=1}^Mg(\,\cdot\,;\mathbf T_m,\boldsymbol\mu_m),\sigma^2\Big)\,p(\sigma^2)\quad\big\{\text{definition of }\mathrm{BB}(M)\big\},
\end{align*}
which is \eqref{Eq::CollapsedTarget}. The product over trees and the sum $\sum_mg(\,\cdot\,;\mathbf T_m,\boldsymbol\mu_m)$ are symmetric in the elements of $\mathcal E$, so the density is invariant under their permutation.

\emph{Step 3: the conditional distributions.} In Step 1, the only factor that involves $\theta$ is $\theta^{a_\theta+M-1}(1-\theta)^{b_\theta+M_{\max}-M-1}$, so $\theta\mid M,\mathcal E,\sigma^2,Y\sim\mathrm{Beta}(a_\theta+M,b_\theta+M_{\max}-M)$. Moreover, given $M$ and $\mathcal E$, the $\binom{M_{\max}}{M}$ label sets have equal density by Step 2. Hence, conditionally on $M$, $S(\mathbf w)$ is uniformly distributed over the $M$-subsets of $\{1,\dots,M_{\max}\}$ and is independent of $(\mathcal E,\sigma^2,\theta)$.

Finally, $M_{\mathrm{eff}}=M$, and both $f-\mu_0=\sum_{m=1}^Mg(\,\cdot\,;\mathbf T_m,\boldsymbol\mu_m)$ and every permutation-invariant function of the active tree structures depend on the labeled ensemble only through $\mathcal E$. Together with Step 3, this shows that the joint posterior of $(M_{\mathrm{eff}},f,\sigma^2,\theta)$, and of every such function, is the same under the collapsed and the labeled parameterizations.
\qed

\subsection{Cut-points, rule availability, and the tree prior}\label{Appendix::C::Cutpoints}

Let $u_{j1}<\dots<u_{jU_j}$ be the distinct observed values of covariate $j$. We use the $U_j-1$ midpoints between consecutive values when $U_j\le C_{\max}+1$, and $C_{\max}$ equally spaced interior points over the observed range otherwise, with default $C_{\max}=100$. Denote the resulting cut-points by $c_{j1}<\dots<c_{jC_j}$. This rule agrees
with the usual BART construction for continuous and binary covariates. The grid depends only on $\mathbf X$ and is held fixed throughout estimation and prediction. We encode each observation by $b_{ij}=|\{l:c_{jl}\le X_{ij}\}|$, so that $X_{ij}<c_{jl}$ if and only if $b_{ij}<l$. Observations equal to a cut-point are assigned to the right child.

For each node $\eta$, let $(\underline{b}_j(\eta),\overline{b}_j(\eta))$ denote its range of bin indices for covariate $j$, initialized at $(0,C_j+1)$ for the root. A split $(j,l)$ replaces this range by $(\underline{b}_j(\eta),l)$ and $(l,\overline{b}_j(\eta))$ in the left and right children, respectively, leaving the other covariate ranges unchanged. The available cut-points and splitting variables are
\[
\mathcal{C}_j(\eta)=\{\underline{b}_j(\eta)+1,\dots,\overline{b}_j(\eta)-1\},
\qquad
\mathcal{V}(\eta)=\{j:\mathcal{C}_j(\eta)\neq\emptyset\}.
\]
A node is growable if $\mathcal{V}(\eta)\neq\emptyset$, and a split is admissible only if both resulting leaves contain at least $n_{\min}$ observations.

The procedure $\textsc{DrawRule}(\eta)$ samples uniformly from $\mathcal{V}(\eta)$ and then uniformly from $\mathcal{C}_j(\eta)$, giving
$\Pr\{(j,l)\mid\eta\}=\{|\mathcal{V}(\eta)|\,|\mathcal{C}_j(\eta)|\}^{-1}$.
For a node at depth $d_\eta$, define its splitting probability as
$P_\eta=\alpha(1+d_\eta)^{-\beta}\indic\{\mathcal V(\eta)\ne\emptyset\}$.
The resulting branching-process prior is
\begin{equation}\label{Eq::TreePriorR}
\pi^{\mathrm R}(\mathbf{T})=\prod_{\eta\ \mathrm{internal}}\frac{P_\eta}{|\mathcal{V}(\eta)|\,|\mathcal{C}_{j_\eta}(\eta)|}\prod_{\eta\ \mathrm{leaf}}(1-P_\eta),
\end{equation}
where $j_\eta$ denotes the splitting variable at node $\eta$. Since the stump has probability at least $1-\alpha$, the normalizing constant satisfies $Z_{\mathbf X}\ge\pi^{\mathrm R}(\mathbf T_\circ)\ge1-\alpha$.

Recursive sampling from \eqref{Eq::TreePriorR} terminates because each split reduces the available range of at least one covariate. The restricted prior $\pi_{\mathbf X}$ in \eqref{Eq::TreePrior} is obtained by conditioning $\pi^{\mathrm R}$ on $\mathcal A_{\mathbf X}$. We denote the growable leaves of $\mathbf T$ by $\mathcal L_{\mathrm g}(\mathbf T)$ and its internal nodes with two leaf children by $\mathcal N(\mathbf T)$. The procedure $\textsc{LazyPriorTree}$ samples directly from $\pi^{\mathrm R}$.

\subsection{Leaf-integrated likelihood and conjugate leaf update}\label{Appendix::C::Leaf}

For a tree $\mathbf T$ with $K$ leaves and residual vector $v\in\mathbb R^n$, let $n_k$ and $s_k=s_k(v)$ denote the number of observations and residual sum in leaf $k$, respectively. Define $V_k=(n_k/\sigma^2+1/\tau^2)^{-1}$ and $\hat\mu_k=V_ks_k/\sigma^2$. By normal conjugacy,
\begin{equation}\label{Eq::ConjIdentity}
\prod_{k=1}^{K}\phi(\mu_k;0,\tau^2)\prod_{i=1}^{n}\phi\big(v_i-g(\mathbf{X}_i;\mathbf{T},\boldsymbol{\mu});0,\sigma^2\big)
=
\Psi(\mathbf{T};v,\tau^2,\sigma^2)
\prod_{i=1}^{n}\phi(v_i;0,\sigma^2)
\prod_{k=1}^{K}\phi(\mu_k;\hat\mu_k,V_k),
\end{equation}
where
\begin{equation}\label{Eq::Psi}
\Psi(n_\eta,s_\eta;\tau^2,\sigma^2)=\Big(\frac{\sigma^2}{\sigma^2+n_\eta\tau^2}\Big)^{1/2}\exp\Big\{\frac{\tau^2s_\eta^2}{2\sigma^2(\sigma^2+n_\eta\tau^2)}\Big\}
\end{equation}
is the Bayes factor for a $N(0,\tau^2)$ shift in the mean of node $\eta$, and $\Psi(\mathbf T;v,\tau^2,\sigma^2)=\prod_{k=1}^K\Psi(n_k,s_k;\tau^2,\sigma^2)$. Integrating \eqref{Eq::ConjIdentity} over the leaf parameters gives $p(R_m\mid\mathbf{T}_m,\sigma^2,M) = \Psi(\mathbf{T}_m;R_m,\tau_M^2,\sigma^2) \prod_i\phi(R_{m,i};0,\sigma^2)$, where the second factor is constant in $\mathbf{T}_m$. The leaf parameters are updated independently from their full conditionals,
$\mu_{mk}\mid\mathbf T_m,R_m,\sigma^2,M\sim N(\hat\mu_{mk},V_{mk})$, for $k=1,\dots,K_m$.

\paragraph{Joint update of two trees.}
For the partner moves in Appendix~\ref{Appendix::PartnerBD}, let $\boldsymbol\Phi_{ab}=[\boldsymbol\Phi_a,\boldsymbol\Phi_b]$ be the joint leaf-indicator matrix of trees $\mathbf T_a$ and $\mathbf T_b$. Define $\boldsymbol\Gamma_{ab}=\boldsymbol\Phi_{ab}^\top\boldsymbol\Phi_{ab}$, $\mathbf s_{ab}(v)=\boldsymbol\Phi_{ab}^\top v$, and $\mathbf A_{ab}=\boldsymbol\Gamma_{ab}+(\sigma^2/\tau^2)\mathbf I$. The joint leaf-integrated likelihood ratio is
\begin{equation}\label{Eq::Psi2}
\Psi_2(\mathbf{T}_a,\mathbf{T}_b;v,\tau^2,\sigma^2)
=
\left|\mathbf{I}+\frac{\tau^2}{\sigma^2}\boldsymbol\Gamma_{ab}\right|^{-1/2}
\exp\left\{
\frac{\mathbf{s}_{ab}(v)^\top\mathbf{A}_{ab}^{-1}\mathbf{s}_{ab}(v)}
{2\sigma^2}
\right\}.
\end{equation}
Writing $\boldsymbol\beta=(\boldsymbol\mu_a^\top,\boldsymbol\mu_b^\top)^\top$, the corresponding conjugate identity is
\begin{equation}\label{Eq::ConjIdentity2}
\prod_{j=1}^{K_a+K_b}\phi(\beta_j;0,\tau^2)
\prod_{i=1}^n
\phi\big(v_i-(\boldsymbol\Phi_{ab}\boldsymbol{\beta})_i;0,\sigma^2\big)
=
\Psi_2(\mathbf{T}_a,\mathbf{T}_b;v,\tau^2,\sigma^2)
\prod_{i=1}^n\phi(v_i;0,\sigma^2)
\phi_{K_a+K_b}\big(\boldsymbol{\beta};
\hat{\boldsymbol{\beta}},\mathbf{V}\big),
\end{equation}
where $\hat{\boldsymbol\beta}=\mathbf A_{ab}^{-1}\mathbf s_{ab}(v)$ and $\mathbf V=\sigma^2\mathbf A_{ab}^{-1}$. Hence, $\Psi_2$ is the leaf-integrated likelihood ratio for the two-tree update, and we draw the leaf parameters jointly from
$N(\hat{\boldsymbol{\beta}},\mathbf{V})$. Integrating \eqref{Eq::ConjIdentity2} over $\boldsymbol\beta$ also gives the equivalent representation $\Psi_2(\mathbf T_a,\mathbf T_b;v,\tau^2,\sigma^2)=\phi_n(v;\mathbf 0,\sigma^2\mathbf I+\tau^2\boldsymbol\Phi_{ab}\boldsymbol\Phi_{ab}^\top)/\phi_n(v;\mathbf 0,\sigma^2\mathbf I)$. When only one tree is present, these expressions reduce to \eqref{Eq::Psi} and \eqref{Eq::ConjIdentity}.

\subsection{Tree-structure updates}\label{Appendix::TreeUpdate}

Conditional on $M$ and integrating out $\boldsymbol{\mu}_m$, the full conditional of $\mathbf T_m$ is
\begin{equation}\label{Eq::TreeCond}
\pi(\mathbf{T}_m\mid\cdot) \;\propto\; \pi^{\mathrm R}(\mathbf{T}_m)\,\indic\{\mathbf{T}_m\in\mathcal{A}_{\mathbf{X}}\}\,\Psi(\mathbf{T}_m;R_m,\tau_M^2,\sigma^2).
\end{equation}
The normalizing constant $Z_{\mathbf X}$ and the auxiliary-count density cancel in the acceptance ratios. Write $h(\mathbf T)$ for the right-hand side of \eqref{Eq::TreeCond}. Each of the $H_T$ updates selects grow, prune, change or cut-point redraw with probabilities $(\rho_G,\rho_P,\rho_C,\rho_Q)$ for a non-stump and selects grow for a stump. For grow, choose uniformly among growable leaves and draw the new rule by $\textsc{DrawRule}$. For prune or change, choose uniformly among nodes with two leaf children, then remove the split or draw a replacement rule, respectively. With $q$ the resulting proposal probability, including the move selection, accept a grow, prune or change with probability
\begin{equation}\label{Eq::TreeMH}
\min\left\{1,\frac{h(\mathbf T')q(\mathbf T\mid\mathbf T')}{h(\mathbf T)q(\mathbf T'\mid\mathbf T)}\right\}.
\end{equation}
These are the Metropolis--Hastings tree moves of \citet{chipman1998bayesian}, with change proposals restricted to nodes with two leaf children, no swap move, and the restricted support in \eqref{Eq::TreeCond}. A proposed rule drawn from its prior cancels the corresponding prior factor. An unavailable move or one violating the minimum leaf size leaves the tree unchanged. More generally, unavailable proposals, including those that would take $M$ outside $\{0,\dots,M_{\max}\}$, result in self-transitions. We call such a step a null move, meaning that no new state is proposed and the chain remains at its current state. Below, $\Psi$ uses the partial residual $R_m$ and variances $(\tau_M^2,\sigma^2)$.

\paragraph{Cut-point redraw.}
Select $\eta$ uniformly from $\mathcal N(\mathbf T)$ and retain its splitting variable $j$. Write $(\underline b,\overline b)=(\underline b_j(\eta),\overline b_j(\eta))$. For each candidate cut-point $l'\in\mathcal C_j(\eta)$, the splitting probabilities of the resulting children are
\[
P_{\mathrm L}(l')=\alpha(2+d_\eta)^{-\beta}\,\indic\{|\mathcal{V}(\eta)|\ge2\ \text{or}\ l'-\underline b\ge2\},\qquad
P_{\mathrm R}(l')=\alpha(2+d_\eta)^{-\beta}\,\indic\{|\mathcal{V}(\eta)|\ge2\ \text{or}\ \overline b-l'\ge2\}.
\]
Let $(n_{\mathrm L}(l'),s_{\mathrm L}(l'))$ and $(n_{\mathrm R}(l'),s_{\mathrm R}(l'))$ denote the corresponding leaf counts and residual sums. We sample $l'$ with probability $w_\eta(l')/W_\eta$, where
\begin{equation}\label{Eq::CutGibbs}
\begin{gathered}
w_\eta(l')=(1-P_{\mathrm L}(l'))(1-P_{\mathrm R}(l'))\,
\Psi\big(n_{\mathrm L}(l'),s_{\mathrm L}(l')\big)\,
\Psi\big(n_{\mathrm R}(l'),s_{\mathrm R}(l')\big)\,
\indic\{n_{\mathrm L}(l')\ge n_{\min},\,n_{\mathrm R}(l')\ge n_{\min}\},\\
W_\eta=\sum_{l'\in\mathcal{C}_j(\eta)}w_\eta(l').
\end{gathered}
\end{equation}

Following the structure updates, we draw $\boldsymbol\mu_m$ from its full conditional given the updated $\mathbf T_m$ (Appendix~\ref{Appendix::C::Leaf}).

\begin{lemma}\label{Lem:TreeKernel}
Fix $M$ and a tree index $m$. A structure update consisting of a grow, prune, change, or cut-point-redraw step targeting \eqref{Eq::TreeCond}, followed by a draw of $\boldsymbol{\mu}_m$ from its full conditional, leaves $\pi(\mathbf{T}_m,\boldsymbol{\mu}_m\mid\mathrm{rest})$ invariant. The same result holds when any fixed number $H_T\ge1$ of structure steps precedes the leaf update. Consequently, the tree update leaves both \eqref{Eq::CollapsedTarget} and \eqref{Eq::ExtendedTarget} invariant.
\end{lemma}

\begin{proof}
Grow and prune form a reversible pair of Metropolis--Hastings moves targeting \eqref{Eq::TreeCond}. The Metropolis--Hastings ratio accounts for the state-dependent move probabilities $\rho_t(\mathbf T)$ and the rule-selection probability. The latter cancels with the corresponding factor in the tree prior \eqref{Eq::TreePriorR}, giving \eqref{Eq::TreeMH} \citep{chipman1998bayesian}. The same cancellation applies to the change move. The cut-point redraw is a Gibbs update from the conditional distribution of the cut-point at $\eta$ given the remainder of $\mathbf T_m$, with probabilities proportional to $w_\eta$ in \eqref{Eq::CutGibbs}. Proposals outside $\mathcal A_{\mathbf X}$ have zero target probability and are therefore rejected.

Each structure step is thus reversible with respect to \eqref{Eq::TreeCond}, as is any fixed number $H_T$ of successive steps. By \eqref{Eq::ConjIdentity}, this distribution is the marginal of $\pi(\mathbf T_m,\boldsymbol\mu_m\mid\mathrm{rest})$ obtained by integrating out $\boldsymbol\mu_m$. Drawing $\boldsymbol\mu_m$ from its conjugate full conditional after the structure updates therefore preserves the joint conditional distribution. Since neither $M$ nor $G_m$ changes during the update, and $G_m$ is independent of tree $m$ given $\mathbf T_m\in\mathcal A_{\mathbf X}$, both \eqref{Eq::CollapsedTarget} and \eqref{Eq::ExtendedTarget} remain invariant.
\end{proof}

Grow and prune alone are sufficient for irreducibility on
$\mathcal{A}_{\mathbf{X}}$. Any
$\mathbf{T}\in\mathcal{A}_{\mathbf{X}}$ can be constructed from the stump by growing its internal nodes in ancestral order. Every intermediate tree remains in $\mathcal{A}_{\mathbf{X}}$ because each of its leaves is a union of leaves of the final tree. Each required move also has positive prior and proposal probability.

\paragraph{Internal cut-point redraw.}
The change and cut-point redraw moves described above modify splitting rules only at nodes with two leaf children. Their acceptance ratios and conditional probabilities therefore depend only on the observation counts and residual sums of the two children. Modifying a split at a higher level of the tree requires pruning its descendants, which may be unlikely when the subtree provides a good fit to the data. This can lead to poor mixing in small ensembles, particularly when individual trees capture sharp local features such as narrow bumps. To address this issue, we introduce a move that redraws the cut-point at an internal node and repartitions the observations in its subtree.

Let $\mathcal{I}(\mathbf{T})$ denote the set of internal nodes of $\mathbf{T}$. We select $\eta$ uniformly from $\mathcal{I}(\mathbf{T})$ and retain its splitting variable $j$ and all other splitting rules. For each $l'\in\mathcal{C}_j(\eta)$, let $\mathbf{T}^{(l')}$ denote the tree obtained by replacing the cut-point at $\eta$ with $l'$. Reallocating the observations according to the new rule at $\eta$ and the existing rules of its descendants may change the counts $n_k(l')$ and residual sums $s_k(l')$ of all leaves below $\eta$. We draw $l'$ with probability proportional to
\begin{equation}\label{Eq::InternalGibbs}
w^{\mathrm I}_\eta(l')=\pi^{\mathrm R}\big(\mathbf{T}^{(l')}\big)\,\indic\big\{\mathbf{T}^{(l')}\in\mathcal{A}_{\mathbf{X}}\big\}\prod_{k\ \mathrm{leaf\ below}\ \eta}\Psi\big(n_k(l'),s_k(l')\big),
\end{equation}
and subsequently draw $\boldsymbol\mu_m$ from its full conditional. For the prior factor to be positive, all cut-points on $x_j$ in the left subtree of $\eta$ must lie below $l'$ and those in the right subtree must lie above $l'$. Within this support, changing $l'$ affects the prior probability in \eqref{Eq::TreePriorR} through the descendants whose range in $x_j$ is bounded by the cut-point at $\eta$. In particular, it may change the sets of available cut-points and splitting variables, as well as the growability of descendant leaves. The minimum leaf-size constraint further requires at least $n_{\min}$ observations in each leaf below $\eta$. When both children of $\eta$ are leaves, \eqref{Eq::InternalGibbs} reduces to \eqref{Eq::CutGibbs}.

At each visit to a tree, following the structure updates of Lemma~\ref{Lem:TreeKernel} and before drawing the leaf parameters, we perform $\lfloor r\rfloor+U$ internal cut-point redraws, where $r=H_I/M$ and $U\sim\mathrm{Bernoulli}(r-\lfloor r\rfloor)$. When $M$ remains fixed during the scan, this gives $H_I$ internal redraws in expectation per iteration. For a stump, the redraw is a null move.

\begin{lemma}\label{Lem:InternalRedraw}
Fix $M$ and a tree index $m$. An internal cut-point redraw followed by a draw of the leaf parameters leaves $\pi(\mathbf{T}_m,\boldsymbol{\mu}_m\mid\mathrm{rest})$ invariant. The same result holds when the number of internal redraws preceding the leaf draw depends only on $M$ and independent randomization. Consequently, the tree update with internal redraws leaves both \eqref{Eq::CollapsedTarget} and \eqref{Eq::ExtendedTarget} invariant on each slice $\{M=M'\}$.
\end{lemma}

\begin{proof}
For a fixed internal node $\eta$, neither the candidate set $\mathcal C_j(\eta)$ nor the set of internal nodes changes with the cut-point at $\eta$. The factors in \eqref{Eq::TreeCond} that depend on this cut-point are collected in $w^{\mathrm I}_\eta$ in \eqref{Eq::InternalGibbs}. The redraw is therefore a Gibbs update from the full conditional distribution of the cut-point at $\eta$ given the remainder of $\mathbf T_m$. Selecting $\eta$ uniformly yields a mixture of these reversible kernels.

The number of redraws depends on the state only through $M$, which remains unchanged during the redraws. Thus, on each slice $\{M=M'\}$, the resulting update is a fixed mixture of powers of an invariant kernel. The subsequent draw of the leaf parameters completes the argument as in the proof of Lemma~\ref{Lem:TreeKernel}.
\end{proof}

\subsection{Birth--death moves on the number of trees}\label{Appendix::BirthDeath}

We propose birth and death moves with probabilities $\rho_b(M)$ and $\rho_d(M)=1-\rho_b(M)$, respectively, where $\rho_b(0)=1$, $\rho_b(M_{\max})=0$, and $\rho_b(M)=1/2$ otherwise.

\paragraph{Proposal for a new tree.}
Let $\mathcal{V}_0=\mathcal{V}(\mathrm{root})$ and $\mathcal{C}_{j,0}=\mathcal{C}_j(\mathrm{root})$. For a root split $(j,l)$, denote the resulting single-split tree by $\mathbf{T}_{(j,l)}$ and let $v_{jl}=1$ if both leaves contain at least $n_{\min}$ observations and zero otherwise. The set of valid root splits is then $\mathcal{R}_0=\{(j,l):j\in\mathcal{V}_0,\ l\in\mathcal{C}_{j,0},\ v_{jl}=1\}$. Given a residual vector $v$, we propose a new tree from the mixture
\begin{equation}\label{Eq::BirthProposal}
\begin{gathered}
q_T(\mathbf{T}\mid v,\tau^2,\sigma^2)
=
\omega\,\pi^{\mathrm R}(\mathbf{T})
+
(1-\omega)\,q_S(\mathbf{T}\mid v,\tau^2,\sigma^2),
\\
q_S(\mathbf{T}_{(j,l)}\mid v,\tau^2,\sigma^2)
=
\frac{\xi_{jl}}{Z_S},\qquad
\xi_{jl}
=
\frac{
\Psi(n^L_{jl},s^L_{jl};\tau^2,\sigma^2)
\Psi(n^R_{jl},s^R_{jl};\tau^2,\sigma^2)}
{|\mathcal{V}_0|\,|\mathcal{C}_{j,0}|},
\qquad
Z_S=\sum_{(j,l)\in\mathcal{R}_0}\xi_{jl}.
\end{gathered}
\end{equation}
The first component samples directly from $\pi^{\mathrm R}$ using the branching process in \eqref{Eq::TreePriorR}, while the second assigns greater probability to valid single-split trees with larger marginal likelihoods under the current residual. We compute the leaf counts and residual sums $(n^L_{jl},s^L_{jl},n^R_{jl},s^R_{jl})$ exactly from $v$, ensuring that the birth and reverse death moves evaluate $q_T$ at the same residual. We set $\omega=1/2$ unless $\mathcal{R}_0=\emptyset$, in which case we set $\omega=1$. Given a valid proposed tree $\mathbf{T}^*$, we propose its leaf parameters from their conjugate conditional distribution with $\tau^2=\tau^2_{M+1}$.

\paragraph{Birth.}
Given the current state $x=(M,\mathcal{E},\mathbf{G},\mu_0,\sigma^2)$ and residual $R$, we propose $\mathbf{T}^*\sim q_T(\cdot\mid R,\tau^2_{M+1},\sigma^2)$. Invalid trees are rejected. Otherwise, we accept the birth with probability $\min\{1,r_M(x,\mathbf{T}^*)\}$, where
\begin{equation}\label{Eq::BDratio}
r_M(x,\mathbf{T}^*) =
\frac{(M_{\max}-M)(a_\theta+M)}
{(M+1)(b_\theta+M_{\max}-M-1)}
\cdot
\frac{\rho_d(M+1)}{\rho_b(M)}
\cdot
\Lambda_M(x)
\cdot
\frac{
\pi^{\mathrm R}(\mathbf{T}^*)\,
\indic\{\mathbf{T}^*\in\mathcal{A}_{\mathbf{X}}\}\,
\Psi(\mathbf{T}^*;R,\tau^2_{M+1},\sigma^2)}
{q_T(\mathbf{T}^*\mid R,\tau^2_{M+1},\sigma^2)}.
\end{equation}
The factor $\Lambda_M(x)$ accounts for the change in the prior variance of the existing leaf parameters as the ensemble size increases from $M$ to $M+1$. For $M\ge1$,
\[
\Lambda_M(x)
=
\prod_{m=1}^{M}\prod_{k=1}^{K_m}
\frac{\phi(\mu_{mk};0,\tau^2_{M+1})}
{\phi(\mu_{mk};0,\tau^2_M)}
=
\Big(\frac{M+1}{M}\Big)^{N_{\mathrm{leaf}}(x)/2}
\exp\!\Big\{-\frac{S_\mu(x)}{2\sigma_\mu^2}\Big\},
\]
where $N_{\mathrm{leaf}}(x)=\sum_mK_m$ and $S_\mu(x)=\sum_{m,k}\mu_{mk}^2$. We set $\Lambda_0\equiv1$. Upon acceptance, we draw the leaf parameters from their conjugate conditional distribution and sample the auxiliary count $G^*\sim p_Z$ using $\textsc{GeomCount}$.

\paragraph{Death.}
Given a state with $M+1$ active trees, we select a tree $u$ uniformly for removal. Let $x$ denote the proposed state with $M$ trees and $R=R'+g(\mathbf{X};\mathbf{T}'_u,\boldsymbol{\mu}'_u)$ its residual. We accept the death with probability $\min\{1,1/r_M(x,\mathbf{T}'_u)\}/G'_u$, where $r_M$ is evaluated at the reduced state $x$ using \eqref{Eq::BDratio}. Both the proposal density and the Bayes factor are thus evaluated using the residual obtained after removing tree $u$.

\begin{prop}\label{Prop:BD}
The birth--death kernel satisfies detailed balance with respect to the extended target \eqref{Eq::ExtendedTarget}.
\end{prop}

\begin{proof}
The move leaves $\mu_0$ and $\sigma^2$ unchanged and changes the number of active trees by one. We verify detailed balance for a birth and its reverse death between a fixed pair of states, in four steps.

\emph{Step 1: the pair of states and the dimension matching.} Let $x=(M,\mathcal E,\mathbf G,\mu_0,\sigma^2)$ have $M<M_{\max}$ trees and residual $R$, and let $x'=\mathrm{ins}_u(x,e^*,G^*)$ be the $(M+1)$-tree state obtained by inserting the tree $e^*=(\mathbf T^*,\boldsymbol\mu^*)$ with auxiliary count $G^*$ into slot $u\in\{1,\dots,M+1\}$. Here, $\mathrm{ins}_u$ places the new tree in slot $u$ and, if $u\le M$, moves the tree previously in slot $u$ to slot $M+1$, and $\mathrm{del}_u$ removes the tree in slot $u$ of an $(M+1)$-tree state and, if $u\le M$, moves the tree in slot $M+1$ into slot $u$. All other trees keep their slots. For a fixed slot $u$, the map $(x,e^*,G^*)\mapsto x'$ is a bijection with inverse $x'\mapsto(\mathrm{del}_u(x'),e'_u,G'_u)$. It is a bijection on the tree structures and auxiliary counts and only permutes the leaf coordinates. Since $\dim\boldsymbol\mu(x')=\dim\boldsymbol\mu(x)+K^*$, the dimensions match and the Jacobian equals one.

\emph{Step 2: the proposal probabilities.} The birth chooses the birth direction with probability $\rho_b(M)$, proposes $\mathbf T^*$ from $q_T(\cdot\mid R,\tau_{M+1}^2,\sigma^2)$, proposes the leaves from their Gaussian conditional with density $\prod_{k=1}^{K^*}\phi(\mu^*_k;\hat\mu_k,V_k)$, inserts the tree into a uniformly chosen slot, and, after acceptance, draws $G^*\sim p_Z$. Since $G^*$ does not enter the acceptance decision, we may treat its draw as part of the proposal. The reverse death chooses the death direction with probability $\rho_d(M+1)$ and the slot $u$ with probability $1/(M+1)$, and proposes nothing else. Write $a_b$ and $a_d$ for the acceptance probabilities. Detailed balance for this pair requires
\begin{equation}\label{Eq::DBBirth}
\tilde\pi(x)\,\rho_b(M)\,\frac{1}{M+1}\,q_T(\mathbf T^*\mid R,\tau_{M+1}^2,\sigma^2)\prod_{k=1}^{K^*}\phi(\mu_k^*;\hat\mu_k,V_k)\,p_Z(G^*)\,a_b
=\tilde\pi(x')\,\rho_d(M+1)\,\frac{1}{M+1}\,a_d.
\end{equation}
Invalid proposals, $\mathbf T^*\notin\mathcal A_{\mathbf X}$, are rejected and create no transitions between distinct states, so we may assume $\mathbf T^*\in\mathcal A_{\mathbf X}$.

\emph{Step 3: the target ratio.} Let $g^*=g(\mathbf X;\mathbf T^*,\boldsymbol\mu^*)$. By \eqref{Eq::CollapsedTarget} and \eqref{Eq::ExtendedTarget},
\begin{align*}
\frac{\tilde\pi(x')}{\tilde\pi(x)}
&=\frac{\mathrm{BB}(M+1)}{\mathrm{BB}(M)}\,\Lambda_M(x)\,\pi_{\mathbf X}(\mathbf T^*)\,\varsigma(G^*)\prod_{k=1}^{K^*}\phi(\mu_k^*;0,\tau_{M+1}^2)\prod_{i=1}^n\frac{\phi(R_i-g_i^*;0,\sigma^2)}{\phi(R_i;0,\sigma^2)}\\
&\qquad\big\{\text{the leaves of the existing trees change prior variance from }\tau_M^2\text{ to }\tau_{M+1}^2\text{, giving }\Lambda_M(x)\big\}\\
&=\frac{\mathrm{BB}(M+1)}{\mathrm{BB}(M)}\,\Lambda_M(x)\,\pi^{\mathrm R}(\mathbf T^*)\,G^*p_Z(G^*)\,\Psi(\mathbf T^*;R,\tau_{M+1}^2,\sigma^2)\prod_{k=1}^{K^*}\phi(\mu_k^*;\hat\mu_k,V_k)\\
&\qquad\big\{\pi_{\mathbf X}(\mathbf T^*)\varsigma(G^*)=\pi^{\mathrm R}(\mathbf T^*)G^*p_Z(G^*)\text{, and }\eqref{Eq::ConjIdentity}\text{ with }v=R,\ \tau^2=\tau_{M+1}^2\big\}.
\end{align*}

\emph{Step 4: the acceptance probabilities.} Substituting Step 3 into \eqref{Eq::DBBirth} and cancelling the common factors $\tilde\pi(x)$, $1/(M+1)$, $p_Z(G^*)$, and the Gaussian leaf density, \eqref{Eq::DBBirth} becomes
\begin{align*}
\frac{a_b}{a_d}
&=\frac{\mathrm{BB}(M+1)}{\mathrm{BB}(M)}\cdot\frac{\rho_d(M+1)}{\rho_b(M)}\cdot\Lambda_M(x)\cdot\frac{\pi^{\mathrm R}(\mathbf T^*)\,\Psi(\mathbf T^*;R,\tau_{M+1}^2,\sigma^2)}{q_T(\mathbf T^*\mid R,\tau_{M+1}^2,\sigma^2)}\cdot G^*\\
&=r_M(x,\mathbf T^*)\,G^* \qquad\Big\{\text{by }\eqref{Eq::BDratio}\text{ and }\frac{\mathrm{BB}(M+1)}{\mathrm{BB}(M)}=\frac{(M_{\max}-M)(a_\theta+M)}{(M+1)(b_\theta+M_{\max}-M-1)}\Big\}.
\end{align*}
With $r=r_M(x,\mathbf T^*)>0$, the implemented probabilities are $a_b=\min\{1,r\}$ and $a_d=\min\{1,1/r\}/G^*$, and indeed
\[
\frac{a_b}{a_d}=\frac{\min\{1,r\}}{\min\{1,1/r\}}\,G^*=r\,G^*.
\]
Hence \eqref{Eq::DBBirth} holds. Both directions evaluate $q_T$ and the conjugate leaf proposal at the residual $R$ of the smaller state, and the reverse death evaluates $r_M$ at $\mathrm{del}_u(x')=x$. The dependence of the birth proposal on the current residual therefore does not affect the argument. Summing over the insertion and deletion slots establishes detailed balance for the full birth--death kernel.
\end{proof}


\subsection{Partner-collapsed birth--death moves}\label{Appendix::PartnerBD}

The birth--death kernel of Appendix~\ref{Appendix::BirthDeath} holds the leaves of the existing trees fixed, so it rarely adds or removes a redundant tree (Section~\ref{Sec::3.3}). Partner moves redraw the leaves of one existing tree together with the tree that is added or removed, and graft--ungraft moves also let the structure of that tree change.

\paragraph{Move probabilities and proposal.}
For $M\ge1$, a partner move is plain with probability $1-\omega_g$ and graft--ungraft with probability $\omega_g$. Within either type, we propose birth and death with probabilities $\rho_b^{\mathrm p}(M)=\rho_d^{\mathrm p}(M)=1/2$. Proposals outside $1\le M\le M_{\max}$ are null moves. For a plain birth, we draw the new tree from $q_p(\cdot\mid\mathbf{T}_m,R_m,\sigma^2)$, which must have positive mass wherever $\pi^{\mathrm R}$ has positive mass on $\mathcal{A}_{\mathbf X}$. Our default is $q_p(\mathbf{T}) = \omega_p\delta_{\mathrm{stump}}(\mathbf{T}) + (1-\omega_p)\pi^{\mathrm R}(\mathbf{T}), \quad \omega_p=\frac12$. We reject any proposed tree outside $\mathcal{A}_{\mathbf X}$. For non-stump trees,
\[
\frac{\pi^{\mathrm R}(\mathbf{T})\indic\{\mathbf{T}\in\mathcal{A}_{\mathbf X}\}}
     {q_p(\mathbf{T})}
=
\frac{\indic\{\mathbf{T}\in\mathcal{A}_{\mathbf X}\}}{1-\omega_p},
\]
while for the stump the ratio is $(1-\alpha)/\{\omega_p+(1-\omega_p)(1-\alpha)\}$ when $\mathcal V_0\ne\emptyset$, and one otherwise.

\paragraph{Plain partner birth.}
From $x=(M,\mathcal{E},\mathbf{G},\mu_0,\sigma^2)$ with $1\le M<M_{\max}$ and residual $R$:
\begin{enumerate}
\item[(P1)] Draw $m$ uniformly from $\{1,\dots,M\}$ and set $R_m=R+g(\mathbf X;\mathbf T_m,\boldsymbol\mu_m)$.

\item[(P2)] Draw $\mathbf T^*\sim q_p(\cdot\mid\mathbf T_m,R_m,\sigma^2)$.

\item[(P3)] Accept with probability $\min\{1,r_M^{\mathrm p}(x,m,\mathbf T^*)\}$, where
\begin{multline}\label{Eq::PartnerRatioApp}
r^{\mathrm p}_M(x,m,\mathbf{T}^*)=
\frac{(M_{\max}-M)(a_\theta+M)}
{(M+1)(b_\theta+M_{\max}-M-1)}
\Lambda_{M,-m}(x)\\
{}\times
\frac{\pi^{\mathrm R}(\mathbf{T}^*)\,\indic\{\mathbf{T}^*\in\mathcal{A}_{\mathbf{X}}\}}
{q_p(\mathbf{T}^*\mid\mathbf{T}_m,R_m,\sigma^2)}
\frac{\Psi_2(\mathbf{T}_m,\mathbf{T}^*;R_m,\tau^2_{M+1},\sigma^2)}
{\Psi(\mathbf{T}_m;R_m,\tau^2_M,\sigma^2)},
\end{multline}
with
\[
\Lambda_{M,-m}(x)
=
\prod_{m'\ne m}\prod_{k=1}^{K_{m'}}
\frac{\phi(\mu_{m'k};0,\tau^2_{M+1})}
     {\phi(\mu_{m'k};0,\tau^2_M)}
=
\Big(\frac{M+1}{M}\Big)^{(N_{\mathrm{leaf}}(x)-K_m)/2}
\exp\Big\{-\frac{S_\mu(x)-\|\boldsymbol{\mu}_m\|^2}{2\sigma_\mu^2}\Big\}.
\]
The direction probabilities are equal, and the type probabilities $\omega_g$ and $1-\omega_g$ are the same in both directions, so neither appears in \eqref{Eq::PartnerRatioApp}, \eqref{Eq::GURatio}, or \eqref{Eq::ScanStumpApp}. Here $\Lambda_{M,-m}=1$ when $M=1$.

\item[(P4)] If accepted, draw
$\boldsymbol{\beta}'=(\boldsymbol{\mu}'_m,\boldsymbol{\mu}^*)$
from \eqref{Eq::ConjIdentity2} with
$(\mathbf T_a,\mathbf T_b)=(\mathbf T_m,\mathbf T^*)$,
$v=R_m$, and $\tau^2=\tau^2_{M+1}$. Replace the partner leaves by $\boldsymbol{\mu}'_m$, draw $G^*=\textsc{GeomCount}$, and insert $(\mathbf T^*,\boldsymbol{\mu}^*,G^*)$ at a uniformly chosen position. The resulting residual is $R' = R_m-g(\mathbf X;\mathbf T_m,\boldsymbol{\mu}'_m) -g(\mathbf X;\mathbf T^*,\boldsymbol{\mu}^*)$.
\end{enumerate}

\paragraph{Plain partner death.}
From a state $x'$ with $M+1\ge2$ trees:
\begin{enumerate}
\item[(Q1)] Draw a tree $u$ uniformly for deletion and let $\tilde x=\mathrm{del}_u(x')$. Draw a partner $m$ uniformly among the $M$ remaining trees and set $R_m = R' +g(\mathbf X;\mathbf T'_u,\boldsymbol{\mu}'_u) +g(\mathbf X;\mathbf T_m,\boldsymbol{\mu}'_m)$.

\item[(Q2)] Accept with probability $\min\left\{1,\, 1/r_M^{\mathrm p}(\tilde x,m,\mathbf T'_u)\right\}/G'_u$, where \eqref{Eq::PartnerRatioApp} is evaluated using $R_m$ and $\Lambda_{M,-m}$ over the non-partner trees.

\item[(Q3)] If accepted, redraw $\boldsymbol{\mu}_m$ from its conjugate conditional at $\tau_M^2$ given $R_m$, and update the residual to $R=R_m-g(\mathbf X;\mathbf T_m,\boldsymbol{\mu}_m)$.
\end{enumerate}

\paragraph{Graft--ungraft steps.}
For a rule $(j,l)$, let $\mathcal L_{jl}(\mathbf T)$ denote the leaves of $\mathbf T$ divided by $(j,l)$, that is, the leaves $\eta$ with $\underline b_j(\eta)<l<\overline b_j(\eta)$, defined through the ranges and not through the data, and let $\mathcal S_{jl}(\mathbf T)$ denote the nodes with rule $(j,l)$ whose two children are leaves. Define $\mathrm{graft}_{jl}(\mathbf T)$ by splitting every leaf in $\mathcal L_{jl}(\mathbf T)$ using $(j,l)$, and $\mathrm{prune}_{\mathcal S}(\mathbf T)$ by collapsing the nodes in $\mathcal S$. The set of reversible ungraft rules is
\[
\mathcal{F}(\mathbf{T})
=
\big\{
(j,l):
\mathcal S_{jl}(\mathbf{T})\ne\emptyset,\ 
\mathcal L_{jl}\big(
\mathrm{prune}_{\mathcal S_{jl}(\mathbf{T})}(\mathbf{T})
\big)
=
\mathcal S_{jl}(\mathbf{T})
\big\}.
\]
Only nodes in $\mathcal S_{jl}(\mathbf T)$ are pruned, so internal occurrences of the same rule with non-leaf children remain unchanged. This definition makes the graft and ungraft proposals reversible and gives the correct $|\mathcal F(\mathbf T)|$ factor in \eqref{Eq::GURatio}. Finally, let $\mathbf T_{(j,l)}$ denote the single-split tree with rule $(j,l)$.

\begin{lemma}\label{Lem:Graft}
Fix a rule $(j,l)$. In (a), (c), and (d), $\mathbf T\in\mathcal A_{\mathbf X}$ with $\pi^{\mathrm R}(\mathbf T)>0$. In (b), $\mathbf T^-\in\mathcal A_{\mathbf X}$ with $\pi^{\mathrm R}(\mathbf T^-)>0$, and $\mathbf T=\mathrm{graft}_{jl}(\mathbf T^-)$ belongs to $\mathcal A_{\mathbf X}$ if and only if every leaf created by the graft contains at least $n_{\min}$ observations. Graft proposals that leave $\mathcal A_{\mathbf X}$ are rejected.
\begin{enumerate}
\item[(a)] If $(j,l)\in\mathcal{F}(\mathbf{T})$ and $\mathbf{T}^-= \mathrm{prune}_{\mathcal S_{jl}(\mathbf{T})}(\mathbf{T})$, then $\mathcal L_{jl}(\mathbf{T}^-)\ne\emptyset, \quad \mathcal S_{jl}(\mathbf{T}^-)=\emptyset, \quad \mathrm{graft}_{jl}(\mathbf{T}^-)=\mathbf{T}$.

\item[(b)] Conversely, if
$\mathcal L_{jl}(\mathbf{T}^-)\ne\emptyset$ and
$\mathcal S_{jl}(\mathbf{T}^-)=\emptyset$, then
$\mathbf{T}=\mathrm{graft}_{jl}(\mathbf{T}^-)$ satisfies
\[
\mathcal S_{jl}(\mathbf{T})
=
\mathcal L_{jl}(\mathbf{T}^-),
\qquad
(j,l)\in\mathcal{F}(\mathbf{T}),
\qquad
\mathrm{prune}_{\mathcal S_{jl}(\mathbf{T})}(\mathbf{T})
=
\mathbf{T}^-.
\]

\item[(c)] In either direction, every leaf of $\mathbf{T}$ lies entirely on one side of $(j,l)$. The leaf indicators of $\mathbf{T}^-$ and $\mathbf T_{(j,l)}$ are sums of leaf indicators of $\mathbf{T}$, and
\[
\frac{\pi^{\mathrm R}(\mathbf{T})}
     {\pi^{\mathrm R}(\mathbf{T}^-)}
=
\prod_{\eta\in\mathcal S_{jl}(\mathbf{T})}\gamma_\eta,
\]
where
\[
\gamma_\eta
=
\frac{
P_\eta(1-P_{\eta L})(1-P_{\eta R})
}{
(1-P_\eta)|\mathcal{V}(\eta)|\,|\mathcal{C}_j(\eta)|
}
\]
is the prior ratio $\pi^{\mathrm R}(\text{grown})/\pi^{\mathrm R}(\text{ungrown})$ for splitting $\eta$ by $(j,l)$, including the rule factor. Moreover, $\mathbf T^-\in\mathcal A_{\mathbf X}$ and $\pi^{\mathrm R}(\mathbf T^-)>0$, because each leaf of $\mathbf T^-$ is a union of leaves of $\mathbf T$ and every splitting probability is less than one.

\item[(d)] If $\mathbf{T}\in\mathcal{A}_{\mathbf X}$ contains an internal node whose rule is $(j,l)$, then $\pi^{\mathrm R}(\mathbf T_{(j,l)})>0 \quad\text{and}\quad \mathbf T_{(j,l)}\in\mathcal{A}_{\mathbf X}$.
\end{enumerate}
\end{lemma}

\begin{proof}
A split by $(j,l)$ makes $l$ an endpoint of the $j$th range of each child. Hence neither child, nor any of its descendants, is divided by $(j,l)$ or can use $(j,l)$ as a splitting rule.

For (a), let
$\mathcal{S}=\mathcal S_{jl}(\mathbf{T}),
\quad
\mathbf{T}^-=\mathrm{prune}_{\mathcal{S}}(\mathbf{T}).$
Since $(j,l)\in\mathcal{F}(\mathbf{T})$, by definition $\mathcal L_{jl}(\mathbf{T}^-) = \mathcal{S}\ne\emptyset$. It remains to show that $\mathbf{T}^-$ contains no node in
$\mathcal S_{jl}(\mathbf{T}^-)$. Suppose that an internal node $\eta$ of
$\mathbf{T}^-$ uses $(j,l)$. Then $\eta$ was already an internal
$(j,l)$-node of $\mathbf{T}$ and was not pruned. Pruning nodes in
$\mathcal{S}$ cannot alter a child subtree of $\eta$, because no
descendant of a $(j,l)$-node can itself use $(j,l)$. Thus $\eta$ has leaf
children in $\mathbf{T}^-$ only if it already had leaf children in
$\mathbf{T}$. In that case $\eta\in\mathcal{S}$ and would have been
pruned, a contradiction. Therefore
$\mathcal S_{jl}(\mathbf{T}^-)=\emptyset$. Grafting $(j,l)$ onto the
leaves $\mathcal L_{jl}(\mathbf{T}^-)=\mathcal{S}$ restores exactly the splits that were removed, so
$\mathrm{graft}_{jl}(\mathbf{T}^-)=\mathbf{T}$.

For (b), grafting splits every leaf in
$\mathcal L_{jl}(\mathbf{T}^-)$ by $(j,l)$, with two leaf children.
Thus all newly created internal nodes belong to
$\mathcal S_{jl}(\mathbf{T})$. No other node can belong to this set:
the remaining internal nodes are inherited from $\mathbf{T}^-$, and
$\mathcal S_{jl}(\mathbf{T}^-)=\emptyset$. Hence $\mathcal S_{jl}(\mathbf{T}) = \mathcal L_{jl}(\mathbf{T}^-)$. Pruning these nodes therefore recovers $\mathbf{T}^-$. It follows that
$\mathcal L_{jl}\!\left(
\mathrm{prune}_{\mathcal S_{jl}(\mathbf{T})}(\mathbf{T})
\right)
=
\mathcal S_{jl}(\mathbf{T})\ne\emptyset,$
so $(j,l)\in\mathcal{F}(\mathbf{T})$.

For (c), a leaf of $\mathbf{T}$ is either an unchanged leaf of
$\mathbf{T}^-$ that is not divided by $(j,l)$, or one of the two children
created by grafting $(j,l)$. In either case it lies entirely on one side
of $(j,l)$. It follows that each leaf of $\mathbf{T}^-$ is either a leaf of
$\mathbf{T}$ or the union of the two leaves created by grafting at that
node. Likewise, each of the two leaves of the single-split tree
$\mathbf T_{(j,l)}$ is the union of the leaves of $\mathbf{T}$ lying on
the corresponding side of $(j,l)$. Their indicator functions are
therefore sums of leaf indicators of $\mathbf{T}$.

For each $\eta\in\mathcal S_{jl}(\mathbf{T})$, grafting replaces its
terminal-node prior factor $1-P_\eta$ by $\frac{ P_\eta(1-P_{\eta L})(1-P_{\eta R}) }{ |\mathcal{V}(\eta)|\,|\mathcal{C}_j(\eta)| }$. The grafted nodes are distinct and all other factors in
\eqref{Eq::TreePriorR} are unchanged. Multiplying these ratios gives
$\frac{\pi^{\mathrm R}(\mathbf{T})}
     {\pi^{\mathrm R}(\mathbf{T}^-)}
=
\prod_{\eta\in\mathcal S_{jl}(\mathbf{T})}\gamma_\eta.$

For (d), suppose an internal node $\eta$ of $\mathbf{T}$ uses
$(j,l)$. Since $(j,l)$ is available at $\eta$, $\underline{b}_j(\eta)<l<\overline{b}_j(\eta)$. Node ranges can only shrink along a root-to-node path, so $(j,l)$ is also
available at the root. Hence $j\in\mathcal{V}(\mathrm{root}), \quad l\in\mathcal{C}_j(\mathrm{root})$, and therefore
\[
\pi^{\mathrm R}(\mathbf T_{(j,l)})
=
\frac{
P_{\mathrm{root}}(1-P_L)(1-P_R)
}{
|\mathcal{V}(\mathrm{root})|\,|\mathcal{C}_j(\mathrm{root})|
}
>0,
\]
since $P_{\mathrm{root}}=\alpha>0$ and all splitting probabilities are
strictly less than one.

Finally, because $\mathbf{T}\in\mathcal{A}_{\mathbf X}$, every terminal
leaf of $\mathbf{T}$ contains at least $n_{\min}$ observations. Each
child node of $\eta$ contains at least one such terminal leaf. The two
leaves of $\mathbf T_{(j,l)}$ contain, respectively, the observations in
the left and right child nodes of $\eta$, and possibly additional
observations. Each therefore contains at least $n_{\min}$ observations.
Thus $\mathbf T_{(j,l)}\in\mathcal{A}_{\mathbf X}$.
\end{proof}

\paragraph{Ungraft birth.}
From $x$ with $1\le M<M_{\max}$ and residual $R$:
\begin{enumerate}
\item[(U1)] Draw $m$ uniformly from $\{1,\dots,M\}$, set $\mathbf{T}=\mathbf{T}_m$ and $R_m=R+g(\mathbf{X};\mathbf{T}_m,\boldsymbol{\mu}_m)$. If $\mathcal{F}(\mathbf{T})=\emptyset$, make a null move. Otherwise draw $(j,l)$ uniformly from $\mathcal{F}(\mathbf{T})$ and set $\mathbf{T}^-=\mathrm{prune}_{\mathcal S_{jl}(\mathbf{T})}(\mathbf{T})$. By Lemma~\ref{Lem:Graft}(c) and (d), $\mathbf{T}^-$ and the extracted tree $\mathbf T_{(j,l)}$ are valid.

\item[(U2)] Accept with probability $\min\{1,r^{\mathrm G}_M(x,m,j,l)\}$, where
\begin{multline}\label{Eq::GURatio}
r^{\mathrm G}_M(x,m,j,l)=\frac{(M_{\max}-M)(a_\theta+M)}{(M+1)(b_\theta+M_{\max}-M-1)}
\cdot\Lambda_{M,-m}(x)
\cdot\frac{\pi^{\mathrm R}(\mathbf T_{(j,l)})}
{\prod_{\eta\in\mathcal S_{jl}(\mathbf{T}_m)}\gamma_\eta}
\cdot|\mathcal{F}(\mathbf{T}_m)|\\
\cdot\frac{\Psi_2(\mathbf{T}^-,\mathbf T_{(j,l)};R_m,\tau^2_{M+1},\sigma^2)}
{\Psi(\mathbf{T}_m;R_m,\tau^2_M,\sigma^2)},
\end{multline}
with $\Lambda_{M,-m}$ defined in \eqref{Eq::PartnerRatioApp} and $\gamma_\eta$ in Lemma~\ref{Lem:Graft}(c).

\item[(U3)] If accepted, draw $(\boldsymbol{\nu},\mathbf{a})$ from the conjugate distribution \eqref{Eq::ConjIdentity2} for $(\mathbf{T}^-,\mathbf T_{(j,l)})$, with $v=R_m$ and $\tau^2=\tau^2_{M+1}$. Draw $G^*=\textsc{GeomCount}$ and $u$ uniformly from $\{1,\dots,M+1\}$, and set $x'=\mathrm{ins}_u\big(x[e_m\leftarrow(\mathbf{T}^-,\boldsymbol{\nu})], (\mathbf T_{(j,l)},\mathbf{a},G^*)\big)$. The partner retains $G_m$.
\end{enumerate}

\paragraph{Graft death.}
From $x'$ with $M+1\ge2$ trees and residual $R'$:
\begin{enumerate}
\item[(W1)] Draw $u$ uniformly from $\{1,\dots,M+1\}$ and reject unless $\mathbf{T}'_u$ is single-split, with rule $(j,l)$. Set $\tilde x=\mathrm{del}_u(x')$, draw $m$ uniformly from $\{1,\dots,M\}$, and let $\mathbf{T}^-=\tilde{\mathbf{T}}_m$. Reject unless $\mathcal L_{jl}(\mathbf{T}^-)\neq\emptyset$ and $\mathcal S_{jl}(\mathbf{T}^-)=\emptyset$.

\item[(W2)] Set $\mathbf{T}=\mathrm{graft}_{jl}(\mathbf{T}^-)$ and $R_m=R'+g(\mathbf{X};\mathbf{T}'_u,\boldsymbol{\mu}'_u) +g(\mathbf{X};\mathbf{T}^-,\tilde{\boldsymbol{\mu}}_m)$. Reject if any new leaf contains fewer than $n_{\min}$ observations. Otherwise accept with probability $\min\{1,1/r^{\mathrm G}_M(x,m,j,l)\}/G'_u$, where $x$ is $\tilde x$ with partner structure $\mathbf{T}$.

\item[(W3)] If accepted, draw $\boldsymbol{\mu}_m$ from its conjugate conditional given $R_m$ and $\tau^2_M$, and set $x=\tilde x[e_m\leftarrow(\mathbf{T},\boldsymbol{\mu}_m)], \quad R=R_m-g(\mathbf{X};\mathbf{T},\boldsymbol{\mu}_m)$. \end{enumerate}

\emph{Computation.}
By Lemma~\ref{Lem:Graft}(c), \eqref{Eq::GURatio} depends only on leaf counts and residual sums. A plain partner move needs an $O(n)$ pass to form the leaf statistics and an $O((K_m+K^*)^3)$ conjugate update, and a graft--ungraft move needs an $O(n)$ pass and an $O((K_m+2)^3)$ update.

\begin{prop}\label{Prop:PartnerBD}
A partner step, plain or graft--ungraft, satisfies detailed balance with respect to the extended target \eqref{Eq::ExtendedTarget}.
\end{prop}

\begin{proof}

The move type, plain or graft--ungraft, and the direction, birth or death, are chosen with probabilities that do not depend on the state, and null moves are self-transitions. It therefore suffices to verify detailed balance for each birth and its reverse death. We do this first for the plain move and then for the graft--ungraft move.

\emph{Step 1: the plain partner move.} Let $x$ have $M$ trees, fix the partner $m$, and let $x'$ be obtained by steps (P1)--(P4) with insertion slot $u$. Write $\boldsymbol\mu_m$ for the partner leaves in $x$, $(\boldsymbol\mu'_m,\boldsymbol\mu^*)$ for the partner and new leaves in $x'$, and
\[
R_m=Y^c-\sum_{m'\ne m}g(\mathbf X;\mathbf T_{m'},\boldsymbol\mu_{m'})
\]
for the residual without the partner. The residual $R_m$ depends only on the non-partner trees, which the move does not change, so it is the same in both directions. The forward auxiliary variables are the new partner and born leaves $\mathbf u_{\mathrm f}=(\boldsymbol\mu'_m,\boldsymbol\mu^*)\in\mathbb R^{K_m+K^*}$, and the reverse auxiliary variables are the old partner leaves $\mathbf u_{\mathrm r}=\boldsymbol\mu_m\in\mathbb R^{K_m}$. The dimensions match, since $\dim\boldsymbol\mu(x)+K_m+K^*=\dim\boldsymbol\mu(x')+K_m$. For a fixed partner, slot, and born structure, the map $(x,\mathbf u_{\mathrm f})\mapsto(x',\mathbf u_{\mathrm r})$ only moves leaf coordinates between the state and the auxiliary variables, as in Step 1 of the proof of Proposition~\ref{Prop:BD}, so it is a bijection with unit Jacobian. The forward move proposes the structure with probability $q_p(\mathbf T^*\mid\mathbf T_m,R_m,\sigma^2)$ and the leaves $(\boldsymbol\mu'_m,\boldsymbol\mu^*)$ with the Gaussian density $\phi(\,\cdot\,;\hat{\boldsymbol\beta},\mathbf V)$ of \eqref{Eq::ConjIdentity2} at $\tau_{M+1}^2$. The reverse move, (Q1)--(Q3), proposes the partner leaves $\boldsymbol\mu_m$ with the Gaussian density $\prod_k\phi(\mu_{mk};\hat\mu_{mk},V_{mk})$ of \eqref{Eq::ConjIdentity} at $\tau_M^2$. The partner and slot choices have probability $M^{-1}(M+1)^{-1}$ in both directions, and the direction probabilities $\rho^{\mathrm p}_b(M)$ and $\rho^{\mathrm p}_d(M+1)$ are equal and cancel. By \eqref{Eq::CollapsedTarget}--\eqref{Eq::ExtendedTarget}, the two target densities are
\begin{align*}
\tilde\pi(x)&\propto\mathrm{BB}(M)\,C_{-m}(\tau_M^2)\,\pi_{\mathbf X}(\mathbf T_m)\varsigma(G_m)\,\Psi(\mathbf T_m;R_m,\tau_M^2,\sigma^2)\\
&\qquad\times\prod_i\phi(R_{m,i};0,\sigma^2)\prod_k\phi(\mu_{mk};\hat\mu_{mk},V_{mk})
\qquad\big\{\eqref{Eq::ConjIdentity}\text{ applied to the partner}\big\},\\
\tilde\pi(x')&\propto\mathrm{BB}(M+1)\,C_{-m}(\tau_{M+1}^2)\,\pi_{\mathbf X}(\mathbf T_m)\varsigma(G_m)\,\pi_{\mathbf X}(\mathbf T^*)\varsigma(G^*)\,\Psi_2(\mathbf T_m,\mathbf T^*;R_m,\tau_{M+1}^2,\sigma^2)\\
&\qquad\times\prod_i\phi(R_{m,i};0,\sigma^2)\,\phi\big((\boldsymbol\mu'_m,\boldsymbol\mu^*);\hat{\boldsymbol\beta},\mathbf V\big)
\qquad\big\{\eqref{Eq::ConjIdentity2}\text{ applied to the partner and the new tree}\big\},
\end{align*}
where $C_{-m}(\tau^2)=\prod_{m'\ne m}\pi_{\mathbf X}(\mathbf T_{m'})\varsigma(G_{m'})\prod_k\phi(\mu_{m'k};0,\tau^2)$ collects the factors of the non-partner trees, with their leaves at variance $\tau^2$, so that $C_{-m}(\tau_{M+1}^2)/C_{-m}(\tau_M^2)=\Lambda_{M,-m}(x)$. Taking the ratio of reverse to forward probability flows, the two Gaussian proposal densities cancel against the corresponding factors of the targets, and $\pi_{\mathbf X}(\mathbf T^*)\varsigma(G^*)=\pi^{\mathrm R}(\mathbf T^*)G^*p_Z(G^*)$ removes $Z_{\mathbf X}$. We obtain
\begin{align*}
\frac{\tilde\pi(x')\,\prod_k\phi(\mu_{mk};\hat\mu_{mk},V_{mk})}{\tilde\pi(x)\,q_p(\mathbf T^*\mid\mathbf T_m,R_m,\sigma^2)\,\phi\big((\boldsymbol\mu'_m,\boldsymbol\mu^*);\hat{\boldsymbol\beta},\mathbf V\big)\,p_Z(G^*)}
&=r^{\mathrm p}_M(x,m,\mathbf T^*)\,G^* \qquad\big\{\text{by }\eqref{Eq::PartnerRatioApp}\big\}.
\end{align*}
The ratio $r^{\mathrm p}_M$ does not depend on the partner leaves, so it takes the same value at $x$ and at the reduced state $\tilde x$ of the reverse death. The acceptance probabilities $\min\{1,r^{\mathrm p}_M\}$ and $\min\{1,1/r^{\mathrm p}_M\}/G^*$ have ratio $r^{\mathrm p}_M\,G^*$, so the plain partner birth and death satisfy detailed balance.

\emph{Step 2: the graft--ungraft move.} By Lemma~\ref{Lem:Graft}(a)--(b), the map $(\mathbf T_m,(j,l))\mapsto(\mathbf T^-,\mathbf T_{(j,l)})$, with $(j,l)\in\mathcal F(\mathbf T_m)$, is a bijection between valid ungraft births and valid graft deaths, with inverse $\mathbf T_m=\mathrm{graft}_{jl}(\mathbf T^-)$. By Lemma~\ref{Lem:Graft}(c)--(d), both $\mathbf T^-$ and $\mathbf T_{(j,l)}$ lie in $\mathcal A_{\mathbf X}$. The forward auxiliary variables are the leaves $(\boldsymbol\nu,\mathbf a)$ of $(\mathbf T^-,\mathbf T_{(j,l)})$ and the reverse auxiliary variables are the leaves of $\mathbf T_m$, so the leaf transformation again only moves coordinates and has unit Jacobian, and both directions use the same residual $R_m$. The forward choice has probability $M^{-1}|\mathcal F(\mathbf T_m)|^{-1}(M+1)^{-1}$, and the reverse choice of the dying tree and the partner has probability $(M+1)^{-1}M^{-1}$. Their ratio is $|\mathcal F(\mathbf T_m)|$. By Lemma~\ref{Lem:Graft}(c),
\[
\frac{\pi^{\mathrm R}(\mathbf T^-)\,\pi^{\mathrm R}(\mathbf T_{(j,l)})}{\pi^{\mathrm R}(\mathbf T_m)}=\frac{\pi^{\mathrm R}(\mathbf T_{(j,l)})}{\prod_{\eta\in\mathcal S_{jl}(\mathbf T_m)}\gamma_\eta}.
\]
Repeating the calculation of Step 1 with $(\mathbf T_m,\mathbf T^*)$ replaced by $(\mathbf T^-,\mathbf T_{(j,l)})$ in the birth state and $\mathbf T_m$ in the death state, the Gaussian densities cancel as before and the ratio of probability flows equals $r^{\mathrm G}_M(x,m,j,l)\,G^*$, with $r^{\mathrm G}_M$ in \eqref{Eq::GURatio}. The acceptance probabilities $\min\{1,r^{\mathrm G}_M\}$ and $\min\{1,1/r^{\mathrm G}_M\}/G^*$ therefore satisfy detailed balance with respect to \eqref{Eq::ExtendedTarget}.

\end{proof}

\subsection{In-scan partner-stump moves}\label{Appendix::ScanStump}

The in-scan kernel is a special case of the partner move in Appendix~\ref{Appendix::PartnerBD}, in which the proposed tree is a stump $\mathbf T_\circ$ and the partner is the tree just updated by backfitting. Since the stump's design column $\mathbf 1_n$ lies in the column space of every tree's leaf-indicator matrix, the move requires only the leaf summaries computed during backfitting. Moreover, its acceptance ratio contains no power of $n$ when $n_k\tau^2\gg\sigma^2$ (Lemma~\ref{Lem:PsiStump}).

Fix a scan position $m\in\{1,\ldots,M_{\max}\}$ and suppose the current state contains $M'$ trees. We propose a stump birth or death with equal probability. Let $\pi_\circ=\pi^{\mathrm R}(\mathbf T_\circ)$ denote the prior probability of a stump, which equals $1-\alpha$ if $\mathcal V_0\ne\emptyset$ and one otherwise.

\paragraph{Birth.}
If $m>M'$ or $M'=M_{\max}$, the proposal is a null move. Otherwise, set $M=M'$ and $R_m=R+g(\mathbf X;\mathbf T_m,\boldsymbol\mu_m)$. We accept the birth with probability $\min\{1,r_M^{\mathrm S}(x,m)\}$, where
\begin{equation}\label{Eq::ScanStumpApp}
r_M^{\mathrm S}(x,m)
=
\frac{(M_{\max}-M)(a_\theta+M)}
     {(M+1)(b_\theta+M_{\max}-M-1)}
\Lambda_{M,-m}(x)\pi_\circ
\frac{
\Psi_2(\mathbf{T}_m,\mathbf{T}_\circ;
R_m,\tau_{M+1}^2,\sigma^2)}
{
\Psi(\mathbf{T}_m;R_m,\tau_M^2,\sigma^2)
}.
\end{equation}
Here $\Lambda_{M,-m}$ is defined in \eqref{Eq::PartnerRatioApp}, with $\Lambda_{1,-m}=1$. Upon acceptance, we jointly draw the leaf parameters of $\mathbf T_m$ and the stump from their Gaussian conditional distribution with prior variance $\tau_{M+1}^2$, generate $G^*=\textsc{GeomCount}$, and insert the stump into a uniformly selected slot among $\{1,\ldots,M+1\}$.

\paragraph{Death.}
If $m\ge M'$, the proposal is a null move. Otherwise, set $M=M'-1$ and select a slot $u$ uniformly from $\{1,\ldots,M+1\}$. Reject the proposal unless the selected tree is a stump. Let $\tilde x=\mathrm{del}_u(x')$ denote the reduced state and take the tree in slot $m$ of $\tilde x$ as the partner. Writing $\mu_\circ'$ for the leaf parameter of the selected stump, the partial residual is
$R_m=R'+\mu_\circ'\mathbf 1_n+g(\mathbf X;\mathbf T_m,\boldsymbol\mu'_m)$.
We accept the death with probability $\min\{1,1/r_M^{\mathrm S}(\tilde x,m)\}/G'_u$, where $G'_u$ is the auxiliary count of the selected stump. Upon acceptance, we redraw the partner's leaf parameters from their conjugate conditional distribution with prior variance $\tau_M^2$ and update the residual.

By Lemma~\ref{Lem:PsiStump}, the joint Bayes factor and conditional draws require $O(K_m)$ operations given the partner's leaf summaries. These summaries are available from backfitting except when a death proposal removes the partner itself, in which case an additional $O(n)$ pass is required. When partner moves are enabled, we apply $K_m^{\mathrm S}$ a total of $H_S$ times immediately after the backfitting update of slot $m$ in each iteration.

\begin{lemma}\label{Lem:PsiStump}
Let $\mathbf{T}$ have leaves $k=1,\dots,K$, with counts $n_k\ge1$ and residual sums $s_k=s_k(v)$. For $\tau^2,\sigma^2>0$, define $V_k=\left(\frac{n_k}{\sigma^2}+\frac{1}{\tau^2}\right)^{-1}, \quad \hat\mu_k=\frac{V_ks_k}{\sigma^2}$, and $W=\sum_{k=1}^K\frac{\sigma^2}{\sigma^2+n_k\tau^2}\in(0,K), \quad g_\circ=\frac{1}{\tau^2(K+1-W)}$. Then
\begin{equation}\label{Eq::PsiStump}
\log\Psi_2(\mathbf{T},\mathbf{T}_\circ;v,\tau^2,\sigma^2)
=
\sum_{k=1}^K\log\Psi(n_k,s_k;\tau^2,\sigma^2)
-\frac12\log(K+1-W)
+\frac{g_\circ}{2}
\left(\sum_{k=1}^K\hat\mu_k\right)^2.
\end{equation}
Moreover, a draw from the joint conditional
$N(\hat{\boldsymbol{\beta}},\mathbf{V})$ of
$\boldsymbol{\beta}=(\boldsymbol{\mu},\mu_\circ)$ in
\eqref{Eq::ConjIdentity2} can be obtained in $O(K)$ time. Draw
$z_0,z_1,\dots,z_K,z_{K+1}\overset{\mathrm{iid}}{\sim}N(0,1)$ and set $\vartheta_k = \hat\mu_k + g_\circ V_k\sum_{j=1}^K\hat\mu_j + V_k^{1/2}z_k + g_\circ^{1/2}V_kz_0$, followed by $\mu_\circ=\frac{1}{K+1}\sum_{k=1}^K\vartheta_k +\frac{\tau}{\sqrt{K+1}}z_{K+1}, \quad \mu_k=\vartheta_k-\mu_\circ$.
\end{lemma}

\begin{proof}
Because the leaves of $\mathbf{T}$ partition the observations, $\mathbf{1}_n=\boldsymbol\Phi_{\mathbf{T}}\mathbf{1}_K$. Writing $\boldsymbol{\vartheta} = \boldsymbol{\mu}+\mu_\circ\mathbf{1}_K$, the fitted value of the tree--stump pair is therefore
$\boldsymbol\Phi_{\mathbf{T}}\boldsymbol{\vartheta}$. Since
$\boldsymbol{\mu}\sim N(\mathbf{0},\tau^2\mathbf{I}_K)$ and
$\mu_\circ\sim N(0,\tau^2)$ independently,
$\boldsymbol{\vartheta}
\sim
N(\mathbf{0},\boldsymbol{\Sigma}),
\quad
\boldsymbol{\Sigma}
=
\tau^2(\mathbf{I}_K+\mathbf{1}\mathbf{1}^\top).$
Thus, by the representation of $\Psi_2$ as a ratio of Gaussian densities given after \eqref{Eq::ConjIdentity2},
$\Psi_2$ is the Gaussian marginal-likelihood ratio
\[
\frac{
\phi_n\!\left(
v;\mathbf{0},
\sigma^2\mathbf{I}
+\boldsymbol\Phi_{\mathbf{T}}
\boldsymbol{\Sigma}
\boldsymbol\Phi_{\mathbf{T}}^\top
\right)}
{\phi_n(v;\mathbf{0},\sigma^2\mathbf{I})}.
\]

Let
$\mathbf{D}
=
\boldsymbol\Phi_{\mathbf{T}}^\top\boldsymbol\Phi_{\mathbf{T}}
=
\operatorname{diag}(n_1,\dots,n_K),
\quad
\mathbf{s}
=
\boldsymbol\Phi_{\mathbf{T}}^\top v,$
and $\mathbf{P} = \boldsymbol{\Sigma}^{-1}+\frac{\mathbf{D}}{\sigma^2}$. The matrix determinant lemma and the Woodbury identity give
\[
\log\Psi_2
=
-\frac12
\log\left|
\mathbf{I}
+\frac{\boldsymbol{\Sigma}\mathbf{D}}{\sigma^2}
\right|
+
\frac{1}{2\sigma^4}
\mathbf{s}^\top\mathbf{P}^{-1}\mathbf{s}.
\]

Since
$\boldsymbol{\Sigma}^{-1}
=
\frac{1}{\tau^2}
\left(
\mathbf{I}
-\frac{\mathbf{1}\mathbf{1}^\top}{K+1}
\right),$
we may write
$\mathbf{P}
=
\mathbf{V}^{-1}
-\frac{\mathbf{1}\mathbf{1}^\top}{\tau^2(K+1)},
\quad
\mathbf{V}=\operatorname{diag}(V_1,\dots,V_K).$
Because $\frac{V_k}{\tau^2} = \frac{\sigma^2}{\sigma^2+n_k\tau^2}$, we have $\mathbf{1}^\top\mathbf{V}\mathbf{1}/\{\tau^2(K+1)\} = \frac{W}{K+1}$. Therefore,
\[
\begin{aligned}
\left|
\mathbf{I}
+\frac{\boldsymbol{\Sigma}\mathbf{D}}{\sigma^2}
\right|
&=
|\boldsymbol{\Sigma}|\,|\mathbf{P}|=
\tau^{2K}(K+1)
|\mathbf{V}^{-1}|
\left(1-\frac{W}{K+1}\right)=
(K+1-W)
\prod_{k=1}^K
\left(1+\frac{n_k\tau^2}{\sigma^2}\right).
\end{aligned}
\]
Also, the Sherman--Morrison formula yields $\mathbf{P}^{-1} = \mathbf{V} + g_\circ \mathbf{V}\mathbf{1}\mathbf{1}^\top\mathbf{V}$, because $\frac{1}{\tau^2(K+1)\{1-W/(K+1)\}} = \frac{1}{\tau^2(K+1-W)} = g_\circ$. Hence
\[
\frac{1}{\sigma^4}
\mathbf{s}^\top\mathbf{P}^{-1}\mathbf{s}
=
\sum_{k=1}^K\frac{V_ks_k^2}{\sigma^4}
+
g_\circ
\left(\sum_{k=1}^K\hat\mu_k\right)^2.
\]
Combining this with
$-\frac12\log\left(1+\frac{n_k\tau^2}{\sigma^2}\right)
+
\frac{V_ks_k^2}{2\sigma^4}
=
\log\Psi(n_k,s_k;\tau^2,\sigma^2)$
gives \eqref{Eq::PsiStump}.

It remains to verify the conditional draw. The likelihood depends on
$(\boldsymbol{\mu},\mu_\circ)$ only through
$\boldsymbol{\vartheta}=\boldsymbol{\mu}+\mu_\circ\mathbf{1}$, and the
transformation
$(\boldsymbol{\mu},\mu_\circ)\mapsto(\boldsymbol{\vartheta},\mu_\circ)$ has unit
Jacobian. Therefore
$\boldsymbol{\vartheta}\mid v
\sim
N\left(
\frac{\mathbf{P}^{-1}\mathbf{s}}{\sigma^2},
\mathbf{P}^{-1}
\right).$
Using the expression for $\mathbf{P}^{-1}$, we get
$\frac{\mathbf{P}^{-1}\mathbf{s}}{\sigma^2}
=
\hat{\boldsymbol{\mu}}
+
g_\circ\mathbf{V}\mathbf{1}
\sum_{j=1}^K\hat\mu_j.$
Moreover, $\mathbf{V}^{1/2}\mathbf{z} + g_\circ^{1/2}\mathbf{V}\mathbf{1}z_0$ has covariance $\mathbf{V} + g_\circ \mathbf{V}\mathbf{1}\mathbf{1}^\top\mathbf{V} = \mathbf{P}^{-1}$, which gives the stated draw of $\boldsymbol{\vartheta}$.

Finally, under the prior, we have
$\mu_\circ\mid\boldsymbol{\vartheta}
\sim
N\left(
\frac{\sum_{k=1}^K\vartheta_k}{K+1},
\frac{\tau^2}{K+1}
\right).$
The likelihood contains no additional dependence on $\mu_\circ$ given
$\boldsymbol{\vartheta}$, so this is also
$\mu_\circ\mid\boldsymbol{\vartheta},v$. Drawing $\mu_\circ$ accordingly and setting
$\boldsymbol{\mu}=\boldsymbol{\vartheta}-\mu_\circ\mathbf{1}$ gives the required
joint conditional draw. All required sums and draws are computed in
$O(K)$ time.
\end{proof}

\begin{prop}\label{Prop:ScanStump}
For every $m\in\{1,\dots,M_{\max}\}$, the kernel
$K^{\mathrm S}_m$ satisfies detailed balance with respect to the
extended target \eqref{Eq::ExtendedTarget}.
\end{prop}

\begin{proof}

We verify that each nontrivial stump birth and its reverse death satisfy detailed balance, in three steps.

\emph{Step 1: the pairs of moves.} Null moves are self-transitions. A nontrivial birth from a state with $M$ trees is possible exactly when $m\le M<M_{\max}$, and the corresponding death from a state with $M+1$ trees is possible exactly when $m\le M$. For each such $M$, stump births from $M$-tree states and stump deaths from $(M+1)$-tree states are mutually reverse moves, each proposed with probability $1/2$.

\emph{Step 2: the bijection and the partner.} Fix an insertion slot $u\in\{1,\dots,M+1\}$. As in the proof of Proposition~\ref{Prop:PartnerBD}, the insertion map and its deletion inverse are bijections with unit Jacobian, now with the partner fixed at slot $m$ and the born structure fixed at the stump $\mathbf T_\circ$. After deleting slot $u$ from the enlarged state, the partner is again the tree in slot $m$ of the reduced state, including when $u=m$. The same partner is therefore used in both directions. If the tree in slot $u$ of the enlarged state is not a stump, the state cannot be reached by a stump birth and the reverse death is rejected. Otherwise the born structure is proposed with probability one, so its tree-prior contribution to the ratio is $\pi^{\mathrm R}(\mathbf T_\circ)\indic\{\mathbf T_\circ\in\mathcal A_{\mathbf X}\}=\pi_\circ$. The slot probabilities $1/(M+1)$ and the direction probabilities $1/2$ are the same in both directions and cancel.

\emph{Step 3: the ratio.} Let $x$ be the $M$-tree state before the birth and $x'$ the $(M+1)$-tree state after it. The residual $R_m=R+g(\mathbf X;\mathbf T_m,\boldsymbol\mu_m)$ depends only on the $M-1$ non-partner trees, so it is common to the two directions. Applying \eqref{Eq::ConjIdentity2} to the joint redraw of the partner and stump, \eqref{Eq::ConjIdentity} to the partner alone, and accounting for the change in prior variance of the non-partner leaves exactly as in Step 1 of the proof of Proposition~\ref{Prop:PartnerBD}, the ratio of probability flows is
\[
\frac{\mathrm{BB}(M+1)}{\mathrm{BB}(M)}\,\Lambda_{M,-m}(x)\,\pi_\circ\,\frac{\Psi_2(\mathbf T_m,\mathbf T_\circ;R_m,\tau^2_{M+1},\sigma^2)}{\Psi(\mathbf T_m;R_m,\tau^2_M,\sigma^2)}\,G^*
=r^{\mathrm S}_M(x,m)\,G^* \qquad\big\{\text{by }\eqref{Eq::ScanStumpApp}\big\}.
\]
The ratio $r^{\mathrm S}_M$ depends on the partner structure, on $R_m$, and on the non-partner leaves, but not on the partner leaves, so $r^{\mathrm S}_M(\tilde x,m)=r^{\mathrm S}_M(x,m)$ for the reduced state $\tilde x$ of the reverse death. The acceptance probabilities $\min\{1,r^{\mathrm S}_M\}$ and $\min\{1,1/r^{\mathrm S}_M\}/G^*$ have ratio $r^{\mathrm S}_M\,G^*$. Hence $K^{\mathrm S}_m$ satisfies detailed balance with respect to \eqref{Eq::ExtendedTarget}.
\end{proof}

\subsection{Fixed-size conditional fitting}\label{Appendix::C::FixedSize}

For the matched comparison, we condition \eqref{Eq::CollapsedTarget} on $M_{\mathrm{eff}}=k$ and set $\tau^2=\sigma_\mu^2/k$ for $k\ge1$, where $\sigma_\mu^2=c\,\sigma_{\mu,0}^2$ as in Section~\ref{Sec::32}. We initialize the ensemble with $k$ stumps and retain all updates of the default sampler except those that change the number of trees. For $k=0$, only $\sigma^2$ and $\mu_0$ are updated. Conditional on $k$, the Beta--Binomial factor is constant, and the auxiliary counts, which are independently distributed according to $\varsigma$, can be integrated out.

The irreducibility argument in Proposition~\ref{Prop:iteration} relies on reaching the empty ensemble and hence does not apply to the fixed-size sampler. However, a finite sequence of prune moves, each accepted with positive probability, reduces every tree to a stump. Successive grow moves can then construct any tree in $\mathcal A_{\mathbf X}$, as described in Appendix~\ref{Appendix::TreeUpdate}. Since the conditional densities of the leaf parameters, $\mu_0$, and $\sigma^2$ are positive on their respective supports, the chain is irreducible on the slice $\{M_{\mathrm{eff}}=k\}$.

\subsection{Updates of \texorpdfstring{$\sigma^2$}{sigma2}, \texorpdfstring{$\mu_0$}{mu0}, and \texorpdfstring{$\theta$}{theta}}\label{Appendix::C::Sigma}

Under the prior $\sigma^{-2}\sim\mathrm{Gamma}(\nu/2,\nu\lambda/2)$, the full conditional of $\sigma^{-2}$ in \eqref{Eq::ExtendedTarget} is $\mathrm{Gamma}((\nu+n)/2,(\nu\lambda+\|R\|^2)/2)$. Let $R_0=R+\mu_0\mathbf 1_n$ denote the partial residual excluding the intercept. From \eqref{Eq::CollapsedTarget}, the full conditional of $\mu_0$ is
\begin{equation}\label{Eq::Mu0Gibbs}
\mu_0\mid\text{rest}\ \sim\ N\Big(V_0\,\frac{\mathbf 1_n^\top R_0}{\sigma^2},\,V_0\Big),\qquad V_0=\Big(\frac{n}{\sigma^2}+\frac{1}{\sigma_{\mathrm{int}}^2}\Big)^{-1}.
\end{equation}
The data provide more information about the combined level of the intercept and the ensemble than about the intercept alone, which can lead to slow mixing when the intercept and leaf parameters are updated separately. To improve mixing, we follow the intercept update with one level-shift move for each tree. For tree $m$, this move replaces $(\mu_0,\boldsymbol\mu_m)$ with $(\mu_0+d,\boldsymbol\mu_m-d\mathbf 1_{K_m})$, leaving $f$, $R$, and the likelihood unchanged. We draw the shift $d$ from
\begin{equation}\label{Eq::LevelShift}
d\ \sim\ N\Big(V_d\Big\{\frac{\mathbf 1^\top\boldsymbol\mu_m}{\tau_M^2}-\frac{\mu_0}{\sigma_{\mathrm{int}}^2}\Big\},\,V_d\Big),\qquad V_d=\Big(\frac{K_m}{\tau_M^2}+\frac{1}{\sigma_{\mathrm{int}}^2}\Big)^{-1}.
\end{equation}
Each level-shift move requires $O(K_m)$ operations without revisiting the observations.

\begin{lemma}\label{Lem:LevelShift}
The intercept update \eqref{Eq::Mu0Gibbs} and each level shift \eqref{Eq::LevelShift} leave \eqref{Eq::ExtendedTarget} invariant.
\end{lemma}

\begin{proof}
The intercept update is a Gibbs draw from the Gaussian full conditional of $\mu_0$. For the level shift of tree $m$, consider the reparameterization $\boldsymbol\vartheta=\boldsymbol\mu_m+\mu_0\mathbf 1_{K_m}$. The transformation $(\mu_0,\boldsymbol\mu_m)\mapsto(\mu_0,\boldsymbol\vartheta)$ is linear and triangular with unit Jacobian. Since $\boldsymbol\Phi_{\mathbf T_m}\mathbf 1_{K_m}=\mathbf 1_n$, the contribution of the intercept and tree $m$ to the fitted values is $\boldsymbol\Phi_{\mathbf T_m}\boldsymbol\vartheta$. Thus, the likelihood depends on $(\mu_0,\boldsymbol\mu_m)$ only through $\boldsymbol\vartheta$. The level shift replaces $\mu_0$ with $\mu_0+d$ while holding $\boldsymbol\vartheta$ fixed. In the new parameterization, the conditional density of the updated intercept is
\begin{align*}
\tilde\pi(\mu_0+d\mid\boldsymbol\vartheta,\text{rest})
&\propto\phi(\mu_0+d;0,\sigma_{\mathrm{int}}^2)\prod_{k=1}^{K_m}\phi(\vartheta_k-\mu_0-d;0,\tau_M^2) \qquad\big\{\text{the likelihood depends on }\boldsymbol\vartheta\text{ only}\big\}\\
&=\phi(\mu_0+d;0,\sigma_{\mathrm{int}}^2)\prod_{k=1}^{K_m}\phi(\mu_{mk}-d;0,\tau_M^2) \qquad\big\{\vartheta_k-\mu_0=\mu_{mk}\big\}\\
&\propto\exp\Big\{-\frac{d^2}{2V_d}+d\Big(\frac{\mathbf 1^\top\boldsymbol\mu_m}{\tau_M^2}-\frac{\mu_0}{\sigma_{\mathrm{int}}^2}\Big)\Big\} \qquad\big\{\text{completing the square in }d\big\},
\end{align*}
which is the density of \eqref{Eq::LevelShift}. The level shift is therefore a Gibbs update in the new parameterization and preserves the joint distribution. Since invariance is unaffected by the change of coordinates, the level shift leaves \eqref{Eq::ExtendedTarget} invariant. The update leaves $M$, the tree structures, and $\mathbf G$ unchanged.
\end{proof}

We integrate out the inclusion probability $\theta$ during sampling and recover its joint posterior by drawing $\theta^{(q)}\sim\mathrm{Beta}\big(a_\theta+M^{(q)},b_\theta+M_{\max}-M^{(q)}\big)$ at each retained iteration $q$ (Proposition~\ref{Prop:Collapsed}). If labeled inclusion indicators are required, we sample the active labels uniformly from the $M^{(q)}$-subsets of $\{1,\dots,M_{\max}\}$. Although the sampler inserts new trees at uniformly chosen positions rather than ordering them by label, the symmetry of \eqref{Eq::CollapsedTarget} ensures that both lists yield the same distribution for any permutation-invariant function. The auxiliary counts are sampled at birth and remain unchanged thereafter.

\subsection{Validity of the complete iteration}\label{Appendix::C::Validity}

\begin{prop}\label{Prop:iteration}
For $m=1,\dots,M_{\max}$, let $K^{\mathrm T}_m$ be the update of
the structure steps of Lemma~\ref{Lem:TreeKernel}, followed by the internal cut-point redraws of Lemma~\ref{Lem:InternalRedraw} and the leaf draw, applied to the tree in slot $m$ when
$m\le M$, and the identity otherwise. Let $K^{\mathrm S}_m$ be the
in-scan kernel of Appendix~\ref{Appendix::ScanStump}, and define $P_1=\prod_{m=1}^{M_{\max}}K^{\mathrm T}_m, \quad P^{\mathrm S}_1 = \prod_{m=1}^{M_{\max}} K^{\mathrm T}_m(K^{\mathrm S}_m)^{H_S}$, with the products taken in increasing order of $m$. Let $P_2$ denote
one birth--death step, $P_4$ one partner step, plain or graft--ungraft,
and $P_3$ the $\sigma^2$ Gibbs update followed by the intercept update \eqref{Eq::Mu0Gibbs} and one level shift \eqref{Eq::LevelShift} for each tree.
Then the iteration of Algorithm~\ref{Alg::SizeBART_MCMC}, $P = (1-\varepsilon_p) P^{\mathrm S}_1P_2^HP_4^{H_p}P_3 + \varepsilon_p P_1P_2^HP_3$, leaves the extended target $\tilde\pi$ of
\eqref{Eq::ExtendedTarget} invariant.

If $\omega\in(0,1]$, $H\ge1$, $H_S,H_p\ge0$, $\omega_g\in[0,1]$, and $\varepsilon_p\in(0,1]$, then the chain is $\tilde\pi$-irreducible, and from every initial state in the state space the ergodic averages of every $\tilde\pi$-integrable function converge almost surely to their expectations under $\tilde\pi$. Consequently, for functions of $(M,\mathcal{E},\mu_0,\sigma^2)$, including $f(\mathbf{x})$, $M_{\mathrm{eff}}$, and, when $\nu+n>2$, $\sigma^2$, the limits equal the posterior expectations under \eqref{Eq::CollapsedTarget}.
\end{prop}

\begin{proof}

Write $\pi=\tilde\pi$, and let $\pi(\cdot\mid M)$ denote its conditional distribution given $M$. We prove the proposition in five steps: we identify the implemented scan with the displayed products, establish invariance, exhibit a proposal that is rejected with positive probability, establish $\pi$-irreducibility, and deduce the convergence of ergodic averages from every initial state.

\emph{Step 1: the scan.} The scan over the trees in step (i) of Algorithm~\ref{Alg::SizeBART_MCMC} stops when its index first exceeds the current $M$. At such an index, $K^{\mathrm T}_m$ is the identity, and so is $K^{\mathrm S}_m$, because a stump birth requires $m\le M$ and a stump death requires $m<M$. Neither kernel can then change $M$, so all later factors are also identities. The loop therefore implements exactly $P_1$ or $P^{\mathrm S}_1$, even though earlier in-scan moves may change $M$ and reorder the slots. Here the kernels are indexed by slot, and the loop index is not adjusted after an insertion or deletion. The tree visited next is always the one now in slot $m+1$. Since $\mathrm{ins}_u$ moves the tree previously in slot $u$ to the last slot, and $\mathrm{del}_u$ moves the tree in the last slot into slot $u$ (proof of Proposition~\ref{Prop:BD}), a iteration may visit some trees twice and others not at all. This does not affect the argument, which concerns the product of the slot-indexed kernels.

\emph{Step 2: invariance.} The kernel $K^{\mathrm T}_m$, which includes the structure steps, the internal cut-point redraws, and the leaf draw, preserves $M$. On each slice $\{M=M'\}$ with $M'\ge m$, Lemmas~\ref{Lem:TreeKernel} and~\ref{Lem:InternalRedraw} show that it preserves $\pi(\cdot\mid M=M')$, and for $M'<m$ it is the identity. A kernel that preserves $M$ and is invariant on every slice is $\pi$-invariant, so $K^{\mathrm T}_m$ is $\pi$-invariant. It does not change $\mathbf G$, which under $\pi$ is independent of $(\mathcal E,\sigma^2)$ given $M$. By Propositions~\ref{Prop:ScanStump}, \ref{Prop:BD}, and~\ref{Prop:PartnerBD}, the kernels $K^{\mathrm S}_m$, $P_2$, and $P_4$ are $\pi$-reversible, hence $\pi$-invariant, and $P_3$ is a composition of a Gibbs update and of the updates of Lemma~\ref{Lem:LevelShift}, each of which is $\pi$-invariant. Each composition in $P$ is therefore $\pi$-invariant, and so is their mixture, because $\varepsilon_p$ does not depend on the state.

\emph{Step 3: a rejection gadget at the empty ensemble.} The irreducibility argument must control the parity of the count, because $P_1$ does not change $M$ and each of the $H$ birth--death proposals changes $M$ by one unless it is rejected. We therefore first exhibit a proposal that is rejected with positive probability. Consider the birth of the stump $\mathbf T_\circ$ from the empty ensemble. Since $q_S$ is supported on single-split trees, $q_T(\mathbf T_\circ\mid\cdot)=\omega\,\pi^{\mathrm R}(\mathbf T_\circ)$. The residual of the empty ensemble is $Y^c-\mu_0\mathbf 1_n$, whose sum is $s=-n\mu_0$ because $\mathbf 1_n^\top Y^c=0$. Hence, by \eqref{Eq::BDratio} and \eqref{Eq::Psi},
\begin{align*}
r_0(\sigma^2,\mu_0)
&=\frac{\mathrm{BB}(1)}{\mathrm{BB}(0)}\cdot\frac{\rho_d(1)}{\rho_b(0)}\cdot\frac{\pi^{\mathrm R}(\mathbf T_\circ)\,\Psi(n,-n\mu_0;\sigma_\mu^2,\sigma^2)}{\omega\,\pi^{\mathrm R}(\mathbf T_\circ)} \qquad\big\{\Lambda_0=1,\ \tau_1^2=\sigma_\mu^2\big\}\\
&=\frac{\mathrm{BB}(1)\,\rho_d(1)}{\mathrm{BB}(0)\,\omega}\Big(\frac{\sigma^2}{\sigma^2+n\sigma_\mu^2}\Big)^{1/2}\exp\Big\{\frac{n\mu_0^2}{2\sigma^2}\cdot\frac{n\sigma_\mu^2}{\sigma^2+n\sigma_\mu^2}\Big\} \qquad\big\{\rho_b(0)=1\big\}.
\end{align*}
Let $B(\sigma^2)=\{\mu_0:|\mu_0|\le\sigma/\sqrt n\}$. On $B(\sigma^2)$ the exponent is at most $1/2$, so that
\[
r_0(\sigma^2,0)\ \le\ r_0(\sigma^2,\mu_0)\ \le\ \bar r_0(\sigma^2)=e^{1/2}\,\frac{\mathrm{BB}(1)\,\rho_d(1)}{\mathrm{BB}(0)\,\omega}\Big(\frac{\sigma^2}{\sigma^2+n\sigma_\mu^2}\Big)^{1/2}\qquad\big\{\text{the exponent lies in }[0,1/2]\big\}.
\]
Both $r_0(\sigma^2,0)$ and $\bar r_0(\sigma^2)$ are continuous, positive, and strictly increasing in $\sigma^2$, and $\bar r_0(\sigma^2)\to0$ as $\sigma^2\to0$. Hence there is $\sigma_\star^2>0$ with $\bar r_0(\sigma^2)<1$ for all $\sigma^2<\sigma_\star^2$. For such $\sigma^2$ and $\mu_0\in B(\sigma^2)$, a birth proposal from the empty ensemble proposes the stump and is rejected with probability at least $\omega\,\pi^{\mathrm R}(\mathbf T_\circ)\{1-\bar r_0(\sigma^2)\}>0$. Moreover, a stump birth from the empty ensemble followed by the death of that stump returns to the empty ensemble with probability at least
\begin{equation}\label{Eq::PairProb}
\begin{aligned}
&\omega\,\pi^{\mathrm R}(\mathbf T_\circ)\,r_0(\sigma^2,0)\;Z_{\mathbf X}\;\rho_d(1)\\
&\qquad\big\{\text{birth accepted, }G^*=1\text{ with probability }p_Z(1)=Z_{\mathbf X},\ \text{death accepted with probability }\min\{1,1/r_0\}=1\big\},
\end{aligned}
\end{equation}
which is positive. Neither move changes $(\mu_0,\sigma^2)$.

\emph{Step 4: irreducibility.} Let $\bar P=P_1P_2^HP_3$. Since
\[
P(x,A)\ \ge\ \varepsilon_p\,\bar P(x,A)\qquad\text{for every state }x\text{ and measurable set }A,
\]
every event of positive probability under iterates of $\bar P$ has positive probability under the corresponding iterates of $P$. Let $\varphi$ be the measure that places the Lebesgue measure on $(\mu_0,\sigma^2)\in\mathbb R\times(0,\infty)$ at the empty ensemble and no mass elsewhere. We show that, from every state $x$, the chain under $\bar P$ enters every set $A$ with $\varphi(A)>0$ with positive probability. We follow the path below, each step of which has positive probability.
\begin{enumerate}
\item[(1)] In the first iteration, $P_3$ draws $\sigma^2$ from its conditional density, which is positive on $(0,\infty)$, and then $\mu_0$ and the level shifts from Gaussian densities, so the final $\mu_0$ has a positive conditional density on $\mathbb R$. Hence $\sigma^2<\sigma_\star^2$ and $\mu_0\in B(\sigma^2)$ at the end of the iteration with positive probability.
\item[(2)] In each subsequent iteration, as long as the count at the start of the iteration is at least $H$, every birth--death proposal is a death, which is proposed with probability $\rho_d(M')\ge1/2$ and accepted with the positive probability $\min\{1,1/r\}/G_u$. The kernels $P_1$ and $P_2$ do not change $(\mu_0,\sigma^2)$, and $P_3$ again ends with $\sigma^2<\sigma_\star^2$ and $\mu_0\in B(\sigma^2)$ with positive probability.
\item[(3)] In the first iteration that starts with a count $M'<H$, the first $M'$ proposals are deaths, which empty the ensemble. Let $h=H-M'$ be the number of remaining proposals. If $h$ is even, we use $h/2$ stump birth--death pairs, each with probability \eqref{Eq::PairProb}. If $h$ is odd, we first use one rejected stump birth from Step 3 and then $(h-1)/2$ pairs. In both cases, the ensemble is empty at the end of $P_2^H$. The value of $(\mu_0,\sigma^2)$ during this block is the value at the end of the previous iteration, which satisfies $\sigma^2<\sigma_\star^2$ and $\mu_0\in B(\sigma^2)$.
\item[(4)] Finally, $P_3$ draws $\sigma^2$ and then $\mu_0$ from their conditional densities given the empty ensemble, which are positive on $(0,\infty)$ and on $\mathbb R$, and there are no level shifts. The chain therefore enters $A$ with positive probability.
\end{enumerate}
Therefore $P$ is $\varphi$-irreducible. A $\varphi$-irreducible kernel with an invariant probability distribution $\pi$ is positive recurrent, and its maximal irreducibility measure is equivalent to $\pi$ \citep{meyn2009markov}. Hence $P$ is $\pi$-irreducible.

\emph{Step 5: ergodic averages.} The functions $f(\mathbf x)$ and $M_{\mathrm{eff}}$ are $\pi$-integrable, and $\sigma^2$ is $\pi$-integrable when $\nu+n>2$, which holds under the defaults because $\nu=3$. Since $M_{\mathrm{eff}}\le M_{\max}$, only $f(\mathbf x)$ and $\sigma^2$ need an argument. The likelihood is at most $(2\pi\sigma^2)^{-n/2}$, and under the prior the leaf values are independent of $\sigma^2$. Hence, for any function $h\ge0$ of the leaf values and $\sigma^2$,
\begin{align*}
\mathbb E_\pi[h]\ \le\ \frac{1}{m(Y)}\,\mathbb E_{\mathrm{prior}}\big[h\,(2\pi\sigma^2)^{-n/2}\big] \qquad\big\{\text{Bayes' theorem and the bound on the likelihood}\big\}.
\end{align*}
For $h=|f(\mathbf x)|$, which is at most $|\mu_0|$ plus the sum of the absolute leaf values on the path of $\mathbf x$, the right-hand side is finite because the leaf values and $\mu_0$ have finite prior means and $\mathbb E[(\sigma^{-2})^{n/2}]<\infty$ under the Gamma prior. The same argument with $h=\|f(\mathbf X)\|^2$ shows that $\mathbb E_\pi\|f(\mathbf X)\|^2<\infty$, because the leaf values and $\mu_0$ have finite prior second moments. For $\sigma^2$, the full conditional of Appendix~\ref{Appendix::C::Sigma} is inverse-gamma with shape $(\nu+n)/2$. If $\nu+n>2$, then
\begin{align*}
\mathbb E_\pi[\sigma^2]
&=\mathbb E_\pi\Big[\frac{\nu\lambda+\|R\|^2}{\nu+n-2}\Big] \qquad\big\{\text{mean of the inverse-gamma full conditional}\big\}\\
&\le\frac{\nu\lambda+2\|Y^c\|^2+2\,\mathbb E_\pi\|f(\mathbf X)\|^2}{\nu+n-2}<\infty \qquad\big\{R=Y^c-f(\mathbf X)\text{ and }\|a-b\|^2\le2\|a\|^2+2\|b\|^2\big\}.
\end{align*}
A $\pi$-irreducible kernel with invariant distribution $\pi$ satisfies the strong law of large numbers for every $\pi$-integrable function and $\pi$-almost every initial state \citep{tierney1994markov,asmussen2011new}. This conclusion does not require aperiodicity. To extend it to every initial state, we first show that
\[
\bar P(y,\cdot)\ll\pi\qquad\text{for every state }y.
\]
During the $P_1$ scan, every tree present at the start of the iteration has all of its leaf values redrawn from Gaussian densities that are positive everywhere, and trees added by $P_2$ receive leaf values from positive Gaussian densities. The tree structures and auxiliary counts lie in the state space, and $P_3$ draws $\sigma^2$ and $\mu_0$ from positive densities on $(0,\infty)$ and $\mathbb R$. Since $\pi$ has a strictly positive density on the state space with respect to the reference measure of Proposition~\ref{Prop:Collapsed}, the absolute continuity follows. Let $\upsilon$ be the first iteration in which the mixture selects the $\bar P$ branch. The branch indicators are independent with success probability $\varepsilon_p>0$, so $\Pr(\upsilon<\infty)=1$. For every initial state, the distribution of the state after iteration $\upsilon$ is absolutely continuous with respect to $\pi$, so it assigns probability zero to the $\pi$-null set of initial states on which the law of large numbers may fail. Removing the finitely many terms before $\upsilon$ does not change the limit of an ergodic average. The law of large numbers therefore holds from every initial state. The marginal of $\tilde\pi$ in $(M,\mathcal E,\mu_0,\sigma^2)$ is \eqref{Eq::CollapsedTarget}, so the limits of averages of functions of these variables are their posterior expectations under the collapsed representation. The draws of $\theta$ in Appendix~\ref{Appendix::C::Sigma} are made from $\mathrm{Beta}(a_\theta+M,b_\theta+M_{\max}-M)$ given the current state, so the augmented sequence of states and $\theta$-draws is again a Markov chain, with invariant distribution $\tilde\pi$ times this conditional, and the same argument applies to it.

\end{proof}

\subsection{Further details on implementation}\label{Appendix::C::Implementation}

We implement Algorithm~\ref{Alg::SizeBART_MCMC} in C++ using \texttt{Rcpp} in the \texttt{SizeBART} R package. Observations with identical bin indices across all covariates can be pooled without altering the transition kernel, since they belong to the same node under every admissible tree.

During the first $\lfloor B/2\rfloor$ iterations of burn-in (Section~\ref{Sec::3.3}), we disable all count-changing moves (birth--death, partner, and in-scan stump moves) and internal cut-point redraws, keeping the ensemble size fixed at $M_{\mathrm{init}}=\lceil M_{\max}a_\theta/(a_\theta+b_\theta)\rceil$. We then run the complete sampler of Proposition~\ref{Prop:iteration} for the remainder of burn-in to allow the tree count to approach its stationary range before retaining posterior draws. This finite warm-up supplies the starting state for Proposition~\ref{Prop:iteration}. We perform the intercept and level-shift updates throughout burn-in and sampling.

Unless otherwise specified, we use $(\rho_G,\rho_P,\rho_C,\rho_Q)=(0.25,0.25,0.1,0.4)$, $H_T=1$, $H_I=3$, $\omega=1/2$, $H=10$, $H_S=1$, $\omega_p=1/2$, $H_p=10$, $\omega_g=1/2$, $\varepsilon_p=0.05$, $n_{\min}=5$, and $C_{\max}=100$.

\section{Simulation designs and supplementary results}\label{Appendix::D}

\subsection{Common setup}\label{Appendix::D::Protocol}

We use the default model specification for all SizeBART fits, with one MCMC chain per fit unless otherwise stated. All computations are performed on a single core. We fit BART-50 and BART-200 using \texttt{bart} from the \texttt{dbarts} package \citep{dorie2020dbarts} with default priors. Table~\ref{Tab:RunSchedules} summarizes the MCMC schedules. We evaluate predictive accuracy using test RMSE relative to the true regression function,
\begin{equation}\label{Eq::SimRMSE}
\mathrm{RMSE}=\Big\{\frac1{n_{\mathrm{test}}}\sum_{i=1}^{n_{\mathrm{test}}}\big[\hat f(\mathbf X_i^{\mathrm{test}})-f_0(\mathbf X_i^{\mathrm{test}})\big]^2\Big\}^{1/2},
\end{equation}
where $\hat f$ denotes the posterior mean. We also compute the average log predictive density across test observations as $\log\{S^{-1}\sum_{q=1}^S\phi(y_i^{\mathrm{test}};f^{(q)}(\mathbf x_i^{\mathrm{test}}),\sigma^{2(q)})\}$, where $S$ is the number of retained posterior draws and the test responses $y_i^{\mathrm{test}}$ are generated using an independent random seed. Computing time is measured in wall-clock seconds per fit, including prediction at the test points. We calculate ratios relative to the reference method within each replication and then average them across replications.

\begin{table}[htbp]
\centering
\caption{Sampling schedules. Further iterations follow the burn-in, and draws are thinned as shown.}
\label{Tab:RunSchedules}
\small
\begin{tabular}{p{0.34\textwidth}rp{0.3\textwidth}r}
\toprule
Analysis & Burn-in & Further iterations & Thinning \\
\midrule
Standard (all methods, Sections~\ref{Sec::42}--\ref{Sec::5}) & 1000 & 5000 & 5 \\
Infinite BART (Section~\ref{Sec::42}) & 1000 & 5000 & 10 \\
Equal-time arm (Section~\ref{Sec::42}) & first $1/6$ & remaining $5/6$ of a total fixed in advance for $1/4$ and $1$ times the BART-200 time & 5 \\
Count summaries in the sensitivity study (Section~\ref{Sec::43}) & 1000 & 25000 & 25 \\
Study~4, adaptive chains (Section~\ref{Sec::45}) & $1000\times\{1,5,20\}$ & $5000\times\{1,5,20\}$ & $5\times\{1,5,20\}$ \\
Study~4, Fix-$k$ and BART-200 & 1000 & 5000 & 5 \\
\bottomrule
\end{tabular}
\end{table}

\subsection{Additional details on simulation studies 1 and 2}\label{Appendix::D::Prediction}

The Friedman settings use ten independent uniform covariates, Gaussian errors, and $1000$ test points. The piecewise-constant, additive, and localized functions use $p=20$ independent $\mathrm{Uniform}(0,1)$ covariates. The additive function depends on $x_1,x_2,x_3$, while the piecewise-constant and localized functions depend on $x_1,\ldots,x_4$. Before standardization, the functions are
\begin{align*}
g_{\mathrm{pw}}(\mathbf x)&=1.5\,\indic\{x_1<0.35\}-0.8\,\indic\{x_2>0.6\}+1.2\,\indic\{x_3<0.4,\,x_4>0.65\},\\
g_{\mathrm{add}}(\mathbf x)&=2(x_1-0.5)+\sin(2\pi x_2)+1.5\{(x_3-0.5)^2-1/12\},\\
g_{\mathrm{loc}}(\mathbf x)&=3\exp\{-40[(x_1-0.3)^2+(x_2-0.7)^2]\}+2(x_3-0.5)(x_4-0.5).
\end{align*}
We set $f_0=(g-m_g)/s_g$, where $m_g$ and $s_g$ are the mean and standard deviation of $g$ over $10^6$ points drawn once with a fixed seed. The constants $(m_g,s_g)$ are $(0.373,0.916)$, $(0.000,0.920)$, and $(0.234,0.572)$ for the three functions. Each $f_0$ therefore has variance close to one, and the noise standard deviation is $\sigma=\mathrm{SNR}^{-1/2}$. Test sets have $2000$ points, and we compute RMSE against the exact $f_0$. All functions use the same cut-point grid (Appendix~\ref{Appendix::C::Cutpoints}), which does not contain the split points of $g_{\mathrm{pw}}$.

We generate $200$ data sets for each of the $18$ settings. SizeBART uses $M_{\max}=200$, $(a_\theta,b_\theta)=(1,5)$, and the cut-points specified in Appendix~\ref{Appendix::C::Cutpoints}. Fix-$k$ uses the same model conditional on $M_{\mathrm{eff}}=k$ (Appendix~\ref{Appendix::C::FixedSize}). For the first $50$ data sets, we select the fixed ensemble size by five-fold cross-validation over $k\in\{25,50,100,150,200\}$, minimizing the held-out squared error of the posterior mean. Ties are resolved in favor of smaller ensembles. We then refit the selected model to the full training data. Computing time includes all $25$ cross-validation fits and the final refit.

For the equal-time comparison, we use the first $50$ Friedman data sets. We determine the number of MCMC iterations in advance using an independent calibration of computing times, with budgets set to $1/4$ and $1$ of the computing time of a standard BART-200 fit. For each fit, the first sixth of iterations is discarded as burn-in, and every fifth subsequent draw is retained. The scaling study uses $1000$ test points. Tables~\ref{Tab:PredRMSE} and~\ref{Tab:PredTime} report the test RMSE and computing time of each method in all $18$ settings, and Figure~\ref{Fig::Adaptation} in Section~\ref{Sec::42} summarizes eight of these settings. Table~\ref{Tab:PredLPD} reports log predictive densities, Table~\ref{Tab:EqualTime} presents the equal-time comparison, and Table~\ref{Tab:Scaling} gives the scaling results corresponding to Figure~\ref{Fig::Scaling}.

\begin{table}[htbp]
\centering
\caption{Test RMSE, mean (Monte Carlo SE) over 200 replications (CV fixed size: first 50).}
\label{Tab:PredRMSE}
\small
\resizebox{\textwidth}{!}{%
\begin{tabular}{lllcccccc}
\toprule
Signal & $n$ & Noise & SizeBART & Fix-50 & Fix-200 & BART-50 & BART-200 & CV fixed \\
\midrule
Friedman & 1500 & $\sigma=0.5$ & 0.363 (0.001) & 0.412 (0.001) & 0.356 (0.001) & 0.437 (0.001) & 0.376 (0.001) & 0.358 (0.002) \\
Friedman & 1500 & $\sigma=1$ & 0.515 (0.002) & 0.538 (0.002) & 0.521 (0.002) & 0.578 (0.002) & 0.545 (0.002) & 0.511 (0.005) \\
Friedman & 1500 & $\sigma=2$ & 0.755 (0.003) & 0.753 (0.003) & 0.784 (0.003) & 0.798 (0.003) & 0.800 (0.003) & 0.760 (0.006) \\
Friedman & 5000 & $\sigma=0.5$ & 0.243 (0.001) & 0.290 (0.001) & 0.238 (0.001) & 0.294 (0.001) & 0.247 (0.001) & 0.238 (0.001) \\
Friedman & 5000 & $\sigma=1$ & 0.349 (0.001) & 0.389 (0.001) & 0.341 (0.001) & 0.404 (0.001) & 0.357 (0.001) & 0.340 (0.002) \\
Friedman & 5000 & $\sigma=2$ & 0.524 (0.002) & 0.542 (0.002) & 0.527 (0.002) & 0.575 (0.002) & 0.546 (0.002) & 0.518 (0.003) \\
Piecewise & 1500 & SNR 2 & 0.138 (0.001) & 0.173 (0.001) & 0.240 (0.001) & 0.182 (0.001) & 0.243 (0.001) & 0.155 (0.002) \\
Piecewise & 1500 & SNR 10 & 0.124 (0.001) & 0.124 (0.001) & 0.153 (0.001) & 0.129 (0.001) & 0.157 (0.001) & 0.119 (0.002) \\
Piecewise & 5000 & SNR 2 & 0.123 (0.001) & 0.131 (0.001) & 0.168 (0.001) & 0.136 (0.001) & 0.172 (0.001) & 0.123 (0.002) \\
Piecewise & 5000 & SNR 10 & 0.121 (0.001) & 0.109 (0.001) & 0.121 (0.001) & 0.113 (0.001) & 0.123 (0.001) & 0.107 (0.002) \\
Additive & 1500 & SNR 2 & 0.168 (0.001) & 0.171 (0.001) & 0.215 (0.001) & 0.176 (0.001) & 0.216 (0.001) & 0.168 (0.002) \\
Additive & 1500 & SNR 10 & 0.103 (0.000) & 0.100 (0.000) & 0.121 (0.001) & 0.105 (0.000) & 0.122 (0.001) & 0.102 (0.001) \\
Additive & 5000 & SNR 2 & 0.117 (0.001) & 0.114 (0.001) & 0.143 (0.001) & 0.118 (0.001) & 0.145 (0.001) & 0.113 (0.001) \\
Additive & 5000 & SNR 10 & 0.071 (0.000) & 0.070 (0.000) & 0.076 (0.000) & 0.073 (0.000) & 0.077 (0.000) & 0.070 (0.001) \\
Localized & 1500 & SNR 2 & 0.271 (0.002) & 0.268 (0.001) & 0.307 (0.001) & 0.290 (0.001) & 0.322 (0.001) & 0.272 (0.003) \\
Localized & 1500 & SNR 10 & 0.182 (0.001) & 0.177 (0.001) & 0.188 (0.001) & 0.190 (0.001) & 0.201 (0.001) & 0.178 (0.002) \\
Localized & 5000 & SNR 2 & 0.189 (0.001) & 0.185 (0.001) & 0.202 (0.001) & 0.197 (0.001) & 0.213 (0.001) & 0.186 (0.001) \\
Localized & 5000 & SNR 10 & 0.125 (0.000) & 0.122 (0.000) & 0.121 (0.000) & 0.129 (0.000) & 0.128 (0.000) & 0.121 (0.001) \\
\bottomrule
\end{tabular}
}
\end{table}

\begin{table}[htbp]
\centering
\caption{Test log predictive density for new responses (Appendix~\ref{Appendix::D::Protocol}), mean (Monte Carlo SE) over 200 replications (CV fixed size: first 50). Higher is better.}
\label{Tab:PredLPD}
\small
\resizebox{\textwidth}{!}{%
\begin{tabular}{lllcccccc}
\toprule
Signal & $n$ & Noise & SizeBART & Fix-50 & Fix-200 & BART-50 & BART-200 & CV fixed \\
\midrule
Friedman & 1500 & $\sigma=0.5$ & $-0.941$ (0.002) & $-0.991$ (0.002) & $-0.934$ (0.002) & $-1.016$ (0.002) & $-0.954$ (0.002) & $-0.936$ (0.004) \\
Friedman & 1500 & $\sigma=1$ & $-1.536$ (0.002) & $-1.546$ (0.002) & $-1.538$ (0.002) & $-1.564$ (0.002) & $-1.548$ (0.002) & $-1.531$ (0.004) \\
Friedman & 1500 & $\sigma=2$ & $-2.180$ (0.002) & $-2.181$ (0.002) & $-2.185$ (0.002) & $-2.189$ (0.002) & $-2.189$ (0.002) & $-2.186$ (0.004) \\
Friedman & 5000 & $\sigma=0.5$ & $-0.834$ (0.002) & $-0.873$ (0.002) & $-0.831$ (0.002) & $-0.876$ (0.002) & $-0.838$ (0.002) & $-0.830$ (0.003) \\
Friedman & 5000 & $\sigma=1$ & $-1.479$ (0.002) & $-1.493$ (0.002) & $-1.478$ (0.002) & $-1.498$ (0.002) & $-1.483$ (0.002) & $-1.472$ (0.003) \\
Friedman & 5000 & $\sigma=2$ & $-2.143$ (0.002) & $-2.145$ (0.002) & $-2.144$ (0.002) & $-2.149$ (0.002) & $-2.146$ (0.002) & $-2.140$ (0.003) \\
Piecewise & 1500 & SNR 2 & $-1.090$ (0.001) & $-1.101$ (0.001) & $-1.126$ (0.001) & $-1.104$ (0.001) & $-1.128$ (0.001) & $-1.094$ (0.002) \\
Piecewise & 1500 & SNR 10 & $-0.325$ (0.002) & $-0.334$ (0.001) & $-0.369$ (0.001) & $-0.339$ (0.001) & $-0.375$ (0.001) & $-0.326$ (0.003) \\
Piecewise & 5000 & SNR 2 & $-1.085$ (0.001) & $-1.087$ (0.001) & $-1.098$ (0.001) & $-1.088$ (0.001) & $-1.099$ (0.001) & $-1.085$ (0.002) \\
Piecewise & 5000 & SNR 10 & $-0.317$ (0.001) & $-0.322$ (0.001) & $-0.334$ (0.001) & $-0.323$ (0.001) & $-0.337$ (0.001) & $-0.316$ (0.003) \\
Additive & 1500 & SNR 2 & $-1.103$ (0.001) & $-1.104$ (0.001) & $-1.120$ (0.001) & $-1.106$ (0.001) & $-1.120$ (0.001) & $-1.101$ (0.002) \\
Additive & 1500 & SNR 10 & $-0.316$ (0.001) & $-0.314$ (0.001) & $-0.334$ (0.001) & $-0.319$ (0.001) & $-0.336$ (0.001) & $-0.318$ (0.003) \\
Additive & 5000 & SNR 2 & $-1.086$ (0.001) & $-1.086$ (0.001) & $-1.093$ (0.001) & $-1.086$ (0.001) & $-1.094$ (0.001) & $-1.086$ (0.002) \\
Additive & 5000 & SNR 10 & $-0.292$ (0.001) & $-0.292$ (0.001) & $-0.296$ (0.001) & $-0.294$ (0.001) & $-0.297$ (0.001) & $-0.291$ (0.002) \\
Localized & 1500 & SNR 2 & $-1.139$ (0.001) & $-1.138$ (0.001) & $-1.157$ (0.001) & $-1.148$ (0.001) & $-1.164$ (0.001) & $-1.140$ (0.002) \\
Localized & 1500 & SNR 10 & $-0.407$ (0.002) & $-0.401$ (0.002) & $-0.419$ (0.001) & $-0.419$ (0.001) & $-0.437$ (0.002) & $-0.402$ (0.003) \\
Localized & 5000 & SNR 2 & $-1.107$ (0.001) & $-1.106$ (0.001) & $-1.112$ (0.001) & $-1.110$ (0.001) & $-1.116$ (0.001) & $-1.105$ (0.002) \\
Localized & 5000 & SNR 10 & $-0.338$ (0.001) & $-0.336$ (0.001) & $-0.335$ (0.001) & $-0.344$ (0.001) & $-0.343$ (0.001) & $-0.333$ (0.002) \\
\bottomrule
\end{tabular}
}
\end{table}

\begin{table}[htbp]
\centering
\caption{Single-core seconds per fit (CV fixed size: all candidate fits and the refit) / average number of trees (SizeBART: posterior mean count, CV: selected size).}
\label{Tab:PredTime}
\small
\resizebox{\textwidth}{!}{%
\begin{tabular}{lllcccccc}
\toprule
Signal & $n$ & Noise & SizeBART & Fix-50 & Fix-200 & BART-50 & BART-200 & CV fixed \\
\midrule
Friedman & 1500 & $\sigma=0.5$ & 4.43 / 106.3 & 1.97 / 50.0 & 6.77 / 200.0 & 3.39 / 50.0 & 12.95 / 200.0 & 84.16 / 173.0 \\
Friedman & 1500 & $\sigma=1$ & 3.72 / 77.5 & 2.12 / 50.0 & 7.15 / 200.0 & 3.25 / 50.0 & 13.12 / 200.0 & 84.79 / 121.0 \\
Friedman & 1500 & $\sigma=2$ & 3.16 / 55.4 & 2.27 / 50.0 & 7.48 / 200.0 & 3.17 / 50.0 & 13.15 / 200.0 & 87.12 / 82.5 \\
Friedman & 5000 & $\sigma=0.5$ & 12.66 / 152.9 & 4.08 / 50.0 & 15.46 / 200.0 & 9.56 / 50.0 & 43.45 / 200.0 & 186.23 / 192.0 \\
Friedman & 5000 & $\sigma=1$ & 10.07 / 105.4 & 4.66 / 50.0 & 16.93 / 200.0 & 9.70 / 50.0 & 43.44 / 200.0 & 201.25 / 167.0 \\
Friedman & 5000 & $\sigma=2$ & 7.91 / 70.6 & 5.15 / 50.0 & 17.69 / 200.0 & 9.51 / 50.0 & 42.71 / 200.0 & 207.05 / 112.0 \\
Piecewise & 1500 & SNR 2 & 1.29 / 4.1 & 2.20 / 50.0 & 7.15 / 200.0 & 2.92 / 50.0 & 12.20 / 200.0 & 86.43 / 25.5 \\
Piecewise & 1500 & SNR 10 & 1.21 / 4.2 & 2.14 / 50.0 & 7.00 / 200.0 & 2.82 / 50.0 & 11.99 / 200.0 & 84.70 / 27.0 \\
Piecewise & 5000 & SNR 2 & 2.95 / 4.6 & 5.11 / 50.0 & 16.51 / 200.0 & 7.30 / 50.0 & 33.87 / 200.0 & 214.07 / 25.5 \\
Piecewise & 5000 & SNR 10 & 2.65 / 4.8 & 5.07 / 50.0 & 16.53 / 200.0 & 7.16 / 50.0 & 33.37 / 200.0 & 215.93 / 34.0 \\
Additive & 1500 & SNR 2 & 1.96 / 20.7 & 2.17 / 50.0 & 7.16 / 200.0 & 2.90 / 50.0 & 12.12 / 200.0 & 87.50 / 30.0 \\
Additive & 1500 & SNR 10 & 2.23 / 33.4 & 2.05 / 50.0 & 6.93 / 200.0 & 2.88 / 50.0 & 11.95 / 200.0 & 87.13 / 50.0 \\
Additive & 5000 & SNR 2 & 4.65 / 27.1 & 4.94 / 50.0 & 16.53 / 200.0 & 7.63 / 50.0 & 34.26 / 200.0 & 223.19 / 43.0 \\
Additive & 5000 & SNR 10 & 5.68 / 46.4 & 4.57 / 50.0 & 16.15 / 200.0 & 7.76 / 50.0 & 33.88 / 200.0 & 215.99 / 74.0 \\
Localized & 1500 & SNR 2 & 1.51 / 11.5 & 2.13 / 50.0 & 7.14 / 200.0 & 2.99 / 50.0 & 12.35 / 200.0 & 89.41 / 36.0 \\
Localized & 1500 & SNR 10 & 1.68 / 21.1 & 1.95 / 50.0 & 6.77 / 200.0 & 3.04 / 50.0 & 12.28 / 200.0 & 86.82 / 62.0 \\
Localized & 5000 & SNR 2 & 3.72 / 20.6 & 4.64 / 50.0 & 16.15 / 200.0 & 7.67 / 50.0 & 34.57 / 200.0 & 215.81 / 55.5 \\
Localized & 5000 & SNR 10 & 4.20 / 33.4 & 4.08 / 50.0 & 15.39 / 200.0 & 7.76 / 50.0 & 34.01 / 200.0 & 204.67 / 105.5 \\
\bottomrule
\end{tabular}
}
\end{table}

\begin{table}[htbp]
\centering
\caption{Friedman settings at equal computing time: test RMSE relative to the standard-length BART-200 fit (mean, SE) at budgets of $1/4$ and $1$ times the standard BART-200 time.}
\label{Tab:EqualTime}
\small
\resizebox{\textwidth}{!}{%
\begin{tabular}{llcccccc}
\toprule
 & & \multicolumn{3}{c}{$1/4$ of the budget} & \multicolumn{3}{c}{Full budget} \\
\cmidrule(lr){3-5}\cmidrule(lr){6-8}
$n$ & $\sigma$ & SizeBART & Fix-200 & BART-200 & SizeBART & Fix-200 & BART-200 \\
\midrule
1500 & 0.5 & 0.979 (0.006) & 0.958 (0.007) & 1.046 (0.006) & 0.947 (0.007) & 0.930 (0.006) & 1.001 (0.007) \\
1500 & 1 & 0.938 (0.006) & 0.966 (0.005) & 1.039 (0.007) & 0.925 (0.006) & 0.945 (0.004) & 0.993 (0.005) \\
1500 & 2 & 0.948 (0.006) & 0.993 (0.004) & 1.044 (0.004) & 0.933 (0.006) & 0.977 (0.003) & 0.999 (0.003) \\
5000 & 0.5 & 0.981 (0.006) & 0.963 (0.005) & 1.034 (0.005) & 0.955 (0.004) & 0.946 (0.004) & 1.000 (0.005) \\
5000 & 1 & 0.979 (0.005) & 0.966 (0.004) & 1.034 (0.004) & 0.968 (0.005) & 0.949 (0.005) & 1.002 (0.004) \\
5000 & 2 & 0.957 (0.005) & 0.972 (0.003) & 1.038 (0.005) & 0.951 (0.004) & 0.959 (0.003) & 0.998 (0.004) \\
\bottomrule
\end{tabular}
}
\end{table}

\begin{table}[htbp]
\centering
\caption{Computing time (single-core seconds per fit) and test RMSE as $n$ grows, 20 replications. Trees: SizeBART posterior mean count.}
\label{Tab:Scaling}
\small
\resizebox{\textwidth}{!}{%
\begin{tabular}{llccccccc}
\toprule
Signal & $n$ & Time SizeBART & Time BART-50 & Time BART-200 & RMSE SizeBART & RMSE BART-50 & RMSE BART-200 & Trees \\
\midrule
Friedman & 1000 & 2.4 & 2.1 & 8.2 & 0.602 & 0.660 & 0.623 & 68.6 \\
Friedman & 5000 & 10.6 & 11.0 & 53.0 & 0.353 & 0.408 & 0.363 & 106.2 \\
Friedman & 20000 & 47.0 & 43.9 & 183.3 & 0.231 & 0.273 & 0.238 & 155.7 \\
Friedman & 50000 & 148.0 & 139.4 & 673.1 & 0.182 & 0.216 & 0.184 & 187.2 \\
Piecewise & 1000 & 1.3 & 2.6 & 11.2 & 0.153 & 0.210 & 0.274 & 4.0 \\
Piecewise & 5000 & 3.9 & 9.5 & 44.1 & 0.127 & 0.131 & 0.173 & 4.5 \\
Piecewise & 20000 & 14.5 & 45.4 & 190.0 & 0.108 & 0.113 & 0.124 & 6.0 \\
Piecewise & 50000 & 44.2 & 141.3 & 619.3 & 0.100 & 0.103 & 0.110 & 6.4 \\
Additive & 1000 & 1.9 & 2.5 & 10.4 & 0.193 & 0.204 & 0.246 & 19.5 \\
Additive & 5000 & 5.3 & 8.8 & 40.1 & 0.113 & 0.114 & 0.141 & 26.6 \\
Additive & 20000 & 16.7 & 33.9 & 134.4 & 0.077 & 0.077 & 0.084 & 40.0 \\
Additive & 50000 & 62.0 & 115.4 & 436.2 & 0.059 & 0.060 & 0.059 & 52.0 \\
\bottomrule
\end{tabular}
}
\end{table}

\subsection{Comparison with infinite BART}\label{Appendix::D::InfiniteBART}

We compare SizeBART with infinite BART \citep{battiston2026infinite} using the first $50$ replications of the following settings from Study~1: (i) the Friedman function with $\sigma=1$ and $n\in\{1500,5000\}$, and the piecewise-constant and (ii) additive functions with $n=1500$ and SNR $10$. We fit infinite BART using the authors' publicly available R code and the MCMC schedule in Table~\ref{Tab:RunSchedules}. We consider both configurations from their paper. The default configuration follows their prediction experiments, with terminal-node variance $0.1$ for the standardized response and default Indian buffet process hyperpriors. The calibrated configuration follows their timing study, with an initial allocation of $40$ trees per observation and $100$ trees in total, and terminal-node variance specified using the rule of \citet{chipman2010bart} for $40$ trees. We measure computing time using the first data set of each setting, fitting all three methods on a single core of the same computer (a $2.0$\,GHz Intel Core i5 processor) with identical MCMC schedules and without test-point prediction.

SizeBART achieves lower RMSE than both infinite BART configurations in all four settings, with reductions of $9\%$--$10\%$ relative to the default configuration and $3\%$--$21\%$ relative to the calibrated configuration (Figure~\ref{Fig:InfiniteBART}a). Each infinite BART fit requires $6.3$--$43.4$ minutes, compared with $1.2$--$6.5$ seconds for SizeBART, corresponding to a $170$--$680$-fold difference in computing time (Figure~\ref{Fig:InfiniteBART}b). We note that the difference in computing time may partly reflect differences in the implementation of the MCMC samplers. Under the default configuration, infinite BART uses approximately $100$ trees across all settings, with each observation using an average of $100$--$102$ trees (Table~\ref{Tab:InfiniteBARTTrees}). The median tree counts range from $30$ to $82$ under the calibrated configuration and from $4$ to $105$ under SizeBART. SizeBART uses the fewest trees for the piecewise-constant function and the most for the Friedman function with $n=5000$.

\begin{figure}[htbp]
\centering
\includegraphics[width=\textwidth]{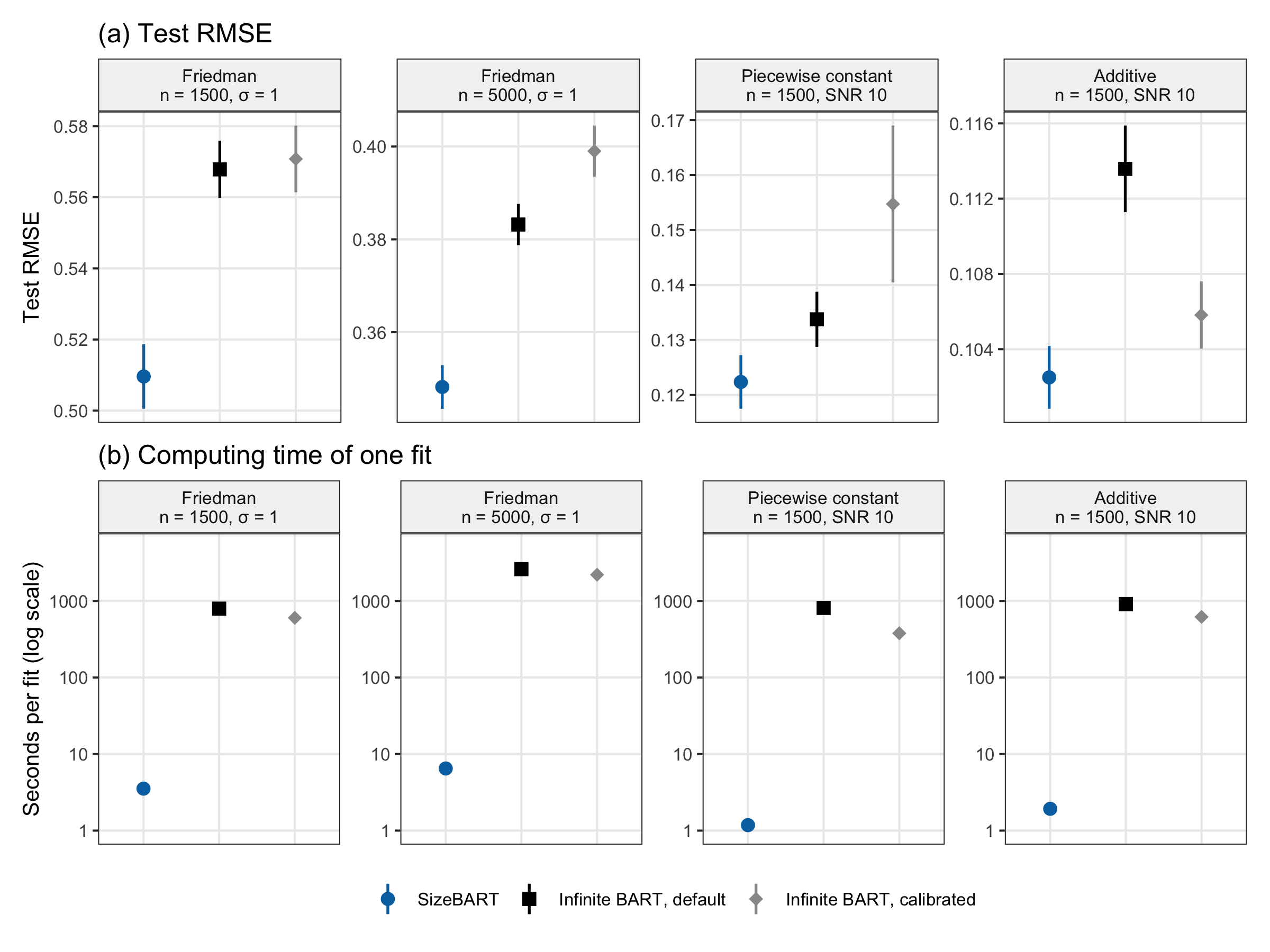}
\caption{Comparison of SizeBART and infinite BART across four settings of Study~1. (a) Test RMSE averaged over $50$ replications, with error bars representing two Monte Carlo standard errors. Each panel has a separate vertical scale. (b) Computing time for the first data set of each setting, shown on a logarithmic scale. All methods use $1000$ burn-in iterations followed by $5000$ iterations on a single core of the same computer, excluding test-point prediction. The default and calibrated infinite BART configurations correspond to the prediction experiments and timing study of \citet{battiston2026infinite}, respectively.}
\label{Fig:InfiniteBART}
\end{figure}

\begin{table}[htbp]
\centering
\caption{Posterior mean number of trees across $50$ replications of each setting, summarized by the median ($10$th, $90$th percentiles). For SizeBART, tree count refers to active trees. For infinite BART, it refers to trees used by at least one observation.}
\label{Tab:InfiniteBARTTrees}
\small
\begin{tabular}{lccc}
\toprule
Setting & SizeBART & Infinite BART, default & Infinite BART, calibrated \\
\midrule
Friedman, $n=1500$, $\sigma=1$ & 77.2 (70.9, 85.3) & 104.0 (85.0, 115.1) & 61.4 (55.1, 70.1) \\
Friedman, $n=5000$, $\sigma=1$ & 104.8 (100.4, 110.5) & 103.5 (89.5, 112.1) & 82.3 (71.8, 90.2) \\
Piecewise constant, $n=1500$, SNR 10 & 4.2 (3.5, 5.4) & 104.0 (93.8, 114.3) & 29.7 (22.6, 38.2) \\
Additive, $n=1500$, SNR 10 & 33.2 (30.4, 35.4) & 101.1 (94.9, 115.2) & 45.3 (39.9, 58.0) \\
\bottomrule
\end{tabular}
\end{table}

\subsection{Additional details on simulation study 3}\label{Appendix::D::Sensitivity}

We consider the Friedman function with ten independent uniform covariates, $n=1500$, $\sigma=1$, and $1000$ test points. The baseline specification is $(a_\theta,b_\theta)=(1,5)$, $c=1$, and $M_{\max}=200$. We vary one factor at a time, considering all $16$ combinations of $a_\theta,b_\theta\in\{0.5,1,2,5\}$, $c\in\{0.25,1,4,16\}$, and $M_{\max}\in\{50,100,200,500,1000\}$. All configurations use the same training and test data within each replication, with independent random seeds for the MCMC chains. We use $500$ replications per configuration, except for $M_{\max}=1000$, for which we use the first $100$. Predictive accuracy and computing time are evaluated using chains of standard length, while posterior tree-count summaries are obtained from separate chains with $25000$ post-burn-in iterations. Results are reported in Table~\ref{Tab:Sensitivity}.
\begin{table}[htbp]
\centering
\caption{Sensitivity on the Friedman design ($n=1500$, $\sigma=1$, 500 paired data sets, the first 100 for $M_{\max}=1000$). Trees: posterior mean count from a separate 1000 + 25000 iteration chain.}
\label{Tab:Sensitivity}
\small
\resizebox{\textwidth}{!}{%
\begin{tabular}{lllllccc}
\toprule
Varied & $a_\theta$ & $b_\theta$ & $c$ & $M_{\max}$ & RMSE & Trees (long run) & Time (s) \\
\midrule
inclusion & 0.5 & 0.5 & 1 & 200 & 0.514 (0.001) & 80.3 & 4.27 \\
inclusion & 0.5 & 1 & 1 & 200 & 0.514 (0.001) & 79.7 & 4.08 \\
inclusion & 0.5 & 2 & 1 & 200 & 0.513 (0.001) & 78.5 & 3.95 \\
inclusion & 0.5 & 5 & 1 & 200 & 0.516 (0.001) & 76.0 & 3.75 \\
inclusion & 1 & 0.5 & 1 & 200 & 0.514 (0.001) & 81.0 & 4.42 \\
inclusion & 1 & 1 & 1 & 200 & 0.514 (0.001) & 80.5 & 4.26 \\
inclusion & 1 & 2 & 1 & 200 & 0.514 (0.001) & 79.3 & 4.07 \\
inclusion & 1 & 5 & 1 & 200 & 0.515 (0.001) & 76.8 & 3.82 \\
inclusion & 2 & 0.5 & 1 & 200 & 0.514 (0.001) & 82.1 & 4.55 \\
inclusion & 2 & 1 & 1 & 200 & 0.514 (0.001) & 81.7 & 4.43 \\
inclusion & 2 & 2 & 1 & 200 & 0.515 (0.001) & 80.8 & 4.23 \\
inclusion & 2 & 5 & 1 & 200 & 0.514 (0.001) & 78.3 & 3.98 \\
inclusion & 5 & 0.5 & 1 & 200 & 0.513 (0.001) & 86.3 & 4.80 \\
inclusion & 5 & 1 & 1 & 200 & 0.512 (0.001) & 85.7 & 4.73 \\
inclusion & 5 & 2 & 1 & 200 & 0.513 (0.001) & 84.4 & 4.58 \\
inclusion & 5 & 5 & 1 & 200 & 0.513 (0.001) & 81.8 & 4.29 \\
leaf & 1 & 5 & 0.25 & 200 & 0.480 (0.001) & 77.5 & 3.87 \\
leaf & 1 & 5 & 1 & 200 & 0.515 (0.001) & 76.8 & 3.82 \\
leaf & 1 & 5 & 4 & 200 & 0.548 (0.001) & 58.7 & 3.16 \\
leaf & 1 & 5 & 16 & 200 & 0.578 (0.001) & 49.1 & 2.80 \\
truncation & 1 & 5 & 1 & 50 & 0.543 (0.001) & 46.4 & 2.59 \\
truncation & 1 & 5 & 1 & 100 & 0.519 (0.001) & 69.1 & 3.46 \\
truncation & 1 & 5 & 1 & 200 & 0.515 (0.001) & 76.8 & 3.82 \\
truncation & 1 & 5 & 1 & 500 & 0.515 (0.001) & 79.4 & 4.09 \\
truncation & 1 & 5 & 1 & 1000 & 0.515 (0.003) & 81.3 & 4.65 \\
\bottomrule
\end{tabular}
}
\end{table}

\subsection{Additional details on simulation study 4}\label{Appendix::D::CountMixing}

The data, four starting ensembles and chain lengths are given in Section~\ref{Sec::45} and Table~\ref{Tab:RunSchedules}. The conditional fits use three seeds at each $k\in\{1,2,3,5,7,10,15,20,30,50,75,100,150,200\}$. We use four seeds for BART-200 (\texttt{dbarts} 0.9.33). For each data set, pooling the four $20\times$ chains gives the reference. We compute the following summaries using \texttt{posterior} for the convergence diagnostics \citep{vehtari2021rank}.

\begin{enumerate}
\item \emph{Mixing.} Rank-normalized split-$\widehat R$ and bulk effective sample size for the tree count and $f(\mathbf x)$ at each test point, together with the range of posterior mean counts across the four chains.

\item \emph{Single-chain error.} The absolute difference between the chain-specific and reference posterior means of $f(\mathbf x)$, divided by the reference posterior standard deviation and summarized by the median across test points. We similarly standardize the difference in posterior mean tree counts and report test RMSE.

\item \emph{Between-size variation.} Let $m_{ks}(\mathbf x)$ denote the posterior mean from Fix-$k$ with seed $s$, and let $\bar m_k(\mathbf x)$ be its average over $S=3$ seeds. Define $\mathcal K^\ast$ as the fitted sizes spanning the $5\%$ and $95\%$ quantiles of the reference count distribution $\pi$. Let $W(\mathbf x)$ be the average within-size variance of $m_{ks}(\mathbf x)$ across seeds, and $B(\mathbf x)$ the variance of $\bar m_k(\mathbf x)$ across sizes in $\mathcal K^\ast$. We estimate the between-size standard deviation by $\{\max(B-W/S,0)\}^{1/2}/\mathrm{sd}_{\mathrm{ref}}(\mathbf x)$ and the Monte Carlo standard deviation of a single fixed-size fit by $W^{1/2}/\mathrm{sd}_{\mathrm{ref}}(\mathbf x)$. Both are summarized by their medians across test points.

\item \emph{Variance share.} We group reference draws by deciles of the tree count and compute $\sum_b w_b\{\bar f_b(\mathbf x)-\bar f_{\mathrm{ref}}(\mathbf x)\}^2/\mathrm{sd}_{\mathrm{ref}}(\mathbf x)^2$, where $w_b$ and $\bar f_b$ denote the posterior proportion and mean function in bin $b$. This measure is upward biased by Monte Carlo variation in the bin means.

\item \emph{BART-200.} We report test RMSE for each chain and the standard deviation of posterior mean predictions across the four chains, standardized by the pooled BART-200 posterior standard deviation and summarized by the median across test points.
\end{enumerate}

\begin{table}[htbp]
\centering
\caption{Mixing of ensemble size and its effect on prediction in Study~4 ($20$ data sets per function, four chains with dispersed initializations per data set). Results use the standard chain length unless otherwise indicated. The reference posterior pools four chains at $20$ times the standard length. Panel~(a) reports median rank-normalized $\widehat R$ and bulk effective sample size (ESS) across data sets, based on $4000$ pooled draws. Panel~(b) summarizes deviations from the reference posterior, the proportion of posterior variance between tree-count decile groups, and variation in conditional posterior means across ensemble sizes. RMSE ratios are averaged over four chains per data set and then over data sets, with Monte Carlo standard errors in parentheses. The denominators are the RMSE of the pooled reference prediction and the mean RMSE of the four BART-200 fits to the same data set. Quantities involving $f(\mathbf x)$ are summarized by medians over test points. See Section~\ref{Appendix::D::CountMixing} for definitions.}
\label{Tab:CountMixingFull}
\small
\begin{tabular}{lccc}
\toprule
 & Friedman & Piecewise & Additive \\
\midrule
Reference count: mean ($90\%$ interval) & $75$ ($61$, $91$) & $4.2$ ($3.0$, $6.4$) & $20$ ($14$, $28$) \\
\multicolumn{4}{l}{\emph{(a) Mixing}} \\
$\widehat R$ of the count & $1.11$ & $1.02$ & $1.01$ \\
\quad data sets with $\widehat R>1.05$ & $18/20$ & $8/20$ & $1/20$ \\
\quad at $5\times$ / $20\times$ the standard length & $1.04$ / $1.01$ & $1.00$ / $1.00$ & $1.00$ / $1.00$ \\
$\widehat R$ of $f(\mathbf x)$: SizeBART / BART-200 & $1.05$ / $1.08$ & $1.01$ / $1.01$ & $1.00$ / $1.01$ \\
Bulk ESS: count / $f(\mathbf x)$ & $26$ / $69$ & $261$ / $1914$ & $320$ / $952$ \\
Range of the four chains' mean counts (trees) & $7.5$ & $0.4$ & $0.9$ \\
\multicolumn{4}{l}{\emph{(b) Effect on prediction}} \\
Error of one chain (SD): mean count / mean of $f(\mathbf x)$ & $0.45$ / $0.19$ & $0.08$ / $0.12$ & $0.09$ / $0.06$ \\
Variance share between count groups ($\%$) & $0.4$ & $0.7$ & $0.5$ \\
Between-size SD / Monte Carlo SD of one fixed-size fit (SD) & $0.07$ / $0.27$ & $0.10$ / $0.23$ & $0.12$ / $0.10$ \\
RMSE of one chain / reference & $1.035$ ($0.003$) & $1.019$ ($0.010$) & $1.010$ ($0.002$) \\
RMSE of one chain / mean BART-200 RMSE & $0.946$ ($0.004$) & $0.558$ ($0.010$) & $0.776$ ($0.005$) \\
Between-chain SD of $\mathbb E\{f(\mathbf x)\mid Y\}$: SizeBART / BART-200 & $0.24$ / $0.30$ & $0.14$ / $0.09$ & $0.08$ / $0.08$ \\
\bottomrule
\end{tabular}
\end{table}

We classify a chain as affected when its test RMSE exceeds that of the four pooled chains at the same length by more than $10\%$. At $20$ times the standard length, we instead compare each chain with the median RMSE of the other three. For the piecewise-constant function, $7$, $6$, and $11$ of the $80$ chains were affected at $1$, $5$, and $20$ times the standard length, respectively. Of these, $4$, $6$, and $9$ started from a single stump, whereas $2$, $0$, and $1$ started from the default $34$ stumps. At $5\times$ length, the count comparison uses the pooled $20\times$ mean. At $20\times$ it uses the mean of the other three chains. All affected chains at these lengths differed from their count comparator by at most $0.53$ reference standard deviations. At the standard length, three affected chains also differed from the reference mean count by more than one standard deviation.

For the Friedman function, three chains were affected at the standard length, none from the default initialization, and none at longer lengths. No chains were affected for the additive function. Among BART-200 fits, $23$ of $80$ chains were affected for the Friedman function, compared with none for the other two functions. Figure~\ref{Fig:CountTraces} illustrates the chain behavior for the first data set of each setting.

For the piecewise-constant function, the reference posterior includes an affected chain in $11$ of the $20$ data sets. Including these chains slightly increases the reference RMSE and posterior standard deviation, leading to somewhat smaller standardized errors and RMSE ratios than would be obtained from a reference excluding them.

\begin{figure}[htbp]
\centering
\includegraphics[width=\textwidth]{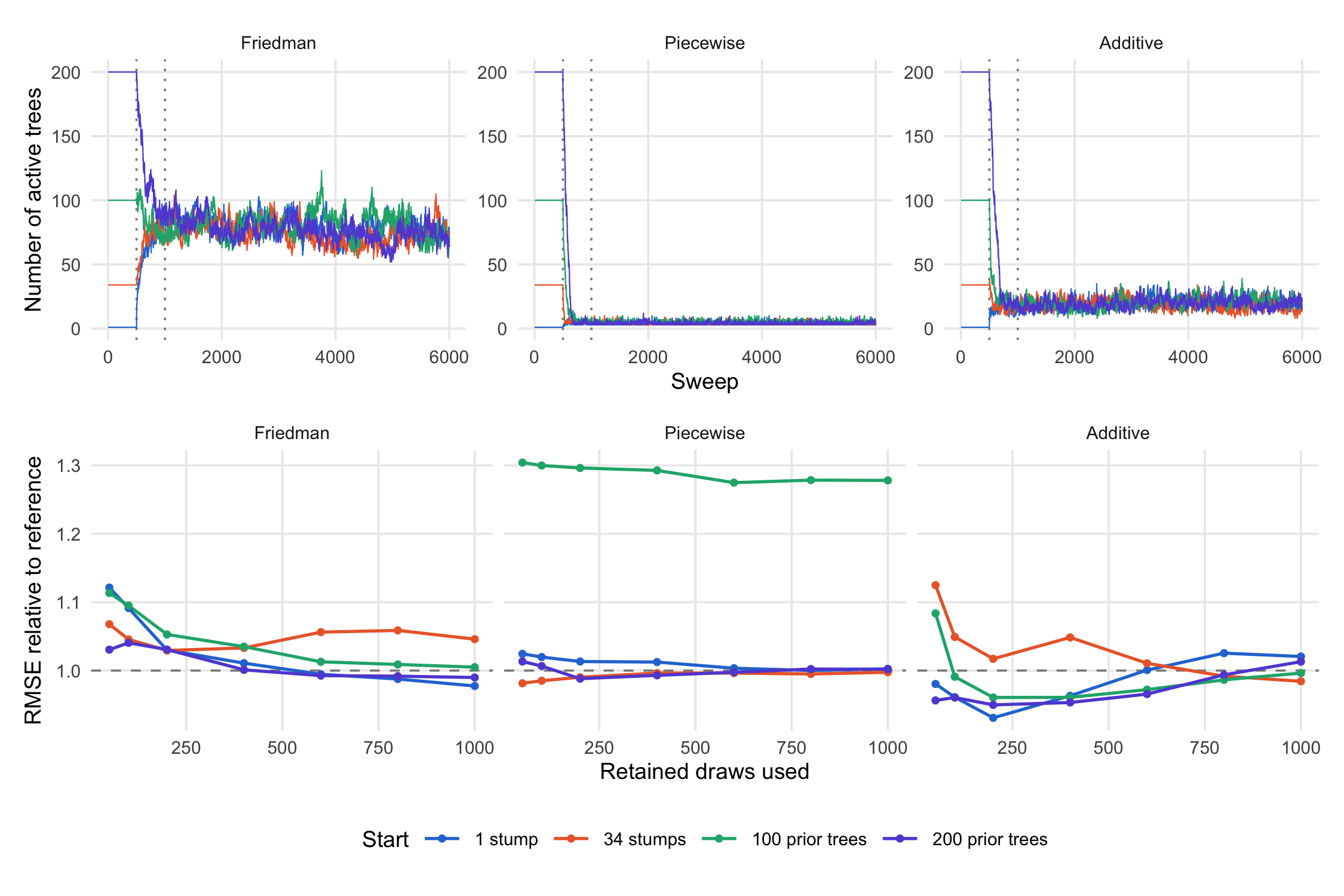}
\caption{MCMC behavior for the first data set of each setting in Study~4. Top panels show the number of active trees across iterations, including burn-in, for four dispersed initializations. Dotted lines indicate the end of count warm-up and burn-in. Bottom panels show the test RMSE of the running posterior mean, relative to the reference RMSE, against the number of retained draws. Dashed lines indicate equality with the reference. For the piecewise-constant function, the chain initialized with $100$ prior trees converges to a structure with approximately $28\%$ higher RMSE than the reference. Its posterior mean count is $5.1$, approximately one tree more than the other chains.}
\label{Fig:CountTraces}
\end{figure}

\section{Additional details on real data analysis}\label{Appendix::E}

\subsection{Multiple myeloma}\label{Appendix::E::MM}

Of the $586$ patients with multiple myeloma in the MMEP study, $566$ have complete information on the five predictors, corresponding to six design columns after coding race with two indicators. Among these patients, $424$ have serum $\beta_2$-microglobulin measurements at diagnosis and are included in the analysis. The remaining $142$ ($25\%$) have missing measurements, including nonnumeric entries such as "test not performed." Height and weight at diagnosis are measured in centimeters and kilograms, respectively. We classify race as White, Black, or other, combining categories with fewer than $20$ patients into the latter group. SizeBART and \texttt{dbarts} use the same numeric design matrix.

The median age in the analysis sample is $63$ years (interquartile range $56$--$69$), and $56\%$ of patients are men. The sample includes $296$ White patients, $109$ Black patients, and $19$ patients classified as other race. Median height and weight are $173$~cm and $83$~kg, respectively, and median serum $\beta_2$-microglobulin is $2.8$~mg/L. Approximately $66\%$ of patients have concentrations below $3.5$~mg/L, the threshold used for ISS stage~I, while $17\%$ have concentrations at or above the stage~III threshold of $5.5$~mg/L.

We evaluate predictive performance using $20$ repetitions of five-fold cross-validation, with approximately equal fold sizes and identical partitions across methods. SizeBART and \texttt{dbarts} use the MCMC settings in Table~\ref{Tab:RunSchedules}. For each held-out patient, we generate posterior predictive draws as $f^{(q)}(\mathbf x)+\sigma^{(q)}z^{(q)}$, where $z^{(q)}\sim N(0,1)$. We calculate the continuous ranked probability score (CRPS) and central $95\%$ predictive intervals using $1000$ draws, weighting fold-level summaries by the number of held-out patients. Bayesian linear regression uses an intercept and the same design columns under the reference prior $p(\boldsymbol\beta,\sigma^2)\propto\sigma^{-2}$. Its posterior is available in closed form, and we use $1000$ posterior draws for inference. 

We also report the cross-validated coefficient of determination, $R^2_{\mathrm{CV}}=1-\mathrm{MSE}_{\mathrm{CV}}/s_Y^2$, where $\mathrm{MSE}_{\mathrm{CV}}$ is the mean squared prediction error across the five held-out folds and $s_Y^2=0.451$ is the sample variance of log $\beta_2$-microglobulin among the $424$ patients. Averaged over $20$ repetitions, $R^2_{\mathrm{CV}}$ is $0.018$ for SizeBART, $0.015$ for linear regression, $0.008$ for BART-50, and $0.006$ for BART-200. 

\paragraph{Count diagnostics on the full data.}
We assess mixing using four chains initialized with $1$ and $34$ stumps and with $100$ and $200$ trees drawn from the prior. We consider the standard chain length and five times that length. At the standard length, the pooled posterior mean ensemble size is $4.4$ trees, with a $90\%$ credible interval of $(1,17)$. Empty ensembles account for $2.9\%$ of retained draws. The count has $\widehat R=1.01$, with bulk and tail effective sample sizes of $181$ and $93$, respectively. At five times the standard length, the posterior mean increases to $6.5$ trees, with a $90\%$ credible interval of $(1,31)$, $\widehat R=1.01$, and bulk and tail effective sample sizes of $249$ and $116$. Despite similar $\widehat R$ values, the chains exhibit substantial variation in the upper tail of the count posterior. At the longer chain length, their posterior means range from $3.4$ to $10.0$ trees, and their $95\%$ posterior quantiles range from $10$ to $60$ trees. We therefore report the pooled posterior mean ensemble size but avoid interpreting the upper posterior quantiles. In contrast, the noise standard deviation mixes well, with $\widehat R=1.00$ and an effective sample size exceeding $3000$.

\subsection{California housing}\label{Appendix::E::Housing}

The California housing data \citep{pace1997sparse} comprise $20{,}640$ census block groups with no missing values. The eight predictors are longitude, latitude, median house age (years), total numbers of rooms, bedrooms, residents, and households, and median household income (in units of $10{,}000$ US dollars). Median house value is top-coded at $500{,}001$ US dollars in $965$ block groups ($4.7\%$). We analyze the log median house value as recorded, with a sample standard deviation of $0.569$. All methods use the same numeric design matrix without further transformation of the predictors.

We use the cross-validation design, MCMC settings, and predictive summaries of the multiple myeloma application, with a different random seed for generating the folds. Averaged over $20$ repetitions, $R^2_{\mathrm{CV}}$ is $0.829$ for SizeBART and BART-200, $0.824$ for BART-50, and $0.642$ for linear regression. The posterior mean ensemble size of SizeBART ranges from $74$ to $127$ trees across the $100$ cross-validation fits.

\end{document}